\documentclass[11pt,a4paper]{article}
\usepackage[margin=1.0in]{geometry}
\usepackage{amsmath,amssymb,amsthm,mathtools,enumitem,booktabs,mathrsfs,array}
\usepackage[expansion=false]{microtype}
\usepackage{xcolor}
\usepackage{float}
\usepackage{needspace}
\usepackage{tikz}
\usetikzlibrary{arrows.meta}
\usepackage[hidelinks,bookmarksnumbered]{hyperref}
\hypersetup{
  pdftitle={Inverse scattering theory for fully confined interface Hamiltonians},
  pdfauthor={Guillaume Bal, Xixian Wang, Zhongjian Wang},
  pdfsubject={Inverse scattering in waveguides},
  pdfkeywords={inverse scattering, waveguides, interface Hamiltonians, topological insulators}
}

\numberwithin{equation}{section}
\newtheorem{theorem}{Theorem}[section]
\newtheorem{proposition}[theorem]{Proposition}
\newtheorem{lemma}[theorem]{Lemma}
\newtheorem{corollary}[theorem]{Corollary}
\theoremstyle{definition}
\newtheorem{definition}[theorem]{Definition}
\newtheorem{hypothesis}[theorem]{Hypothesis}
\newtheorem{example}[theorem]{Example}
\theoremstyle{remark}
\newtheorem{remark}[theorem]{Remark}

\newcounter{condition}
\newcommand{\conditionlabel}[2]{%
  \begingroup
  \renewcommand{\thecondition}{#1}%
  \refstepcounter{condition}\label{#2}%
  \endgroup
}

\newcounter{stage}

\newcommand{\stagelabel}[1]{%
  \begingroup
  \refstepcounter{stage}\label{#1}%
  \endgroup
}

\DeclareMathOperator{\Ran}{Ran}
\DeclareMathOperator{\sgn}{sgn}
\DeclareMathOperator{\supp}{supp}
\DeclareMathOperator{\ind}{ind}
\newcommand{\R}{\mathbb{R}}
\newcommand{\C}{\mathbb{C}}
\newcommand{\Z}{\mathbb{Z}}
\newcommand{\N}{\mathbb{N}}
\newcommand{\Sph}{\mathbb{S}}
\newcommand{\Hh}{\widehat{H}}
\newcommand{\Hil}{\mathcal{H}}
\newcommand{\Kc}{\mathcal{K}}
\newcommand{\F}{\mathcal{F}}
\newcommand{\Zc}{\mathcal{Z}}
\newcommand{\Ch}{\mathcal{C}}
\newcommand{\Wc}{\mathcal{W}}
\newcommand{\Pc}{\mathcal{P}}
\newcommand{\Herm}{\mathrm{Herm}}
\newcommand{\norm}[1]{\lVert #1\rVert}
\newcommand{\abs}[1]{\lvert #1\rvert}
\newcommand{\ip}[2]{\langle #1,#2\rangle}
\newcommand{\dd}{\,\mathrm{d}}
\newcommand{\Rea}{\mathrm{Re}\,}
\newcommand{\Ima}{\mathrm{Im}\,}
\newcommand{\Tm}{\mathscr{T}}
\newcommand{\Tf}{\mathfrak{T}}
\newcommand{\Gr}{\mathscr{G}}
\newcommand{\ba}{\mathbf{a}}
\newcommand{\eps}{\varepsilon}
\newcommand{\Oext}{O_{\rm ext}}
\newcommand{\defterm}[1]{\textbf{\textit{#1}}}

\begin{document}

\title{Inverse scattering theory for fully confined interface Hamiltonians}

\author{Guillaume Bal\thanks{Departments of Statistics and Mathematics and CCAM, University of Chicago, guillaumebal@uchicago.edu}
\and Xixian Wang\thanks{Division of Mathematical Sciences, School of Physical and Mathematical Sciences, Nanyang Technological University, Singapore. xixian001@e.ntu.edu.sg}
\and Zhongjian Wang\thanks{Division of Mathematical Sciences, School of Physical and Mathematical Sciences, Nanyang Technological University, Singapore. zhongjian.wang@ntu.edu.sg (Corresponding)}}
\date{}
\maketitle

\begin{abstract}
This paper concerns the inverse scattering theory of waveguides confined by their spectral structure, such as interfaces separating two-dimensional topological insulators. The data are the scattering coefficients between propagating guided modes on an unbounded set of energies. Under a modal completeness condition and a pair observability condition on the unperturbed operator, we show that these data determine the resolvent of the perturbed operator outside a slab containing the perturbation. High-energy wave packets with logarithmic damping then reduce the problem to the inversion of ray transforms. For Dirac interface models, we recover matrix-valued perturbations up to an unavoidable local gauge transformation, in many cases from transmission in one direction only. Klein--Gordon, higher-order and higher-spin waveguides are treated in the Supplementary Material. When some modes never propagate at the same energy, pair observability fails. Under additional hypotheses, the data still determine this resolvent within groups of modes linked by the measurements, and they acquire an additional global gauge symmetry. In particle--hole models, we recover the diagonal potentials and the modulus of the coupling, but not its global phase, and we show that some phase information is invisible at high energies while present in the exact data.
\end{abstract}



\section{Introduction}\label{sec:intro}

This paper concerns the inverse scattering theory of one-dimensional interfaces separating two-dimensional insulating bulks, in the context of topological
insulators, see, e.g., \cite{BH13,DMV17,PSB16,SA17,Vol03,Wit16} for applications in condensed matter physics, photonics, and the geophysical sciences. The waveguide
generated near such an interface supports a quantized asymmetric transport of topological origin, which is robust to perturbations \cite{Bal19a,Bal19b,Bal25,BW24}. A
perturbation localized near a point of the interface scatters the guided channels, and the measured scattering coefficients describe transmission and reflection between these channels. Stationary scattering theory for Dirac mass-wall guides is developed in \cite{CB25}. Efficient algorithms to compute these coefficients are
proposed in \cite{BHW23}. The inverse scattering problem consists of determining the perturbation from these scattering data.

In \cite{BWW26}, we considered a Dirac system with a linear mass wall and analyzed the linearized inverse problem: for scalar short-range perturbations, the
linearized scattering map is injective and stable in an explicit Fourier-domain sense. For Hermitian perturbations with a finite transverse Hermite expansion, the \emph{linearized} data recover the gauge-invariant Fourier components at admissible nonzero longitudinal frequencies. An important feature identified there is that transmission between distinct transverse levels probes increasingly low longitudinal frequencies as the energy increases. The present paper addresses the \emph{nonlinear} inverse problem with scattering coefficients measured on suitable unbounded energy sets and extends the analysis for a general class of confined interface Hamiltonians and perturbations.

Inverse scattering problems have been studied extensively for constant-coefficient backgrounds \cite{CK98,Isa06} and for one-dimensional systems \cite{BC84}. The reconstruction of potentials from the high-energy behavior of scattering data through X-ray transforms goes back to the 
time-dependent high-velocity method of \cite{EW95}, and was extended to magnetic potentials \cite{Ari97}, Dirac operators \cite{Jun97} and the Aharonov--Bohm effect \cite{BW09}.
Related reductions to attenuated ray transforms by Gaussian beams appear in the Calderón problem \cite{DKLS16}, and non-abelian light-ray transforms of connections
in hyperbolic problems \cite{CLOP22}. The method developed below may be seen as a stationary version of this high-velocity approach, adapted to waveguides.
Much less is known when some of the physical dimensions are confined, as for waveguides, see \cite{AGL11,BFR23,IKL10} for second-order equations
with geometric confinement. In the interface setting, the confinement is not geometric but spectral: the transverse operator has compact resolvent, and the fibers
of the Hamiltonian in the longitudinal momentum escape every compact energy window. This full confinement (\ref{cond:full-confinement}) makes the set of guided channels finite at every
noncritical energy. The stationary method requires the full exterior field, including its evanescent components. A central question is therefore whether scattering measurements between propagating channels suffice to determine this field.

\paragraph{Method of reconstruction.}\leavevmode
\[
\underbrace{S_V(E),\ E\in I}_{\substack{\text{measured scattering}\\\text{coefficients}}}
\xrightarrow[\text{(\ref{cond:MC}), (\ref{cond:O})}]{\textbf{(\ref{stage:A})}}
\underbrace{1_{\Oext}R_V(z)1_{\Oext}}_{\text{exterior resolvent}}
\xrightarrow[\text{(\ref{cond:constant-principal})--(\ref{cond:coefficient-regularity})}]{\textbf{(\ref{stage:B})}}
\underbrace{\text{ray transforms}}_{\text{integral geometry}}
\xrightarrow{\textbf{(\ref{stage:C})}}
V\ \text{mod gauge}.
\]
The diagram corresponds to measurements of the full scattering matrix $S_V(E)$.
The resolvent is $R_V(z)=(H_0+V-z)^{-1}$, and $\Oext=O_L\cup O_R$ is the exterior of a slab containing $\supp V$, with $O_L=\{x<-L\}$ and $O_R=\{x>L\}$.

\stagelabel{stage:A}\emph{Stage~(\ref{stage:A})} uses the holomorphic \emph{channel scattering operator} to continue the measured scattering coefficients from noncritical real energies into the upper half-plane.
For $(\rho,\varsigma)\in\{L,R\}^2$, the measured scattering coefficients from the source side $\varsigma$ to the receiver side $\rho$ determine the corresponding exterior resolvent block $1_{O_\rho}R_V(z)1_{O_\varsigma}$ for every $z\in\C_+$ (Theorem~\ref{thm:A}).

\stagelabel{stage:B}\emph{Stage~(\ref{stage:B})} tests the exterior resolvent identity with \emph{damped wave packets} and adjoint packets generated at opposite ends of the slab.
Using only transmission in the traveling direction, we obtain non-abelian transport data and weighted ray transforms (Theorem~\ref{thm:raydata}). Higher-order terms in the packet pairing yield further identities used in the recovery proofs (Section~\ref{sec:higher-pairings}).

\stagelabel{stage:C}\emph{Stage~(\ref{stage:C})} converts the ray data obtained in stage~(\ref{stage:B}) into recovery results for the individual models, with the corresponding gauge ambiguities.
The tools are those of \emph{integral geometry}: the Fourier slice theorem for ordinary ray transforms, and the injectivity results for attenuated and non-abelian ray transforms of connections and Higgs fields \cite{PSU12}. These results are listed in Section~\ref{sm:integral-geometry} of the Supplementary Material.

Pair observability fails in natural examples. When the channels split into groups that never meet in a measurement, we show that, under additional hypotheses, the data still determine the exterior resolvent within each group, and that independent constant phase shifts of the groups preserve the data (Theorem~\ref{thm:Opartial}). These global gauge transformations are not local gauges, so pair observability cannot simply be dropped in Theorem~\ref{thm:A}. Particle--hole guides are our main example (Section~\ref{sec:KGmKG}). Particles and holes propagate at opposite ends of the energy axis, so no measured channel pair joins them. The data then determine the exterior resolvent separately for particles and for holes, but not the global phase of their coupling.

\paragraph{Organization of the paper.} Section~\ref{sec:setting} introduces the confined operators and scattering data, then states the exterior resolvent identity, its extension when pair observability fails, the ray identities, and the recovery results, together with their hypotheses.
Section~\ref{sec:A} proves the exterior resolvent identities in Theorems~\ref{thm:A} and~\ref{thm:Opartial}, and Section~\ref{sec:B} proves the ray identities (Theorem~\ref{thm:raydata}).
Section~\ref{sec:C} applies these identities to Dirac and particle--hole guides.
Additional model applications, including higher-spin, Klein--Gordon and higher-order scalar guides, and technical proofs are collected in the Supplementary Material.

\paragraph{Conventions.} $D=-i\partial$. Inner products are linear in the first element. $X=(x,y)\in\R^2$, $\Kc=L^2(\R_y;\C^n)$, $\Hil=L^2(\R_x;\Kc)=L^2(\R^2;\C^n)$, and
$\F$ is the Fourier transform in $x$. Subscripts specify the inner-product space. Pairings labeled $\Hil$ also denote the same integral pairing when one factor is a compactly supported $L^2$ function and the other is locally $L^2$. For $g\in L^2$ supported in a half-line in $x$, $\hat g(\zeta)=\int e^{-i\zeta x}g(x)\dd x$ is holomorphic in the corresponding
half-plane. $\sigma_0=I_2$ and $\sigma_1,\sigma_2,\sigma_3$ are the Pauli matrices. $\C_\pm=\{\pm\Ima z>0\}$. We place the energy variable first in the residue $\Pi(z,\zeta)$ of Section~\ref{sec:hyps} and the operators $\Tf_V(z;\eta,\zeta)$ and $\Tm_V(z;\eta,\zeta)$ defined in Section~\ref{sec:channels}; $\eta$ is the outgoing momentum and $\zeta$ the incoming momentum.

\section{Setting and main results}\label{sec:setting}\label{sec:results}

\subsection{Confined waveguides and scattering data}\label{sec:settings}\label{sec:free}\label{sec:locality}\label{sec:data}

We consider a known background Hamiltonian, invariant under translations along the guide and confined in the transverse direction, and an unknown perturbation supported in a bounded region.

\paragraph{Background structure and confinement.}

\begin{hypothesis}[Longitudinal fiber structure]\label{hyp:H}
$H_0=\F^{-1}\int^\oplus\Hh(\xi)\dd\xi\,\F$ on $\Hil$, with fibers $\Hh(\xi)=K+\sum_{j=1}^p\xi^jA_j$,
where $K$ is self-adjoint on $\Kc$, each $A_j$ is symmetric with $D(K)\subset D(A_j)$ and $K$-bound $0$, $A_p$ is boundedly invertible, and
\[
\sup_{\xi\in\R}\norm{(\partial_\xi^l\Hh)(\xi)(\Hh(\xi)+i)^{-1}}<\infty,\qquad 1\le l\le p.
\]
\end{hypothesis}

\begin{definition}[Full confinement (FC)]\label{def:FC}\conditionlabel{FC}{cond:full-confinement}
$H_0$ is called \defterm{fully confined} if the following conditions hold:
\begin{enumerate}[label=(F\arabic*),ref=F\arabic*,leftmargin=*]
\item\label{cond:compact-resolvent} $K$ has compact resolvent.
\item\label{cond:spectral-escape} For every compact $J\subset\R$, there is $\Xi_J$ such that
\[
\sigma(\Hh(\xi))\cap J=\emptyset
\qquad\text{for all }\abs\xi\ge\Xi_J.
\]
\end{enumerate}
\end{definition}

Under Hypothesis~\ref{hyp:H} and full confinement (\ref{cond:full-confinement}), the fiber resolvent $(\Hh(\zeta)-z)^{-1}$ is meromorphic in $\zeta$ for fixed $z\notin\R$, and the real fibers have real-analytic eigenvalue branches $\lambda_k(\xi)$. The set $\Zc_{\rm crit}$ of critical values is locally finite, and at each $E\notin\Zc_{\rm crit}$ there are finitely many propagating channels, with momenta $\xi_{\mathsf a}$ and nonzero group velocities $v_{\mathsf a}=\lambda_{k_{\mathsf a}}'(\xi_{\mathsf a})$ (Section~\ref{sec:spectral}).

\paragraph{Differential realization and perturbations.}

Fix closed disks $Q\Subset B$, with $B$ centered at the origin and of radius $r_B$, and choose $L>r_B$. The perturbations are supported in $Q$.

For the differential models, we assume local ellipticity and compatibility of the operator domain with its differential action, in addition to full confinement (\ref{cond:full-confinement}). These conditions supply the local regularity needed to construct the forward scattering framework and estimate the wave packets.

\begin{hypothesis}[Local differential realization]\label{hyp:local}\leavevmode

\par\nobreak\smallskip\noindent\conditionlabel{D}{cond:differential}\textbf{(D)}~$H_0=\sum_{j+k\le\ell}a_{jk}(y)D_x^jD_y^k$ is a differential operator of order $\ell=p$, with smooth matrix coefficients ($W^{1,\infty}_{\rm loc}$ if $\ell=1$), whose
principal symbol $p_\ell(y;\xi,\eta)$ is invertible for $(\xi,\eta)\ne0$, locally uniformly in $y$.\par\smallskip

\par\smallskip\noindent\conditionlabel{L}{cond:local-regularity}\textbf{(L)}~$H^\ell_c\subset D(H_0)$ with the differential action, and interior elliptic regularity holds: for bounded open $\Omega'\Subset\Omega$ there is $C$ with
$\norm u_{H^\ell(\Omega')}\le C(\norm{H_0u}_{L^2(\Omega)}+\norm u_{L^2(\Omega)})$ for $u\in H^\ell_{\rm loc}(\Omega)$.\par\smallskip

\end{hypothesis}

We consider the following compactly supported perturbations:

\par\smallskip\noindent\conditionlabel{P}{cond:lower-order}\textbf{(P)}~\emph{Lower order}: $V=\sum_{\abs\alpha\le\ell-1}v_\alpha(X)D^\alpha$, formally symmetric, $v_\alpha\in W^{\abs\alpha,\infty}$, $\supp v_\alpha\subset Q$.\par\smallskip

The order-zero subclass consists of bounded Hermitian matrix potentials acting by multiplication; it is the whole class when $\ell=1$. Bounded potentials preserve self-adjointness; for differential perturbations of positive order, local regularity (\ref{cond:local-regularity}) and Sobolev interpolation give relative bound zero. Thus $H_V=H_0+V$ is self-adjoint on $D(H_0)$ by the Kato--Rellich theorem \cite[Theorem~X.12]{RS2}. We write $R_V(z)=(H_V-z)^{-1}$ and $R_0=R_{V=0}$.

\paragraph{Block models.}

In the main examples, an orthogonal decomposition of the transverse space reduces the fiber operators to finite matrices. This decomposition gives explicit criteria for full confinement, modal completeness, and pair observability.

\begin{definition}[Block models]\label{def:blocks}
$H_0$ is a \defterm{block model} if $\Kc=\bigoplus_j\Kc_j$ orthogonally, with $\dim\Kc_j<\infty$, $\Kc_j\subset D(K)$, and $K$ and all $A_l$ leaving each $\Kc_j$
invariant, so that $\Hh(\zeta)=\bigoplus_jh_j(\zeta)$ with matrix polynomials $h_j$ whose top coefficient is invertible. It is \defterm{escaping} if for every $M>0$ all
but finitely many blocks satisfy $\sigma(h_j(\xi))\cap[-M,M]=\emptyset$ for all $\xi\in\R$.
\end{definition}

Escaping block models are fully confined (\ref{cond:full-confinement}). Only finitely many blocks can meet a given compact energy window as $\xi$ varies. At $\xi=0$ this gives (\ref{cond:compact-resolvent}). On each of these blocks, the invertible leading coefficient forces all eigenvalues out of the window as $\abs\xi\to\infty$, giving (\ref{cond:spectral-escape}).
The transverse eigenfunctions give the blocks for scalar Klein--Gordon guides and their particle--hole doubles; graded Dirac operators also admit finite blocks.

\paragraph{Measured scattering coefficients.}

At $E\notin\Zc_{\rm crit}$, write $\Ch_+(E)$ and $\Ch_-(E)$ for the right- and left-moving channels. A stationary scattering solution has an incoming part, made of right-movers on the
left and left-movers on the right, and an outgoing part, made of left-movers on the left and right-movers on the right. In \emph{unit-flux} frames built from analytic eigenvectors,
the stationary scattering matrix maps incoming to outgoing complex amplitudes and has four blocks:
\[
S_V(E)=\begin{pmatrix}R^L_V(E)&T^-_V(E)\\ T^+_V(E)&R^R_V(E)\end{pmatrix},
\]
where $T^+_V$ (left to right) maps $\Ch_+$ to $\Ch_+$, $T^-_V$ (right to left) maps $\Ch_-$ to $\Ch_-$, and the reflection blocks $R^L_V$ (from the left back to the left) and
$R^R_V$ (from the right back to the right) map $\Ch_+$ to $\Ch_-$ and $\Ch_-$ to $\Ch_+$.
\par\smallskip\noindent\conditionlabel{Dat}{cond:data}\emph{Measurement convention (Dat).} Let $I\subset\R$ be an open set of measurement energies. The measured scattering coefficients are the entries
$S_{\mathsf a\mathsf b,V}(E)$ of the scattering matrix, known with their phases for a.e.\ $E\in I\setminus\Zc_{\rm crit}$ and all $(\mathsf a,\mathsf b)\in\Pc(E)$.
Here $\Pc(E)$ is a prescribed set of \emph{measured pairs}, with $\mathsf a$ outgoing and $\mathsf b$ incoming, and is locally constant in $E$. Each channel index specifies a momentum branch and a polarization in the chosen unit-flux frame. Different polarization indices on the same branch label distinct channels.\par\smallskip

For measurements of the \emph{full scattering matrix}, $\Pc(E)$ consists of all pairs. Many of our results require only the \emph{left-to-right transmission block}, for which
$\Pc(E)=\Ch_+(E)\times\Ch_+(E)$. See \cite{CB25} for the stationary construction in Dirac mass-wall guides.

\subsection{Observability and the exterior resolvent}\label{sec:hyps}\label{sec:MC}\label{sec:O}

The scattering data only involve propagating channels at real energies, whereas the exterior resolvent acts on arbitrary sources outside the slab and also involves
evanescent modes. Two conditions bridge this gap. \emph{Pair observability} allows us to recover, by analytic continuation, the couplings between complex channels.
\emph{Half-line modal completeness} then shows that these couplings determine the fields outside the slab. The first condition depends on the dispersion relations, on
the measurement energies and on the measured coefficients. The second only depends on $H_0$.

Throughout this subsection, assume Hypothesis~\ref{hyp:H}, full confinement (\ref{cond:full-confinement}), and the measurement convention (\ref{cond:data}).

For $z\in\C_+$, define the \defterm{complex channel momenta} by
\[
\Sigma(z)=\{\zeta\in\C:\ \ker(\Hh(\zeta)-z)\neq\{0\}\}.
\]
The set $\Sigma(z)$ records distinct momenta; $\ker(\Hh(\zeta)-z)$ is the transverse polarization space at $\zeta$.
Set $\Sigma_R(z)=\Sigma(z)\cap\C_+$ and $\Sigma_L(z)=\Sigma(z)\cap\C_-$. For $\zeta$ in these sets, the channel modes $e^{i\zeta x}u$, $u\in\ker(\Hh(\zeta)-z)$, decay to the right and left, respectively.
Self-adjointness of $\Hh(\xi)$ for real $\xi$ excludes real momenta at $z\in\C_+$. A point $(z,\zeta)$ on the momentum curve is \defterm{simple} if this curve is locally a holomorphic graph over $z$ and $\zeta$ is a simple pole of $(\Hh(\cdot)-z)^{-1}$. Write $\Pi(z,\zeta)$ for its residue. A simple pole may have a residue of rank greater than one when identical branches occur with multiplicity.
Fix an open connected $\Wc\subset\C_+$ with countable complement in $\C_+$ over which all points $(z,\zeta)$ are simple.
A \defterm{branch} is a connected component of $\{(z,\zeta):z\in\Wc,\ \zeta\in\Sigma(z)\}$.

For an ordered \defterm{side pair} $(\rho,\varsigma)\in\{L,R\}^2$, $\rho$ denotes the receiver side and $\varsigma$ the source side. Denote the opposite sides by $\bar\rho$ and $\bar\varsigma$. The corresponding outgoing and incoming momenta form the momentum-pair curve
\[
\mathfrak F_{\rho\varsigma}
=\{(z,\eta,\zeta):z\in\Wc,\ \eta\in\Sigma_\rho(z),\ \zeta\in\Sigma_{\bar\varsigma}(z)\}.
\]
Here $\eta$ is the outgoing momentum and $\zeta$ the incoming momentum. Since an incident channel travels away from its source side $\varsigma$, its analytically continued momentum lies in $\Sigma_{\bar\varsigma}(z)$. For left-to-right transmission, for example, both momenta lie in $\Sigma_R(z)$.

\paragraph{Pair observability.}

Analytic continuation takes place on the momentum-pair curve
$\mathfrak F_{\rho\varsigma}$. Even if both branches propagate at some real
energies, their interaction may remain unmeasured because they never
propagate at a common energy.

For a momentum germ $\eta$, let $\mathcal A_\eta$ denote all channel indices with that germ, including every polarization.
A \defterm{measured arc} consists of an open interval $J\subset I\setminus\Zc_{\rm crit}$ and two analytic momentum branches $\eta,\zeta$, outgoing toward $\rho$ and incoming from $\varsigma$, such that $\mathcal A_\eta\times\mathcal A_\zeta\subset\Pc(E)$ for every $E\in J$. Thus the full polarization matrix for this momentum pair is measured on $J$.
A connected component of $\mathfrak F_{\rho\varsigma}$ is \defterm{observed} if it contains the germ $(z,\eta(z),\zeta(z))$ issuing from such an arc, for nearby $z\in\Wc$.

\begin{definition}[Pair observability (O)]\label{def:O}
\conditionlabel{O}{cond:O-pair}\textbf{(O\textsuperscript{$\rho\varsigma$})}~Every connected component of $\mathfrak F_{\rho\varsigma}$ is observed.

\noindent\conditionlabel{O}{cond:O}We say that (\ref{cond:O}) holds if (\ref{cond:O-pair}\textsuperscript{$\rho\varsigma$}) holds for all four side pairs.
\end{definition}

For block models, (\ref{cond:O-pair}\textsuperscript{$\rho\varsigma$})
holds if every pair of blocks has a common energy tail contained in $I$
on which all momentum roots of both blocks are real, and all scattering
coefficients for the side pair $(\rho,\varsigma)$ are measured.
Theorem~\ref{thm:Ocrit} proves this criterion and identifies obstructions
to observability.

\paragraph{Modal completeness.}

Modal completeness allows us to pass from equality of the outgoing
coefficients for each incident channel to equality of the corresponding exterior
resolvent blocks.
The receiver condition is a half-line uniqueness principle: a free field
generated by sources on the opposite side vanishes on the receiving
half-line if all its outgoing coefficients vanish.
By duality, the source condition extends identities tested on incident modes
to fields generated by arbitrary sources on the source half-line.

\begin{definition}[Half-line modal completeness (MC)]\label{def:MC}\conditionlabel{MC}{cond:MC}
Fix $z\in\Wc$.

\par\smallskip\noindent\conditionlabel{MC\textsubscript{i}}{cond:MC-receivers}\textbf{(MC\textsubscript{i}\textsuperscript{$\rho$})}~\emph{Receivers on side $\rho$.} For every $a\in\R$ and $g\in\Hil$ supported on side $\bar\rho$ of $a$, if $\Pi(z,\zeta)\hat g(\zeta)=0$ for all $\zeta\in\Sigma_\rho(z)$, then $R_0(z)g=0$ on side $\rho$ of $a$.

\par\smallskip\noindent\conditionlabel{MC\textsubscript{ii}}{cond:MC-sources}\textbf{(MC\textsubscript{ii}\textsuperscript{$\varsigma$})}~\emph{Sources on side $\varsigma$.} For every $b\in\R$ and $h\in\Hil$ supported on side $\bar\varsigma$ of $b$, if
$\int_\R\ip{h(x)}{e^{i\zeta x}u}_{\Kc}\dd x=0$ for all $\zeta\in\Sigma_{\bar\varsigma}(z)$ and $u\in\ker(\Hh(\zeta)-z)$, then $R_0(\bar z)h=0$ on side $\varsigma$ of $b$.

For the side pair $(\rho,\varsigma)$ we require (\ref{cond:MC-receivers}\textsuperscript{$\rho$}) and (\ref{cond:MC-sources}\textsuperscript{$\varsigma$}) on a common subset of $\Wc$ with an accumulation point in $\C_+$. We say that (\ref{cond:MC}) holds if all four side conditions hold on such a set.
\end{definition}

For block models, (\ref{cond:MC}) holds at simple energies, as follows from
the rational form of the free resolvent on each finite-dimensional block
(Proposition~\ref{prop:blocksMC}).

We also use standard forward scattering hypotheses for the analytic
continuation of the measured coefficients and their relation to outgoing
free fields (Hypothesis~\ref{hyp:forward}).

\begin{theorem}[Exterior resolvent identity]\label{thm:A}
Assume Hypothesis~\ref{hyp:H}, (\ref{cond:full-confinement}) and (\ref{cond:data}). For $j=1,2$, let $H_0+V_j$ be self-adjoint on $D(H_0)$, with $V_j:D(H_0)\to L^2(Q)$ bounded in the graph norm of $H_0$. Assume the forward scattering conditions (\ref{cond:analytic-channels})--(\ref{cond:outgoing-modes}) for both perturbations.
Fix a side pair $(\rho,\varsigma)$ satisfying the receiver and source parts of (\ref{cond:MC}) on sides $\rho$ and $\varsigma$, respectively, and (\ref{cond:O-pair}\textsuperscript{$\rho\varsigma$}). If the scattering data of $V_1,V_2$ for this side pair agree for a.e.\ $E\in I$, then
\[
1_{O_\rho}\bigl(R_{V_1}(z)-R_{V_2}(z)\bigr)1_{O_\varsigma}=0\qquad\text{for all }z\in\C_+.
\]
For $z\in\C_-$ the identity holds with $\rho$ and $\varsigma$ interchanged. If $V_1,V_2$ satisfy (\ref{cond:lower-order}), then, with $W=V_1-V_2$, for every $z\in\C_+$, $f\in L^2(O_\varsigma)$ and $g\in L^2(O_\rho)$,
\begin{equation}\label{eq:TI}
\int\bigl(R_{V_2}(\bar z)g\bigr)^*\,W\,R_{V_1}(z)f\dd X=0.
\end{equation}
\end{theorem}

\subsection{Partial observability and global gauge symmetries}\label{sec:Opartial-results}

When pair observability fails, the scattering data may still determine part of the exterior resolvent. To describe which parts, we split the background into \defterm{sectors}: the summands of $H_0$ that no constant matrix commuting with its fibers mixes. More precisely, the sectors are the ranges of the minimal central projections of the algebra $\mathfrak A$ of constant matrices commuting with every fiber $\Hh(\xi)$, $\xi\in\R$ (see \eqref{eq:sector-decomposition}). We choose channel polarizations within each sector.

The \defterm{co-propagation graph} $\Gr$ has the sectors as vertices. Two distinct sectors are adjacent if a measured channel pair at some noncritical energy in $I$ has one channel in each sector. Its connected components are the groups of sectors linked by the measurements. For each connected component $\mathcal J$ of $\Gr$, let $P_{\mathcal J}$ be the orthogonal projection onto the sum of its sectors and $H_{\mathcal J}$ the restriction of $H_0$ to $\Ran P_{\mathcal J}$. The perturbations may couple different connected components of $\Gr$.

Let $G_{\rm glob}$ consist of the unitaries in $\mathfrak A$ that act by a single phase on each connected component of $\Gr$ represented in the measurements, with no restriction on sectors absent from all measured pairs. The phase may vary from one component to another. Since the two channels of a measured pair lie in the same component, these phases cancel in every measured scattering coefficient.

\begin{theorem}[Exterior resolvent identities modulo a global gauge]\label{thm:Opartial}\leavevmode
\begin{enumerate}[label=(\roman*),leftmargin=*,topsep=0.35em,itemsep=0.2em,parsep=0pt]
\item\conditionlabel{i}{thm:Opartial:identity} Fix a connected component $\mathcal J$ of $\Gr$ and a side pair $(\rho,\varsigma)$. Assume the hypotheses of Theorem~\ref{thm:A}, with the corresponding receiver and source conditions of (\ref{cond:MC}) imposed on $H_{\mathcal J}$ and (\ref{cond:O-pair}\textsuperscript{$\rho\varsigma$}) on its momentum-pair curve. If the corresponding scattering coefficients of the full operators $H_{V_1}$ and $H_{V_2}$ agree for a.e.\ $E\in I$, then
\[
1_{O_\rho}P_{\mathcal J}\bigl(R_{V_1}(z)-R_{V_2}(z)\bigr)P_{\mathcal J}1_{O_\varsigma}=0\qquad\text{for all }z\in\C_+.
\]
\item\conditionlabel{ii}{thm:Opartial:gauge} Suppose that the full scattering matrix or its entire left-to-right transmission block is measured, and assume (\ref{cond:differential}) and (\ref{cond:analytic-channels})--(\ref{cond:germ-identity}). A unitary $U\in\mathfrak A$ belongs to $G_{\rm glob}$ if and only if $V\mapsto U^*VU$ preserves the scattering data of every bounded multiplication potential $V$ satisfying (\ref{cond:lower-order}).
\item\conditionlabel{iii}{thm:Opartial:sharp} In the particle--hole guide of Section~\ref{sec:model-results}, a nontrivial constant phase rotation of a nonzero coupling preserves the full scattering matrix and is not a local gauge. For all sufficiently small nonzero multiples of the perturbation, it changes the exterior resolvent.
\end{enumerate}
\end{theorem}
Part~(\ref{thm:Opartial:identity}) is proved in Section~\ref{sec:Ofails}, part~(\ref{thm:Opartial:gauge}) is Proposition~\ref{prop:Gglob}, and part~(\ref{thm:Opartial:sharp}) combines Corollary~\ref{cor:sigma3} and Proposition~\ref{prop:notlocal}. For block models, Propositions~\ref{prop:approxA-blocks} and~\ref{prop:approxA-sectors} bound the error in the exterior resolvent identity when at least one mode in each unobserved pair decays rapidly across the slab.

\subsection{Ray transforms from transmission data}\label{sec:ray-results}

The integral identity \eqref{eq:TI} tests the perturbation difference $W=V_1-V_2$ against fields generated by exterior sources $f,g$. To extract ray data, we choose these sources so that the fields approximate high-energy wave packets traveling through the perturbation. A constant principal symbol and an isolated spectral branch determine their directions and polarizations. Regularity controls the expansion, while ray coverage specifies which directions are available for the subsequent integral-geometric inversion.

We work in the differential setting (\ref{cond:differential})--(\ref{cond:local-regularity}). Write $p_j(A)(X;\xi)$ for the part of the full symbol of a differential operator $A$ that is homogeneous of degree $j$ in $\xi$, and put $p_\ell=p_\ell(H_0)$.

\begin{hypothesis}[Ray construction and coverage]\label{hyp:ray}\leavevmode

\par\nobreak\smallskip\noindent\conditionlabel{B1}{cond:constant-principal}\textbf{(B1)}~\emph{Constant principal symbol.} $p_\ell$ is independent of $X$, and the lower-order coefficients of $H_0$ are smooth.
\par\smallskip\noindent\conditionlabel{B2}{cond:separated-branch}\textbf{(B2)}~\emph{A separated branch crossing the slab.} On an open set $\Theta\subset\Sph^1$, $p_\ell(\theta)$ has a smooth, isolated eigenvalue $\lambda(\theta)\ne0$ of constant multiplicity $d$, with spectral projection $P(\theta)$. The group velocity $\nabla\lambda(\theta)$ of its degree-$\ell$ homogeneous extension has nonzero $x$-component. Write $c(\theta)=\abs{\nabla\lambda(\theta)}$ and $\omega(\theta)=\nabla\lambda(\theta)/c(\theta)$.
\par\smallskip\noindent\conditionlabel{B3}{cond:ray-coverage}\textbf{(B3)}~\emph{Coverage.} The set $\{\omega(\theta):\theta\in\Theta\}$ contains an open set of directions. For non-abelian transforms it contains every unit direction with $\omega_x>0$ if the left-to-right transmission block is measured, and every unit direction with $\omega_x<0$ if the right-to-left transmission block is measured.
\par\smallskip\noindent\conditionlabel{B4}{cond:coefficient-regularity}\textbf{(B4)}~\emph{Regularity.} The coefficients of $V_1,V_2$ are $C^{N_*}$, with $N_*$ as in Lemma~\ref{lem:GO}. For the leading term, $N_*=\ell+1$ suffices.

\end{hypothesis}

Fix $\theta\in\Theta$ and let $P=P(\theta)$ be the spectral projection associated with $\lambda(\theta)$, as in (\ref{cond:separated-branch}). On a ray $\gamma$ of direction $\omega(\theta)$, choose $s_-<s_+$ bracketing the projection of $Q$ onto the ray. The \defterm{compressed subprincipal symbol} $\mathcal V_V=Pp_{\ell-1}(H_V)P$ generates the transport $c\,\partial_sU_V=-i\mathcal V_V U_V$, $U_V(s_-)=I$. The \defterm{transport datum} is $U_V(\gamma)=U_V(s_+)U_0(s_+)^{-1}$, where $U_0$ is the background transport.

\begin{theorem}[Ray data]\label{thm:raydata}
Let $V_1,V_2$ satisfy (\ref{cond:lower-order}), and assume the ray hypotheses (\ref{cond:constant-principal})--(\ref{cond:coefficient-regularity}). Let $W=V_1-V_2$ have order $\ell'$. For parts~(\ref{thm:raydata:transport}) and~(\ref{thm:raydata:weighted}), assume the integral identity \eqref{eq:TI} for the side pair $(R,L)$ if $\omega_x(\theta)>0$, and $(L,R)$ if $\omega_x(\theta)<0$. The following hold on every ray $\gamma$ in direction $\omega(\theta)$.
\begin{enumerate}[label=(\roman*),leftmargin=*,topsep=0.35em,itemsep=0.2em,parsep=0pt]
\item\conditionlabel{i}{thm:raydata:transport} If $\ell'=\ell-1$, the transport data agree, $U_{V_1}(\gamma)=U_{V_2}(\gamma)$.
\item\conditionlabel{ii}{thm:raydata:weighted} If $\mathcal V_{V_1}=\mathcal V_{V_2}$ along $\gamma$, with common transport $U$ (equal to $U_0$ if both $V_j$ have order $<\ell-1$), then
\[
\int_\gamma U^*Pp_{\ell'}(W)(\gamma(s);\theta)PU\dd s=0.
\]
\item\conditionlabel{iii}{thm:raydata:insertions} Let $\mathscr I$ be a differential insertion of order $m\le\ell$ with continuous coefficients supported in $Q$. Take $u_1,u_2$ from \eqref{eq:sources} with $M=0$ in \eqref{eq:packet-accuracy} and $2\eps r_B<c$. If $\int u_2^*\mathscr Iu_1=o(\kappa^m)$ for all transverse profiles and branch polarizations, then
\[
\int_\gamma U_{V_2}^*Pp_m(\mathscr I)(\gamma(s);\theta)PU_{V_1}\dd s=0.
\]
\end{enumerate}
\end{theorem}
Theorem~\ref{thm:raydata} only uses the leading term of the pairing of two wave packets. The next terms, discussed in Section~\ref{sec:higher-pairings}, are needed to recover the mass in Dirac guides and the modulus of the coupling in particle--hole guides.

\subsection{Recovery for Dirac and particle--hole guides}\label{sec:model-results}\label{sec:dirac-results}\label{sec:particle-results}

\paragraph{Dirac guides.}

For a Dirac operator with transverse supersymmetry (Definition~\ref{def:susy}), the known background is
$H_0=(\sigma_3D_x-\sigma_2D_y)\otimes I_r+\sigma_1\otimes M_0(y)$. Write $V_j=\sum_{\mu=0}^3\sigma_\mu\otimes v_{\mu,j}$ with smooth Hermitian coefficients supported in $Q$, and set $\ba_j=v_{3,j}\dd x-v_{2,j}\dd y$ and $M_j=M_0+v_{1,j}$.
The graded block structure gives modal completeness (\ref{cond:MC}) and the forward scattering hypotheses (\ref{cond:analytic-channels})--(\ref{cond:outgoing-modes}). For each pair of blocks, all momentum roots are real for sufficiently large $\abs E$. Thus any open measurement set unbounded above or below gives pair observability for both transmission blocks (Section~\ref{sec:dirac}). The leading term of the pairing determines the electric potential and the connection up to a local unitary gauge. Once these are aligned, the mass is obtained from the next term.

\Needspace{4\baselineskip}
\begin{theorem}[Recovery modulo gauge]\label{thm:Dirac}
If all transmission coefficients in both directions agree for a.e.\ $E$ in an open set $I$ unbounded above or below, then $H_{V_2}=(I_2\otimes g)^{-1}H_{V_1}(I_2\otimes g)$ for a smooth $g:\R^2\to U(r)$ equal to $I$ outside $Q$. The coefficients satisfy
\[
v_{0,2}=g^{-1}v_{0,1}g,\qquad \ba_2=g^{-1}\ba_1g-ig^{-1}dg,\qquad M_2=g^{-1}M_1g.
\]
For $r=1$, the data determine $v_0$ and $v_1$, and determine $(v_2,v_3)$ up to $(-\partial_y\vartheta,\partial_x\vartheta)$ with $\vartheta$ compactly supported.
\end{theorem}
The proof uses only left-to-right transmission when $r=1$. For $r\ge2$ the same one-direction conclusion follows from weak unique continuation for $H_0-z$ on $\R^2\setminus\overline B$ (Corollary~\ref{cor:Diracpartial}).

\paragraph{Particle--hole guides.}

Let $H_0=P_0\otimes\sigma_3$, where $P_0=D_x^2+D_y^2+U(y)$, $U\in C^\infty(\R;\R)$, $U(y)\to\infty$ as $\abs y\to\infty$, and $\mu_0=\min\sigma(D_y^2+U)>0$. For $j=1,2$, write $V_j=\begin{psmallmatrix}v_{+,j}&w_j\\ \bar w_j&v_{-,j}\end{psmallmatrix}$ with $v_{\pm,j}\in L^\infty$ real and $w_j\in W^{2,\infty}$, all supported in $Q$.
Particles and holes form distinct connected components of $\Gr$ (Example~\ref{ex:sigma3O}), and pair observability holds within each sector (Section~\ref{sec:KGmKG}).
By Theorem~\ref{thm:Opartial}(\ref{thm:Opartial:identity}), full left-to-right transmission data on both energy tails determine the two diagonal blocks of $1_{O_R}R_V(z)1_{O_L}$, while $G_{\rm glob}$ acts on the coupling by $w\mapsto e^{i\alpha}w$.
Applying the wave-packet argument separately to the two projected identities, we recover $v_\pm$ at leading order and $\abs w^2$ at the next nonvanishing order.

\begin{theorem}[Recovery of the diagonal potentials and the coupling modulus]\label{thm:sigma3}
Suppose that the full scattering matrix or its left-to-right transmission block is measured on an open set containing neighborhoods of $+\infty$ and $-\infty$. If the scattering data of $V_1,V_2$
coincide, then $v_{+,1}=v_{+,2}$,
$v_{-,1}=v_{-,2}$ and $\abs{w_1}=\abs{w_2}$. Even the full scattering matrix does not determine the global phase of $w$.
\end{theorem}

For real couplings with a connected nonzero set, the remaining ambiguity is a global sign, and for constant-phase couplings it is a global phase. Higher-order identities impose additional constraints on complex couplings. In particular, suppose the coefficients are smooth, $w_1$ has constant phase, and $w_2$ admits a smooth phase lift near their common support. If the scattering data agree, this lift is constant on each connected component of $\{w_1\ne0\}$ (Proposition~\ref{prop:phase-fourth-uniqueness}).

Changing the relative phase of two spatially separated parts of a coupling gives perturbations in different $G_{\rm glob}$ orbits. In the following example, their
scattering coefficients agree to all algebraic orders at high energies away from thresholds, while the exact transmission coefficients distinguish them.

\Needspace{5\baselineskip}
\begin{proposition}[Relative phase beyond all algebraic orders]\label{prop:separated-phase}
Let $H_0=P_0\otimes\sigma_3$, where $P_0=D_x^2+D_y^2+y^2$. Choose nonzero nonnegative $a,b\in C_c^\infty(Q)$ with $\abs{x-x'}\ge d>0$ whenever $(x,y)\in\supp a$ and $(x',y')\in\supp b$. For $t,\alpha\in\R$, set $w_\alpha=a+e^{i\alpha}b$ and $V_{t,\alpha}=\begin{psmallmatrix}0&tw_\alpha\\t\bar w_\alpha&0\end{psmallmatrix}$, and denote the corresponding scattering matrix by $S_{t,\alpha}(E)$ in a fixed flux-normalized free-channel basis.
\begin{enumerate}[label=(\roman*),leftmargin=*,topsep=0.35em,itemsep=0.2em,parsep=0pt]
\item\conditionlabel{i}{prop:separated-phase:orbits} All $w_\alpha$ have the same modulus. For $t\ne0$, the potentials $V_{t,\alpha}$ and $V_{t,\beta}$ lie in the same $G_{\rm glob}$ orbit if and only if $\alpha-\beta\in2\pi\Z$.
\item\conditionlabel{ii}{prop:separated-phase:asymptotics} Fix $t\in\R$, $0<\gamma<1$ and $0<\delta<1$. There exist $C,E_*>0$ such that every scattering-matrix entry satisfies
\begin{equation}\label{eq:separated-scattering-bound}
\abs{\bigl(S_{t,\alpha}(E)-S_{t,\beta}(E)\bigr)_{\mathsf a\mathsf b}}
\le Ct^2\abs{e^{i\alpha}-e^{i\beta}}
\frac{e^{-\gamma d\sqrt{1+\abs E}}}{1+\abs E}
\end{equation}
whenever $\abs E\ge E_*$ and $\operatorname{dist}(\abs E,\{2j+1:j\ge0\})\ge\delta$. The constants are uniform in $\alpha,\beta$ and the propagating channels $\mathsf a,\mathsf b$. In particular, these differences are $O(\abs E^{-N})$ for every $N>0$.
\item\conditionlabel{iii}{prop:separated-phase:exact} There is $t_0>0$ such that, for every $0<\abs t<t_0$, the left-to-right transmission blocks of $V_{t,0}$ and $V_{t,\pi}$ differ on every positive-energy tail.
\end{enumerate}
\end{proposition}

\section{From scattering coefficients to the exterior resolvent}\label{sec:A}

In this section, we prove Theorem~\ref{thm:A} and parts~(\ref{thm:Opartial:identity}) and~(\ref{thm:Opartial:gauge}) of Theorem~\ref{thm:Opartial}.

\subsection{Spectral preliminaries}\label{sec:spectral}

Under Hypothesis~\ref{hyp:H}, the common domain $D(K)$ and relative bounds make $\zeta\mapsto\Hh(\zeta)$ a holomorphic family of type (A). By (\ref{cond:compact-resolvent}), each fiber has compact resolvent \cite[VII.2]{Kat80}, ruling out continuous transverse spectrum.
For fixed $z\notin\R$, analytic Fredholm theory gives a meromorphic fiber resolvent $(\Hh(\zeta)-z)^{-1}$ in $\zeta$, with finite-rank principal parts and no real poles.

For real $\xi$, the eigenvalue branches $\lambda_k(\xi)$ and an orthonormal eigenbasis can be chosen real analytic in $\xi$ \cite[VII.3]{Kat80}. The $l=1$ bound in Hypothesis~\ref{hyp:H} controls the variation of $\lambda_k$ with $\xi$.
Condition (\ref{cond:spectral-escape}) rules out flat bands, including Landau levels, and restricts the momenta in any compact energy window to a compact interval. By compactness of the fiber resolvents and local analytic perturbation theory, only finitely many branches meet the window. Each is nonconstant and hence has only finitely many critical points on that interval.
The critical values $\Zc_{\rm crit}=\{\lambda_k(\xi):\xi\in\R,\ \lambda_k'(\xi)=0\}$ therefore form a locally finite set. At each $E\in\R\setminus\Zc_{\rm crit}$, the dispersion relations $\lambda_k(\xi)=E$ give finitely many propagating channels, counted with multiplicity. For a channel $\mathsf a$ with momentum $\xi_{\mathsf a}$, the sign of the group velocity $v_{\mathsf a}=\lambda_{k_{\mathsf a}}'(\xi_{\mathsf a})$ determines the direction of propagation.

\subsection{Analytic continuation of scattering coefficients}\label{sec:forward}\label{sec:channels}

The curves $\mathfrak F_{RL}$ and $\mathfrak F_{LR}$ correspond to transmission ($T^+$ and $T^-$), and $\mathfrak F_{LL}$ and $\mathfrak F_{RR}$ to reflection ($R^L$ and $R^R$).

For $z\notin\R$ define the \emph{transition operator} $T_V(z)=V-VR_V(z)V$. Under the hypotheses of Theorem~\ref{thm:A}, $H_0$ and $H_V$ have equivalent graph norms, so $T_V(z):D(H_0)\to L^2(Q)$ depends holomorphically on $z$. Under (\ref{cond:lower-order}), $T_V(z)$ also maps $H^\ell_{\rm loc}$ continuously into $L^2(Q)$.

For $\phi=e^{i\zeta x}a$ with $a\in D(K)$, set $T_V(z)\phi=T_V(z)(\chi\phi)$, where $\chi\in C_c^\infty(\R)$ equals one on $[-L,L]$. Hypothesis~\ref{hyp:H} gives $\chi\phi\in D(H_0)$. This is independent of $\chi$ since symmetry and $\Ran V\subset L^2(Q)$ imply $Vu=0$ for $u\in D(H_0)$ vanishing on $Q$.

For $(z,\eta,\zeta)\in\mathfrak F_{\rho\varsigma}$ and $a\in\Ran\Pi(z,\zeta)$, set
\[
\Tf_V(z;\eta,\zeta)a=\int e^{-i\eta x}\bigl[T_V(z)(e^{i\zeta\cdot}a)\bigr](x)\dd x,\qquad \Tm_V(z;\eta,\zeta)=\Pi(z,\eta)\,\Tf_V(z;\eta,\zeta)\,\Pi(z,\zeta).
\]
The \defterm{channel scattering operator} $\Tm_V$ is holomorphic on each $\mathfrak F_{\rho\varsigma}$ since $T_V(z)$ and the residues vary holomorphically and the integral is over a fixed compact interval.

\begin{hypothesis}[Forward scattering]\label{hyp:forward}\leavevmode

\par\smallskip\noindent\conditionlabel{S1}{cond:analytic-channels}\textbf{(S1)}~\emph{Analytic channels.} At each $E_*\notin\Zc_{\rm crit}$ the channel data $\xi_\mathsf a(z)$, $e_\mathsf a(z)=e_{k_\mathsf a}(\xi_\mathsf a(z))$ and $n_\mathsf a(z)$ extend holomorphically to a disk $D_\delta$ centered at $E_*$. On $D_\delta\cap\R$, the normalization is $n_\mathsf a=\abs{v_\mathsf a}^{-1/2}$ and the eigenvectors with the same momentum germ form an orthonormal frame. For nonreal $z\in D_\delta$, $\sgn(\Ima\xi_\mathsf a(z))=\sgn(v_\mathsf a)\sgn(\Ima z)$. In $D_\delta\cap\C_+$ the momenta of right- and left-moving channels thus lie in $\Sigma_R(z)$ and $\Sigma_L(z)$, respectively.
\par\smallskip\noindent\conditionlabel{S2}{cond:coefficient-continuation}\textbf{(S2)}~\emph{Continuation of scattering coefficients.} Each scattering coefficient $S_{\mathsf a\mathsf b,V}(z)$ is holomorphic on $D_\delta\cap\C_+$, meromorphic on $D_\delta$, and equals the physical
coefficient on $D_\delta\cap\R$ outside a locally finite set.
\par\smallskip\noindent\conditionlabel{S3}{cond:germ-identity}\textbf{(S3)}~\emph{Germ identity.} For outgoing and incoming momentum germs $\eta$ and $\zeta$, respectively,
\[
\Tm_V(z;\eta,\zeta)=
\sum_{\substack{\mathsf a\in\mathcal A_\eta\\\mathsf b\in\mathcal A_\zeta}}
c_{\mathsf a\mathsf b}(z)\bigl(S_{\mathsf a\mathsf b,V}(z)-\delta_{\mathsf a\mathsf b}\bigr)
e_\mathsf a(z)e_\mathsf b(\bar z)^*.
\]
The rows $e_\mathsf b(\bar z)^*$ are dual to the holomorphic frames in (\ref{cond:analytic-channels}). The factors $c_{\mathsf a\mathsf b}$ are holomorphic, nonvanishing and independent of $V$, with $c_{\mathsf a\mathsf b}=in_\mathsf a n_\mathsf b$ for $T^+$.
\par\smallskip\noindent\conditionlabel{S4}{cond:outgoing-modes}\textbf{(S4)}~\emph{Free outgoing fields.} Let $z\in\C_+$ and $g\in L^2$. If $g$ is supported in $\{x<a\}$, the component of $R_0(z)g$ on $\{x>a\}$ at a simple momentum $\zeta\in\Sigma_R(z)$ is $ie^{i\zeta x}\Pi(z,\zeta)\hat g(\zeta)$. If $g$ is supported in $\{x>b\}$, the corresponding component on $\{x<b\}$ at a simple momentum $\zeta\in\Sigma_L(z)$ is $-ie^{i\zeta x}\Pi(z,\zeta)\hat g(\zeta)$. The coordinates of each amplitude in the chosen polarization basis are the channel coefficients.\par\smallskip

\end{hypothesis}

\subsection{Proof of the exterior resolvent identity}\label{sec:slab}
\begin{proof}[Proof of Theorem~\ref{thm:A}]
Write $R_j=R_{V_j}$, $T_j=T_{V_j}$ and $\Tm_j=\Tm_{V_j}$.

\conditionlabel{1}{step:A-continuation}\emph{Step 1 (continuation in energy).} On a measured arc $J$ for $(\eta,\zeta)$, the scattering coefficients of $V_1$ and $V_2$ agree a.e.\ for all indices in $\mathcal A_\eta\times\mathcal A_\zeta$. By (\ref{cond:coefficient-continuation}), these finitely many entries are holomorphic for both perturbations on some disk $D'$ centered on $J$ with $D'\cap\R\subset J$. They agree on $D'$ by the identity theorem. Hence (\ref{cond:germ-identity}) gives $\Tm_1=\Tm_2$ on the germ issuing from $J$ and, by continuation, on its component. By (\ref{cond:O-pair}\textsuperscript{$\rho\varsigma$}), equality holds throughout $\mathfrak F_{\rho\varsigma}$.

\conditionlabel{2}{step:A-completeness}\emph{Step 2 (modal completeness).} Fix $z\in\Wc$ at which the required parts of (\ref{cond:MC}) hold. The symmetry of $V_j$ and the identity $R_j(z)^*=R_j(\bar z)$ give $\ip{T_j(z)u}{v}_{\Hil}=\ip{u}{T_j(\bar z)v}_{\Hil}$ for $u,v\in D(H_0)$. By the cutoff argument above, this also holds when either argument is a free mode.
For $f\in L^2(O_\varsigma)$ and $g\in L^2(O_\rho)$, the identity $R_j=R_0-R_0T_jR_0$ gives
\[
\ip{(R_1-R_2)(z)f}{g}_{\Hil}=-\ip{(T_1-T_2)(z)R_0(z)f}{R_0(\bar z)g}_{\Hil}=-\ip{f}{R_0(\bar z)h}_{\Hil},
\]
where $h=(T_1-T_2)(\bar z)R_0(\bar z)g$. For $\zeta\in\Sigma_{\bar\varsigma}(z)$ and $a\in\Kc$, set $\phi=e^{i\zeta x}\Pi(z,\zeta)a$ and $k=(T_1-T_2)(z)\phi$. Since $k$ is supported in $Q$, (\ref{cond:outgoing-modes}) and Step~\ref{step:A-continuation} give the outgoing coefficient vectors $\pm i(\Tm_1-\Tm_2)(z;\eta,\zeta)a=0$ of $R_0(z)k$ for all $\eta\in\Sigma_\rho(z)$. Hence (\ref{cond:MC-receivers}\textsuperscript{$\rho$}) gives $R_0(z)k=0$ on $O_\rho$.

It follows that $\int_\R\ip{h(x)}{\phi(x)}_{\Kc}\dd x=\ip{g}{R_0(z)k}_{\Hil}=0$ for every such $\phi$. By (\ref{cond:MC-sources}\textsuperscript{$\varsigma$}), $R_0(\bar z)h=0$ on $O_\varsigma$, so the resolvent pairing vanishes. The identity holds on a set with an accumulation point in $\C_+$, hence throughout $\C_+$ by analyticity. Taking adjoints gives the identity on $\C_-$ with the sides interchanged.

For $V_1,V_2$ satisfying (\ref{cond:lower-order}), the resolvent identity $R_1-R_2=-R_2 W R_1$ and $R_2(z)^*=R_2(\bar z)$ give, for every $z\notin\R$ and $f,g\in\Hil$,
\begin{equation}\label{eq:resolvent-pairing}
\ip{(R_{V_1}-R_{V_2})(z)f}{g}_{\Hil}=-\int\bigl(R_{V_2}(\bar z)g\bigr)^*\,W\,R_{V_1}(z)f\dd X.
\end{equation}
The exterior resolvent identity makes the left-hand side zero for $z\in\C_+$, $f\in L^2(O_\varsigma)$ and $g\in L^2(O_\rho)$, proving \eqref{eq:TI}.
\end{proof}

\begin{corollary}[Full scattering matrix]\label{cor:Afull}
Under the hypotheses of Theorem~\ref{thm:A} for all four side pairs, equality of the full scattering matrices a.e.\ on $I$ gives $1_{\Oext}(R_{V_1}-R_{V_2})(z)1_{\Oext}=0$ for $z\notin\R$. Under the hypotheses for $(R,L)$ alone, equality of the left-to-right transmission blocks a.e.\ on $I$ gives $1_{O_R}(R_{V_1}-R_{V_2})(z)1_{O_L}=0$ for $z\in\C_+$.
\end{corollary}

\begin{proposition}[Extension by unique continuation]\label{prop:UCPext}
Write $\Omega=\R^2\setminus\overline B$. Assume the conclusion of Theorem~\ref{thm:A} for $(R,L)$ and weak unique continuation in $\Omega$ for $H^\ell_{\rm loc}$ solutions of $(H_0-z)u=0$, $z\notin\R$. Then $1_\Omega(R_{V_1}-R_{V_2})(z)1_\Omega=0$ for all $z\notin\R$.
\end{proposition}
\begin{proof}
For $z\in\C_+$ and $f\in L^2(O_L)$, $w=(R_{V_1}-R_{V_2})(z)f$ solves $(H_0-z)w=0$ in $\Omega$ and vanishes on $O_R$, hence throughout the connected set $\Omega$. Taking adjoints gives $1_{O_L}(R_{V_1}-R_{V_2})(\bar z)1_\Omega=0$. Applying unique continuation at $\bar z$ now gives the identity in $\C_-$, and taking adjoints gives it in $\C_+$.
\end{proof}
For the Dirac operators of Definition~\ref{def:susy}, weak unique continuation follows from the Carleman estimate in \cite{BBMW02}.

\subsection{Block criteria and resolvent reconstruction}\label{sec:block-verification}
\begin{proposition}[Forward scattering for escaping block models]\label{prop:forwardblocks}
Let $H_0$ be an escaping block model satisfying (\ref{cond:differential}) and (\ref{cond:local-regularity}), and let $V$ satisfy (\ref{cond:lower-order}). Then (\ref{cond:analytic-channels})--(\ref{cond:outgoing-modes}) hold.
\end{proposition}
The block formulas give (\ref{cond:analytic-channels}) and (\ref{cond:outgoing-modes}). Only finitely many blocks meet a bounded interval about a noncritical energy. Their explicit kernels, together with the holomorphic remainder, give the continuation of the slab-localized free resolvent. Since $V$ has order at most $\ell-1$, interior regularity and compact Sobolev embedding make $f\mapsto[VR_0(z)E_Bf]_B$ a compact holomorphic family on $L^2(B)$, where $E_B$ extends by zero. The analytic Fredholm theorem \cite[Theorem~VI.14]{RS1}, \cite{GS71} gives (\ref{cond:coefficient-continuation}). For details see Section~\ref{sm:forward} of the Supplementary Material.

\begin{proposition}[Modal completeness for block models]\label{prop:blocksMC}
For a block model $H_0$ (Definition~\ref{def:blocks}), all four conditions in (\ref{cond:MC}) hold at every $z\in\C_+$ for which all channel momenta are simple. The exceptional set is at most countable.
\end{proposition}
\begin{proof}
Let $P_j$ project onto $\Kc_j$ and let $g$ be supported in $\{x<a\}$. For $P_jg$ smooth and compactly supported, the Paley--Wiener estimate \cite[Theorem~7.3.1]{Hor83} allows us to close the Fourier contour in $\C_+$ for $x>a$. This gives $(P_jR_0(z)g)(x)=i\sum_\zeta e^{i\zeta x}P_j\Pi(z,\zeta)\hat g(\zeta)$, summed over the distinct upper roots of block $j$. The formula extends by density to all such $g\in L^2$ since each $\hat g(\zeta)$ depends continuously on $g$ and $e^{i\zeta x}\in L^2(a,\infty)$. Thus vanishing coefficients give a zero field on every block. Closing in $\C_-$ gives the left receiver condition. At energy $\bar z$, the residues at $\bar\zeta$ are $\Pi(z,\zeta)^*$, so the orthogonality in (\ref{cond:MC-sources}) makes every coefficient $\Pi(z,\zeta)^*\hat h(\bar\zeta)$ vanish.

Nonsimple points arise when distinct root branches meet within or across blocks. For each block or pair of blocks this occurs only at a discrete set of energies.
\end{proof}
For $D_x^{2q}+K$, $q\ge1$, the blocks are the eigenspaces of $K$. See Section~\ref{sec:graded} for graded Dirac blocks and Proposition~\ref{sm:prop:spinblocks} for spin-$s$ blocks with a linear wall. Direct sums preserve this structure.

Whether (\ref{cond:MC}) holds without a block decomposition remains open under (\ref{cond:full-confinement}). For first-order fibers, Proposition~\ref{sm:prop:localspec} characterizes the right receiver condition by the local spectrum and gives a criterion for (\ref{cond:MC}) using finite-type resolvent bounds in both half-planes and weak unique continuation. Section~\ref{sm:MC} gives a counterexample without confinement.

\begin{definition}[Real roots at an energy end]\label{def:observable-end}
\conditionlabel{A}{cond:observable-end}Block $j$ satisfies (\ref{cond:observable-end}\textsubscript{$\pm$}) if, for some $E_0>0$, all roots of $\det(h_j(\zeta)-E)$ are real whenever $\pm E>E_0$.
\end{definition}

\begin{lemma}[Real roots at high energies]\label{lem:ends}
\leavevmode
\begin{enumerate}[label=(\roman*),leftmargin=*,topsep=0.35em,itemsep=0.2em,parsep=0pt]
\item\conditionlabel{i}{lem:ends:linear} If $A$ has simple nonzero eigenvalues, $\zeta A+B$ satisfies (\ref{cond:observable-end}\textsubscript{$+$}) and (\ref{cond:observable-end}\textsubscript{$-$}).
\item\conditionlabel{ii}{lem:ends:quadratic} The scalar polynomial $c\zeta^2+b\zeta+d$, $c\ne0$, satisfies only (\ref{cond:observable-end}\textsubscript{$\sgn c$}).
\item\conditionlabel{iii}{lem:ends:higher} $\zeta^{2q}+\rho$, $q\ge2$, has $q-1$ upper branches with nonreal limits at every noncritical energy (Example~\ref{sm:ex:higherO}).
\end{enumerate}
At noncritical energies, real limits of upper and lower branches correspond to right- and left-moving channels, respectively.
\end{lemma}
\begin{proof}
(\ref{lem:ends:linear}) With $\zeta=Ew$, the roots in $w$ approach the distinct reciprocals of the eigenvalues of $A$ as $\abs E\to\infty$. For real $E$ the determinant has real coefficients, so each root near a simple real limit must itself be real by conjugation.

\par\smallskip\noindent(\ref{lem:ends:quadratic}) The discriminant $b^2-4c(d-E)$ tends to $+\infty$ as $E\to\sgn(c)\infty$ and to $-\infty$ at the opposite energy end.

\par\smallskip\noindent(\ref{lem:ends:higher}) The upper roots are $(z-\rho)^{1/(2q)}e^{i\pi j/q}$, $0\le j\le q-1$. For $j\ge1$ their arguments lie in $(\pi/q,\pi-\pi/(2q))$.

\par\smallskip\noindent At a real limit $\xi$, the expansion $\zeta(z)=\xi+(z-E)/v+O(\abs{z-E}^2)$ along $z=E+it$, $t\downarrow0$, gives $v>0$ for an upper branch and $v<0$ for a lower branch.
\end{proof}

\begin{theorem}[Pair observability for block models]\label{thm:Ocrit}
Assume the setting of Section~\ref{sec:hyps} with a block model $H_0$.
\begin{enumerate}[label=(\alph*),leftmargin=*,topsep=0.35em,itemsep=0.2em,parsep=0pt]
\item\conditionlabel{a}{thm:Ocrit:sufficient} Suppose each pair of blocks satisfies (\ref{cond:observable-end}\textsubscript{$\pm$}) at a common end of the energy axis, possibly depending on the pair, and $I$ contains a neighborhood of that end. Then (\ref{cond:O-pair}\textsuperscript{$\rho\varsigma$}) holds whenever all coefficients for $(\rho,\varsigma)$ are measured. Full scattering data give (\ref{cond:O}), and full left-to-right transmission data give (\ref{cond:O-pair}\textsuperscript{$RL$}).
\item\conditionlabel{b}{thm:Ocrit:failure} If a component of $\mathfrak F_{\rho\varsigma}$ contains no germ of a propagating pair at any $E\in I\setminus\Zc_{\rm crit}$, then (\ref{cond:O-pair}\textsuperscript{$\rho\varsigma$}) fails. In particular, this occurs if an outgoing branch toward $\rho$ and an incoming branch from $\varsigma$ have disjoint sets of noncritical propagation energies in $I$. Either set may be empty.
\end{enumerate}
\end{theorem}

\begin{proof}
(\ref{thm:Ocrit:sufficient}) Choose a momentum pair in a component $\Gamma$ of $\mathfrak F_{\rho\varsigma}$ and a block for each of its two momenta. Over $\Wc$ the distinct roots of each block form local holomorphic graphs. They stay off the real axis and are bounded over compact energy sets by invertibility of the leading coefficient, so the roots in the required half-plane form a finite covering.
The component of the fiber product through the chosen pair lies in $\Gamma$ and projects onto the connected base $\Wc$. Choose a noncritical $E_*\in I$ sufficiently far along the common energy tail, away from crossings of distinct real momentum branches. All roots of both blocks at $E_*$ are real. Hence near $E_*$, $\Gamma$ contains the continuation of a propagating pair with the required directions (Lemma~\ref{lem:ends}). The measurements include all polarizations at these momenta, even on coincident branches from other blocks, so $\Gamma$ is observed.

\par\smallskip\noindent(\ref{thm:Ocrit:failure}) Such a component is unobserved by Definition~\ref{def:O}. The two branches cover $\Wc$ by the argument in (\ref{thm:Ocrit:sufficient}), so their fiber product is nonempty. Any component of $\mathfrak F_{\rho\varsigma}$ meeting this product lies in it since its images under both coordinate projections are connected. A measured arc would therefore give a common propagation energy.
\end{proof}
On a bounded $I$, only finitely many transverse levels propagate in the harmonic Klein--Gordon guide and the linear Dirac wall. Pairs involving higher levels are unobserved. Even for full scattering data on $I$, the derivative of the scattering map at $V=0$ has an infinite-dimensional kernel (Proposition~\ref{sm:prop:energylimited}).

With data at all energies, a branch may still be evanescent at every noncritical energy, as for $D_x^{2q}+K$, $q\ge2$ (Example~\ref{sm:ex:higherO}), or two branches may propagate on disjoint energy ranges.

\begin{example}[Failure of (\ref{cond:O}) in a particle--hole guide]\label{ex:sigma3O}
Let $P_0=D_x^2+L_y$ and $H_0=P_0\otimes\sigma_3$ with $L_y=D_y^2+U(y)$, $U\to\infty$ and $\mu_0=\min\sigma(L_y)>0$. The blocks are $\pm(\zeta^2+\mu_k)$, with upper roots
$\zeta^+_k(z)=\sqrt{z-\mu_k}$ (particles) and $\zeta^-_k(z)=\sqrt{-z-\mu_k}$ (holes). Particles at levels $k,l$ propagate together for $E>\max\{\mu_k,\mu_l\}$, and holes for $E<-\max\{\mu_k,\mu_l\}$. A same-sector pair is observed when its full polarization matrix is measured on a noncritical interval in $I$ within the corresponding range. A mixed pair
$(\zeta^+_k,\zeta^-_l)$ would require both $E>\mu_k$ and $E<-\mu_l$. Thus every mixed component is unobserved for all four side pairs, regardless of $I$.
\end{example}

\begin{proposition}[Channel representation]\label{prop:modalformula}
Let $H_0$ be an escaping block model and let $V$ satisfy (\ref{cond:lower-order}). Fix $z\in\Wc$, $f\in L^2(O_L)$ and $g\in L^2(O_R)$. Let $P_{\le N}$ be the orthogonal projection onto the first $N$ transverse blocks and set $f_N=P_{\le N}f$, $g_N=P_{\le N}g$. Then
\begin{equation}\label{eq:modalformula}
\ip{(R_V-R_0)(z)f}{g}_{\Hil}=\lim_{N\to\infty}\sum_{\eta,\zeta\in\Sigma^N_R(z)}\ip{\Tm_V(z;\eta,\zeta)\widehat{f_N}(\zeta)}{\widehat{g_N}(\bar\eta)}_{\Kc},
\end{equation}
where $\Sigma^N_R(z)$ is the set of distinct upper roots of these blocks. Under (\ref{cond:O}), Step~\ref{step:A-continuation} of Theorem~\ref{thm:A} determines the right-hand side by continuation along $\mathfrak F_{RL}$.
\end{proposition}
\begin{proof}
The projection $P_{\le N}$ commutes with $R_0$, the residues and their adjoints. Thus only the first $N$ blocks contribute to $R_0(z)f_N$ and $R_0(\bar z)g_N$, even at shared momenta. On $Q$, the component of $R_0(\bar z)g_N$ at $\bar\eta$, $\eta\in\Sigma_R^N(z)$, is $-ie^{i\bar\eta x}\Pi(z,\eta)^*\widehat{g_N}(\bar\eta)$ by the lower half-plane version of (\ref{cond:outgoing-modes}). Expanding both fields and using $\ip{T_V(z)(e^{i\zeta x}a)}{e^{i\bar\eta x}b}_{\Hil}=\ip{\Tf_V(z;\eta,\zeta)a}{b}_{\Kc}$ gives
\begin{align*}
\ip{(R_V-R_0)(z)f_N}{g_N}_{\Hil}
&=-\ip{T_V(z)R_0(z)f_N}{R_0(\bar z)g_N}_{\Hil}\\
&=-\sum_{\eta,\zeta\in\Sigma^N_R(z)}\ip{T_V(z)\bigl(ie^{i\zeta x}\Pi(z,\zeta)\widehat{f_N}(\zeta)\bigr)}{-ie^{i\bar\eta x}\Pi(z,\eta)^*\widehat{g_N}(\bar\eta)}_{\Hil}\\
&=\sum_{\eta,\zeta\in\Sigma^N_R(z)}\ip{\Tm_V(z;\eta,\zeta)\widehat{f_N}(\zeta)}{\widehat{g_N}(\bar\eta)}_{\Kc}.
\end{align*}
Since $f_N\to f$ and $g_N\to g$ in $\Hil$, the boundedness of the resolvents gives \eqref{eq:modalformula}.
\end{proof}
The same calculation gives the other three blocks from $\Tm_V$ on $\mathfrak F_{LR}$, $\mathfrak F_{LL}$ and $\mathfrak F_{RR}$. Theorem~\ref{sm:thm:KG} combines \eqref{eq:modalformula} with the ray limits of Section~\ref{sec:B} to reconstruct a Klein--Gordon potential.

\subsection{Partial observability}\label{sec:Ofails}

\paragraph{Deep components.}

Fix a sequence $z_\kappa\in\Wc$, for instance \eqref{eq:packet-energy}. A component of $\mathfrak F_{\rho\varsigma}$ is \defterm{deep} along $z_\kappa$ if there exists a sequence $\mathfrak d_\kappa>0$ such that, for all sufficiently large $\kappa$, every pair $(z_\kappa,\eta,\zeta)$ in the component satisfies
\[
\max\bigl\{\abs{\Ima\eta},\abs{\Ima\zeta}\bigr\}\ge\mathfrak d_\kappa,
\qquad \frac{\mathfrak d_\kappa}{\log\kappa}\longrightarrow\infty.
\]

\paragraph{Sectors and the co-propagation graph.}

A constant unitary change of frame puts the unital $*$-algebra $\mathfrak A$ of Section~\ref{sec:Opartial-results} and $H_0$ in the form
\begin{equation}\label{eq:sector-decomposition}
\C^n=\bigoplus_iF_i\otimes\C^{m_i},\qquad H_0=\bigoplus_iH_i\otimes I_{m_i},\qquad \mathfrak A=\bigoplus_i I_{F_i}\otimes M_{m_i}(\C).
\end{equation}
Here $M_{m_i}(\C)$ is the full matrix algebra and $H_i$ acts on $L^2(\R^2;F_i)$ with multiplicity $m_i$. Every constant matrix on $F_i$ commuting with $H_i$ is scalar. The sectors are the ranges $F_i\otimes\C^{m_i}$ of the minimal central projections. We keep the sector labels on polarizations even when momentum branches coincide.

With full scattering data, two distinct sectors are adjacent in $\Gr$ exactly when both have propagating channels at a common $E\in I\setminus\Zc_{\rm crit}$. With full left-to-right transmission data the same criterion applies to right-moving channels.
For each connected component $\mathcal J$ of $\Gr$, $P_{\mathcal J}$ projects pointwise onto $\bigoplus_{i\in\mathcal J}F_i\otimes\C^{m_i}$ and $H_{\mathcal J}=\bigoplus_{i\in\mathcal J}H_i\otimes I_{m_i}$.

\begin{definition}[Observability conditions]\label{def:levels}\leavevmode

\par\smallskip\noindent\conditionlabel{O\textsubscript{0}}{cond:O-complete}\textbf{(O\textsubscript{0})}~every component of the momentum-pair curves $\mathfrak F_{\rho\varsigma}$ corresponding to the measured side pairs is observed.

\par\smallskip\noindent\conditionlabel{O\textsubscript{1}}{cond:O-deep}\textbf{(O\textsubscript{1})}~every unobserved component is deep, with a common depth scale $\mathfrak d_\kappa$ and a common lower threshold for $\kappa$.

\par\smallskip\noindent\conditionlabel{O\textsubscript{2}}{cond:O-sectors}\textbf{(O\textsubscript{2})}~every component of a momentum-pair curve whose branches lie in sectors belonging to the same connected component of $\Gr$ is observed or deep.

\par\smallskip\noindent\conditionlabel{O\textsubscript{3}}{cond:O-partial}\textbf{(O\textsubscript{3})}~some unobserved, non-deep component joins branches in the same connected component of $\Gr$.\par\smallskip

\end{definition}

Along a fixed energy sequence, (\ref{cond:O-deep}) implies (\ref{cond:O-sectors}). We obtain no general exterior resolvent identity under (\ref{cond:O-partial}).

\paragraph{Exterior resolvent identities.}

Under the other hypotheses of Theorem~\ref{thm:A}, (\ref{cond:O-complete}) gives an exact identity. For block models, we estimate the error under (\ref{cond:O-deep}).

\begin{proposition}[Approximate exterior resolvent identity for block models]\label{prop:approxA-blocks}
Let $H_0$ be an escaping block model of longitudinal degree $p$, with $\dim\Kc_j\le m_*$ for every block, and let $V_1,V_2$ be bounded multiplication potentials satisfying (\ref{cond:lower-order}). Assume (\ref{cond:analytic-channels})--(\ref{cond:outgoing-modes}). Suppose all left-to-right transmission coefficients of $V_1,V_2$ agree for a.e.\ $E\in I$. Assume (\ref{cond:O-deep}) for $\mathfrak F_{RL}$ along $z_\kappa\in\Wc$ with $\Ima z_\kappa\ge1$, a common depth scale $\mathfrak d_\kappa$ and a common lower threshold for $\kappa$. Let $Q\subset\{\abs x<r_Q\}$, $r_Q<L$, and $\delta=L-r_Q$. Then, for all sufficiently large $\kappa$,
\begin{equation}\label{eq:approxA-block-bound}
\norm{1_{O_R}(R_{V_1}-R_{V_2})(z_\kappa)1_{O_L}}_{\Hil\to\Hil}
\le C e^{-\delta\mathfrak d_\kappa/2},
\end{equation}
where $C$ depends only on $p,m_*$ and $\norm{V_1},\norm{V_2}$. Since $\mathfrak d_\kappa/\log\kappa\to\infty$, the left-hand side is $o(\kappa^{-M})$ for every $M>0$.
\end{proposition}
\begin{proof}
\emph{Shifted resolvent bounds.} Fix $\kappa$ and denote the upper roots of $\det(h_j(\zeta)-z_\kappa)$ by $\zeta_{j,a}$. List each root with its algebraic multiplicity, giving at most $pm_*$ entries. Put $\mathfrak b_j(\zeta)=\prod_a(\zeta-\zeta_{j,a})/(\zeta-\bar\zeta_{j,a})$. Then $\mathfrak b_j(\zeta)(h_j(\zeta)-z_\kappa)^{-1}$ is holomorphic in $\C_+$ and decays at infinity by invertibility of the leading coefficient. On $\R$, $\abs{\mathfrak b_j}=1$ and self-adjointness gives $\norm{(h_j(\xi)-z_\kappa)^{-1}}\le(\Ima z_\kappa)^{-1}$. The maximum modulus principle applied to scalar matrix elements gives the same bound for the product in $\C_+$.

Choose $Y_{j,\kappa}\in[\mathfrak d_\kappa/2,3\mathfrak d_\kappa/4]$ at distance at least $\mathfrak d_\kappa/[8(pm_*+1)]$ from every $\Ima\zeta_{j,a}$. The excluded intervals have total length less than $\mathfrak d_\kappa/4$. On $\Ima\zeta=Y_{j,\kappa}$, the triangle inequality gives $\abs{\zeta-\bar\zeta_{j,a}}\le\abs{\zeta-\zeta_{j,a}}+2Y_{j,\kappa}$, so each inverse Blaschke factor is bounded by $1+2Y_{j,\kappa}/\abs{Y_{j,\kappa}-\Ima\zeta_{j,a}}$. Uniformly in $j$,
\begin{equation}\label{eq:block-shift-resolvent}
\sup_{\xi\in\R}\norm{(h_j(\xi+iY_{j,\kappa})-z_\kappa)^{-1}}
\le \frac{C_{p,m_*}}{\Ima z_\kappa}.
\end{equation}

\par\smallskip\noindent \emph{Residues and tails.} Let $P_j$ project onto $\Kc_j$, put $f_j=P_jf$ for $f\in L^2(O_L)$, and set $S_Q=(-r_Q,r_Q)\times\R$. Shifting the Fourier contour gives $u=R_0(z_\kappa)f=u^{\rm ret}+u^{\rm tail}$ on $S_Q$, where
\[
u_j^{\rm ret}(x)
=i\sum_{\substack{\zeta\in\Sigma_R(z_\kappa)\text{ on block }j\\
0<\Ima\zeta<Y_{j,\kappa}}}
e^{i\zeta x}\Pi_j(z_\kappa,\zeta)\hat f_j(\zeta).
\]
Here $\Pi_j$ is the block resolvent residue. If $M_{j,\kappa}$ denotes the Fourier multiplier with symbol $(h_j(\xi+iY_{j,\kappa})-z_\kappa)^{-1}$, the remaining contour integral is
\[
u_j^{\rm tail}(x)
=e^{-Y_{j,\kappa}(x+L)}
M_{j,\kappa}\bigl(e^{Y_{j,\kappa}(\,\cdot+L)}f_j\bigr)(x).
\]
The input weight is at most one on $O_L$, and the output weight is at most $e^{-\delta Y_{j,\kappa}}$ on $S_Q$. Plancherel, \eqref{eq:block-shift-resolvent} and block orthogonality give
\begin{equation}\label{eq:block-tail-bound}
\norm{u^{\rm tail}}_{L^2(S_Q)}
\le \frac{C_{p,m_*}}{\Ima z_\kappa}
e^{-\delta\mathfrak d_\kappa/2}\norm f_{\Hil}.
\end{equation}
These bounds extend the contour identity from smooth compactly supported data in one block to arbitrary $L^2$ sources by density and orthogonality. Moreover, $\norm{u^{\rm ret}}_{L^2(S_Q)}\le\norm f_{\Hil}/\Ima z_\kappa+\norm{u^{\rm tail}}_{L^2(S_Q)}$. For $g\in L^2(O_R)$, the decomposition $v=R_0(\bar z_\kappa)g=v^{\rm ret}+v^{\rm tail}$ satisfies the same bounds by shifting downward and using $(h_j(\xi-iY_{j,\kappa})-\bar z_\kappa)^{-1}=((h_j(\xi+iY_{j,\kappa})-z_\kappa)^{-1})^*$.

\par\smallskip\noindent \emph{Cancellation on observed components.} For every retained pair, even across different blocks, $\max\{\abs{\Ima\eta},\abs{\Ima\zeta}\}<\mathfrak d_\kappa$. By (\ref{cond:O-deep}), its component is observed. By Step~\ref{step:A-continuation} of Theorem~\ref{thm:A}, $\Tm_1=\Tm_2$ on these pairs. Thus for $T_{12}=T_{V_1}-T_{V_2}$, $\ip{T_{12}(z_\kappa)u^{\rm ret}}{v^{\rm ret}}_{L^2(Q)}=0$, first for finite block sums and then by convergence in $L^2(Q)$.

Using $R_V-R_0=-R_0T_VR_0$ gives
\[
\ip{(R_{V_1}-R_{V_2})(z_\kappa)f}{g}_{\Hil}
=-\ip{T_{12}(z_\kappa)u^{\rm tail}}{v}_{L^2(Q)}
-\ip{T_{12}(z_\kappa)u^{\rm ret}}{v^{\rm tail}}_{L^2(Q)}.
\]
Finally, $\norm{T_{12}(z_\kappa)}_{L^2(Q)\to L^2(Q)}
\le\sum_{\nu=1}^2(\norm{V_\nu}+\norm{V_\nu}^2/\Ima z_\kappa)$. The resolvent bounds and \eqref{eq:block-tail-bound} prove \eqref{eq:approxA-block-bound}.
\end{proof}

\begin{proof}[Proof of Theorem~\ref{thm:Opartial}(\ref{thm:Opartial:identity})]
In the notation of the proof of Theorem~\ref{thm:A}, put $T_{12}=T_1-T_2$. The projection $P_{\mathcal J}$ commutes with $H_0$ and $R_0(z)$. Step~\ref{step:A-continuation} applied to the full polarization matrices within $\mathcal J$ gives $P_{\mathcal J}\Tm_1P_{\mathcal J}=P_{\mathcal J}\Tm_2P_{\mathcal J}$ on the corresponding components.

\par\smallskip\noindent Fix $z\in\Wc$ at which the required parts of (\ref{cond:MC}) hold for $H_{\mathcal J}$. Take $f\in L^2(O_\varsigma)$ and $g\in L^2(O_\rho)$ with $f=P_{\mathcal J}f$ and $g=P_{\mathcal J}g$, and set $h=T_{12}(\bar z)R_0(\bar z)g$.
For each incoming mode $\phi$ of $H_{\mathcal J}$ from side $\varsigma$, put $k=T_{12}(z)\phi$. By (\ref{cond:outgoing-modes}) and the projected identity above, all outgoing coefficients of $P_{\mathcal J}R_0(z)k$ on $O_\rho$ vanish. Thus (\ref{cond:MC-receivers}\textsuperscript{$\rho$}) for $H_{\mathcal J}$, applied to $P_{\mathcal J}k$, gives $P_{\mathcal J}R_0(z)k=0$ on $O_\rho$.

\par\smallskip\noindent Since $g=P_{\mathcal J}g$ and $\phi=P_{\mathcal J}\phi$, the duality calculation in Step~\ref{step:A-completeness} gives
$\int_\R\ip{P_{\mathcal J}h(x)}{\phi(x)}_{\Kc}\dd x=\ip{g}{P_{\mathcal J}R_0(z)k}_{\Hil}=0$.
Applying (\ref{cond:MC-sources}\textsuperscript{$\varsigma$}) for $H_{\mathcal J}$ to $P_{\mathcal J}h$ yields $P_{\mathcal J}R_0(\bar z)h=0$ on $O_\varsigma$. The resolvent pairing therefore vanishes, and analyticity gives the identity on $\C_+$.
\end{proof}

\begin{proposition}[Approximate exterior resolvent identity within $\mathcal J$]\label{prop:approxA-sectors}
Let $\mathcal J$ be a connected component of $\Gr$ such that $H_{\mathcal J}$ is an escaping block model of longitudinal degree $p$, with block dimensions at most $m_*$. Let $V_1,V_2$ be bounded multiplication potentials satisfying (\ref{cond:lower-order}), and assume (\ref{cond:analytic-channels})--(\ref{cond:outgoing-modes}) for the full operators. Suppose the left-to-right transmission coefficients of the full operators agree for all channels and polarizations in $\mathcal J$ for a.e.\ $E\in I$. Assume (\ref{cond:O-sectors}) for $\mathfrak F_{RL}$ along $z_\kappa\in\Wc$, $\Ima z_\kappa\ge1$, with a common depth scale $\mathfrak d_\kappa$ and a common lower threshold for $\kappa$ across all unobserved components within $\mathcal J$. Let $Q\subset\{\abs x<r_Q\}$, $r_Q<L$, and $\delta=L-r_Q$. Then, for all sufficiently large $\kappa$,
\begin{equation}\label{eq:approxA-sector-bound}
\norm{1_{O_R}P_{\mathcal J}(R_{V_1}-R_{V_2})(z_\kappa)P_{\mathcal J}1_{O_L}}_{\Hil\to\Hil}
\le C e^{-\delta\mathfrak d_\kappa/2},
\end{equation}
where $C$ depends only on $p,m_*$ and $\norm{V_1},\norm{V_2}$. In particular, the left-hand side is $o(\kappa^{-M})$ for every $M>0$. The resolvents are those of the full coupled operators.
\end{proposition}
\begin{proof}
Take $f=P_{\mathcal J}f\in L^2(O_L)$ and $g=P_{\mathcal J}g\in L^2(O_R)$. Since $P_{\mathcal J}$ commutes with $R_0$, the contour decomposition of Proposition~\ref{prop:approxA-blocks} for $H_{\mathcal J}$ gives the same bounds for $u=R_0(z_\kappa)f$ and $v=R_0(\bar z_\kappa)g$ in $\Ran P_{\mathcal J}$. The uniform depth bound and (\ref{cond:O-sectors}) place every retained pair in an observed component. Thus analytic continuation gives $\ip{T_{12}u^{\rm ret}}{v^{\rm ret}}=0$ for the full transition operators, with $T_{12}=T_{V_1}-T_{V_2}$. Each remaining term contains a tail, so \eqref{eq:block-tail-bound} gives \eqref{eq:approxA-sector-bound}.
\end{proof}

\paragraph{Global symmetries of the measured data.}
Choose analytic frames $e\otimes\epsilon_\mu$ in each sector $F_i\otimes\C^{m_i}$, with $(\epsilon_\mu)$ a basis of $\C^{m_i}$. Let $\mathcal A_0$ denote the sectors absent from all measured pairs. In these frames the group $G_{\rm glob}$ of Section~\ref{sec:Opartial-results} is
\[
G_{\rm glob}=\Bigl\{U=\bigoplus_iI_{F_i}\otimes u_i:\ u_i\in U(m_i);\ u_i=e^{i\alpha_i}I_{m_i}\text{ for }i\notin\mathcal A_0;\ \alpha_i=\alpha_j\text{ if }\{i,j\}\in\Gr\Bigr\}.
\]
If $\mathcal A_0=\emptyset$, $G_{\rm glob}$ is the torus $U(1)^{\pi_0(\Gr)}$, where $\pi_0(\Gr)$ denotes the set of connected components of $\Gr$.

\begin{proposition}[Global symmetries of the scattering data]\label{prop:Gglob}
Assume (\ref{cond:differential}) and (\ref{cond:analytic-channels})--(\ref{cond:germ-identity}). Suppose either the full scattering matrix or its entire left-to-right transmission block is measured, with $\Gr$ defined accordingly. A unitary $U\in\mathfrak A$ belongs to $G_{\rm glob}$ if and only if, for every bounded multiplication potential $V$ satisfying (\ref{cond:lower-order}), $S_{U^*VU}(E)=S_V(E)$ on the measured entries for a.e.\ $E\in I$. If the entire left-to-right transmission block is measured and (\ref{cond:O-pair}\textsuperscript{$RL$}) holds, $G_{\rm glob}$ reduces to the overall phase times $\prod_{i\in\mathcal A_0}U(m_i)$.
\end{proposition}
\begin{proof}
Since $U$ commutes with $H_0$ and every $\Pi(z,\zeta)$, we have $T_{U^*VU}=U^*T_VU$ and $\Tm_{U^*VU}=U^*\Tm_VU$. For channels $\beta$ of $H_i$ and $\alpha$ of $H_j$, write $\mathbf S_{\alpha\beta,V}=(S_{(\alpha,\mu)(\beta,\nu),V})_{\mu,\nu}$ for the matrix on their copy indices. In these flux-normalized frames, $\mathbf S_{\alpha\beta,U^*VU}(E)=u_j^*\mathbf S_{\alpha\beta,V}(E)u_i$. For $U\in G_{\rm glob}$ the phases cancel on every measured pair.
\par\smallskip\noindent Conversely, assume invariance for every $V$. Step~\ref{step:A-continuation} of Theorem~\ref{thm:A} gives $\Tm_{\eps V}=\Tm_{\eps U^*VU}$ on each measured germ. At fixed $z\in\Wc$ on the germ, $T_{\eps V}(z)=\eps V+O_z(\eps^2)$. Equating linear terms gives identical pairings for $V$ and $U^*VU$ between incoming modes with polarizations in $\Ran\Pi(z,\zeta)$ and adjoint outgoing modes with polarizations in $\Ran\Pi(z,\eta)^*$. By (\ref{cond:analytic-channels}) and compact support, letting $z\to E$ gives $u_j^*\mathbf B_{\alpha\beta,V}u_i=\mathbf B_{\alpha\beta,V}$ for the unnormalized Born matrix
\[
(\mathbf B_{\alpha\beta,V})_{\mu\nu}
=\iint_Q e^{i(\xi_\beta-\xi_\alpha)x}\ip{V(e_\beta\otimes\epsilon_\nu)}{e_\alpha\otimes\epsilon_\mu}_{\C^n}\dd X.
\]

For $i\notin\mathcal A_0$, choose a measured diagonal pair in sector $i$. With $V=v(X)I_{F_i}\otimes M$ on that sector and zero elsewhere, $\mathbf B_{\alpha\alpha,V}=(\iint_Q v(X)\norm{e_\alpha(y)}_{F_i}^2\dd X)M$. Choosing $v\ge0$ with positive integral against $\norm{e_\alpha}^2$ gives $u_i^*Mu_i=M$ for every Hermitian $M$, hence $u_i=e^{i\alpha_i}I_{m_i}$.

\par\smallskip\noindent For each edge $\{i,j\}\in\Gr$, choose a measured pair from $i$ to $j$ and take $V=v(X)(J+J^*)$ with $J$ a constant map from sector $i$ to sector $j$, extended by zero. Choose $J$ so that one transverse pairing is nonzero at an interior point of $Q$ and localize $v\ge0$ there to obtain $\mathbf B_{\alpha\beta,V}\ne0$. Hence $e^{i(\alpha_i-\alpha_j)}=1$ on every edge and $U\in G_{\rm glob}$.

\par\smallskip\noindent For full left-to-right transmission data under (\ref{cond:O-pair}\textsuperscript{$RL$}), any two sectors outside $\mathcal A_0$ are linked by an observed pair, so their phases coincide.
\end{proof}

\begin{corollary}[The particle--hole guide]\label{cor:sigma3}
Let $H_0=P_0\otimes\sigma_3$, $P_0=D_x^2+D_y^2+U(y)$ with $U\to\infty$ and $\mu_0=\min\sigma(D_y^2+U)>0$, and
\[
V=\begin{pmatrix}v_+&w\\ \bar w&v_-\end{pmatrix},\qquad V_\alpha=\begin{pmatrix}v_+&e^{i\alpha}w\\ e^{-i\alpha}\bar w&v_-\end{pmatrix}.
\]
The full scattering matrices of $V_\alpha$ and $V$ coincide. If $w\not\equiv0$ and $\alpha\notin2\pi\Z$, the exterior resolvent identity fails for $(\eps V,\eps V_\alpha)$ for all sufficiently small $\eps\ne0$. Thus (\ref{cond:O}) cannot be omitted from Theorem~\ref{thm:A}.
\end{corollary}
\begin{proof}
Particles and holes never propagate together. Thus $\Gr$ has no edge and $U={\rm diag}(1,e^{i\alpha})\in G_{\rm glob}$. Since $U^*VU=V_\alpha$, Proposition~\ref{prop:Gglob} gives equality of the scattering matrices.

\par\smallskip\noindent For the second claim, $R_{V_\alpha}=U^*R_VU$, so the particle--hole block of $R_{\eps V}-R_{\eps V_\alpha}$ is $\allowbreak{(1-e^{i\alpha})}\allowbreak(R_{\eps V})_{+-}=-{(1-e^{i\alpha})}\eps R_0^+wR_0^-+O(\eps^2)$.
Take $f=f_1(x)\varphi_l(y)$ supported in $O_L$ and $g=g_1(x)\varphi_k(y)$ supported in $O_R$, where $(\varphi_k)$ is a real orthonormal eigenbasis of $D_y^2+U$. On $Q$, $R_0^-(z)f$ is a multiple of
$e^{i\zeta^-_lx}\varphi_l$, $\zeta^-_l=\sqrt{-z-\mu_l}$, and $R_0^+(\bar z)g$ is a multiple of $e^{i\bar\zeta^+_kx}\varphi_k$, $\zeta^+_k=\sqrt{z-\mu_k}$, with both roots chosen in the upper half-plane. The factors are nonzero for
suitable $f_1,g_1$. The leading term in the pairing is then a nonzero multiple of $\hat w_{lk}(\zeta^+_k(z)-\zeta^-_l(z))$, where $w_{lk}(x)=\int w\varphi_l\varphi_k\dd y$. If these leading terms vanished for all
$z\in\C_+$ and all $k,l$, each entire function $\hat w_{lk}$ would vanish on an open set, giving $w_{lk}=0$ for all $k,l$ and hence $w=0$. Thus some pairing has a nonzero linear term and remains nonzero for all sufficiently small $\eps\ne0$.
\end{proof}

\section{From the exterior resolvent identity to ray transforms}\label{sec:B}\label{sec:principal-hypotheses}
We prove Theorem~\ref{thm:raydata} by pairing a wave packet generated at one end of the slab with an adjoint packet generated at the other.

Fix $\theta\in\Theta$ and write $X=s\omega+t\omega^\perp$, where $\omega=\omega(\theta)$ and $\omega^\perp=(-\omega_y,\omega_x)$. For fixed $t$, $s$ parametrizes the ray $\gamma$ by arclength. Choose $s_-<s_+$ so that $s_-<\omega\cdot X<s_+$ on $Q$.
Since $H_V$ is formally symmetric and its principal symbol is constant by (\ref{cond:constant-principal}), $\mathcal V_V$ is Hermitian on $\Ran P(\theta)$ and $U_V$ is unitary. Before the ray enters $Q$, $U_V=U_0$.

The family $\gamma\mapsto U_V(\gamma)$ is the non-abelian ray transform relative to the background. Changing $s_+$ conjugates $U_V(\gamma)$ by the background transport. When $\mathcal V_0$ is a scalar multiple of the identity (as in our examples), $U_0$ is scalar and
\[
c\,\partial_s\bigl(U_V(s)U_0(s)^{-1}\bigr)
=-i\bigl(\mathcal V_V-\mathcal V_0\bigr)(\gamma(s);\theta)\,U_V(s)U_0(s)^{-1}.
\]
The ratio is then constant after the ray leaves $Q$, and $U_V(\gamma)$ is the usual non-abelian X-ray transform of $c(\theta)^{-1}(\mathcal V_V-\mathcal V_0)$.

\subsection{Damped wave packets}\label{sec:packets}
We take the packet energies
\begin{equation}\label{eq:packet-energy}
z_\kappa=\kappa^\ell\lambda(\theta)+i\tau_\kappa\kappa^{\ell-1},\qquad \tau_\kappa=\eps\log\kappa,
\end{equation}
with $\eps>0$ chosen to give the required accuracy in \eqref{eq:packet-accuracy}.
The transport equation gives the factor $e^{-\tau_\kappa s/c}=\kappa^{-\eps s/c}$. On a fixed tube this grows at most polynomially in $\kappa$, while at the exit it suppresses the source by a power of $\kappa$.

\begin{lemma}[Geometric optics along a separated branch]\label{lem:GO}
Fix $N\ge1$ and $N_*\ge2N+\ell-1$. Assume (\ref{cond:constant-principal}), (\ref{cond:separated-branch}), and that $V$ is $C^{N_*}$. For every bounded tube $\mathcal T=\{\abs s\le S_0,\ \abs t<r\}$, every $h\in\Ran P(\theta)$
and $g\in C_c^\infty(-r,r)$ there are $C^\ell$ amplitudes $a_j$ on $\mathcal T$ with
\[
Z=e^{i\kappa\theta\cdot X}\sum_{j=0}^N\kappa^{-j}a_j,\qquad a_0=e^{-\tau_\kappa s/c}\,U_V(s)\,h\,g(t),
\]
such that, for $\kappa\ge2$ and $\abs\beta\le\ell$, $\abs{\partial^\beta a_j}\le C(1+\tau_\kappa)^{d_{j,\beta}}e^{-\tau_\kappa s/c}$ and
\[
\abs{(H_V-z_\kappa)Z}\le C_N\kappa^{\ell-1-N}(1+\tau_\kappa)^{d_N}e^{-\tau_\kappa s/c}\quad\text{on }\mathcal T.
\]
Here $\beta\in\mathbb N_0^2$ is a spatial multi-index, and $d_{j,\beta},d_N\ge0$ are fixed exponents, independent of $\kappa$, that control the polynomial dependence on $\tau_\kappa$. For smooth coefficients, the amplitudes are smooth and the derivative bounds hold for every $\beta$.
At $\bar z_\kappa$ the same holds with $e^{+\tau_\kappa s/c}$. If $P(\theta)=I$ and $V$ has order $<\ell-1$, one may take $N=1$ and $Z=e^{i\kappa\theta\cdot X}a_0$ with $U_V=U_0$. Then $V$ enters only the
residual. For this residual estimate, understood almost everywhere, $V\in L^\infty$ suffices for a zeroth-order potential and bounded coefficients suffice for a differential perturbation.
\end{lemma}
Projecting the amplitude equations onto $\Ran P$ gives transport equations along the ray. On $\Ran(I-P)$ the equations are algebraic \cite{Rau12}.
The identity $P\,\partial_jp_\ell\,P=\partial_j\lambda\,P$ gives the leading transport equation $(c\,\omega\cdot D-i\tau_\kappa+\mathcal V_V)a_0=0$. Section~\ref{sm:GO} of the Supplementary Material proves the amplitude and residual estimates, including their dependence on $\tau_\kappa$.

\begin{example}[Dirac and Klein--Gordon packets]\label{ex:packets}
For the Dirac operators of Section~\ref{sec:dirac}, $\ell=\lambda=c=1$ and $\omega=\theta$. Write $J_\xi=(\xi_x\sigma_3-\xi_y\sigma_2)\otimes I_r$, $\nu=\theta^\perp$ and $P^\theta_\pm=\frac12(I\pm J_\theta)$, so $P=P^\theta_+$.
Let $e_\theta$ be a unit eigenvector of $\theta_x\sigma_3-\theta_y\sigma_2$ with eigenvalue $1$. For the polarization $e_\theta\otimes h$, $h\in\C^r$, the leading amplitude is $a_0=e^{-\tau_\kappa s}(e_\theta\otimes U(s)h)g(t)$ with $\partial_sU=-i(\Phi+\ba\cdot\theta)U$.
Since $J_\theta-I=-2P^\theta_-$, the first corrector for $N=1$ is
\[
a_1=\frac12J_\nu\bigl(D_t+\sigma_0\otimes(\ba\cdot\nu)\bigr)a_0
+\underbrace{\frac12(\sigma_1\otimes M)a_0}_{\text{mass term}}.
\]
The mass first appears in the corrector because $\sigma_1\otimes M$ anticommutes with $J_\theta$, so $P^\theta_+(\sigma_1\otimes M)P^\theta_+=0$.
For the magnetic Klein--Gordon operators of Section~\ref{sm:sec:KG}, $\ell=c=2$, $P=I$ and $a_0=e^{-\tau_\kappa s/2}U_A(s)h\,g(t)$ with $h\in\C^q$, $\partial_sU_A=-iA_\theta U_A$ and $A_\theta=A\cdot\theta$.
\end{example}

Fix a cutoff $\chi(x)$ equal to $1$ on $[-L,L]$ and to $0$ outside $(-L-1,L+1)$, and profiles $g_1,g_2\in C_c^\infty(-r_B,r_B)$. We write the construction for
$\omega_x>0$, the case $\omega_x<0$ being obtained by exchanging $O_L$ and $O_R$. Let $Z_1$ be a field of
Lemma~\ref{lem:GO} for $H_{V_1}$ at $z_\kappa$ and $Z_2$ one for $H_{V_2}$ at $\bar z_\kappa$, with respective profiles $g_1,g_2$, on a tube containing $\supp\chi\cap\{\abs t\le r_B\}$. Their amplitudes are supported where $t\in\supp g_j$. Put
\begin{equation}\label{eq:sources}
f_L=1_{O_L}[H_0,\chi]Z_1,\qquad g_R=1_{O_R}[H_0,\chi]Z_2,\qquad u_1=R_{V_1}(z_\kappa)f_L,\qquad u_2=R_{V_2}(\bar z_\kappa)g_R.
\end{equation}

\begin{lemma}[Pairing estimates for damped wave packets]\label{lem:damped}
Suppose $V_1,V_2$ satisfy (\ref{cond:lower-order}) and the regularity assumptions of Lemma~\ref{lem:GO}. Let $L>2r_B$ and let $\mathscr I$ be a differential operator of order $\ell'\le\ell$ with
bounded coefficients supported in $Q$. Put $S_\chi=\sup\{\abs s:x\in\supp\chi,\ \abs t\le r_B\}$. Then, for any fixed $N_0>2(\ell-1)+2\eps S_\chi/c$,
\begin{equation}\label{eq:source-bound}
\norm{f_L}\norm{g_R}\le C\kappa^{N_0}.
\end{equation}
The pairing error satisfies
\[
\Bigl|\int u_2^*\mathscr Iu_1-\int Z_2^*\mathscr IZ_1\Bigr|\le C\kappa^{\ell'}(\log\kappa)^{N_3}\Bigl(\kappa^{-\eps(L-2r_B)/c}+\kappa^{-N+\eps(2S_\chi+r_B)/c}\Bigr).
\]
For a prescribed $M\ge0$, the pairing error is $o(\kappa^{\ell'-M})$ provided
\begin{equation}\label{eq:packet-accuracy}
\eps(L-2r_B)>Mc,\qquad N>M+\frac{\eps(2S_\chi+r_B)}c.
\end{equation}
Here $N$ is the expansion order in Lemma~\ref{lem:GO}, and $C$ and $N_3$ are independent of $\kappa$.
\end{lemma}
\begin{proof}
Put $F_1=(H_{V_1}-z_\kappa)Z_1$ and $f_R=1_{O_R}[H_0,\chi]Z_1$. Since $\chi Z_1\in H^\ell_c$ and $\chi=1$ near $Q$,
$(H_{V_1}-z_\kappa)(\chi Z_1)=[H_0,\chi]Z_1+\chi F_1=f_L+f_R+\chi F_1$.
Thus $w_1=u_1-\chi Z_1=-R_{V_1}(z_\kappa)G_1$, where $G_1=f_R+\chi F_1$.

The commutator $[H_0,\chi]$ has order at most $\ell-1$. By Lemma~\ref{lem:GO},
$\norm{f_L}+\norm{g_R}\le C\kappa^{\ell-1+\eps S_\chi/c}(1+\tau_\kappa)^{N_2}$ for some $N_2$, which gives \eqref{eq:source-bound} since $\tau_\kappa=\eps\log\kappa$.
On $\supp f_R$, $x=s\omega_x+t(\omega^\perp)_x\ge L$ and $\abs t<r_B$, so $s\ge(L-r_B)/\omega_x\ge L-r_B$.
Using $s\ge L-r_B$ on $\supp f_R$ and $\abs s\le S_\chi$ on $\supp(\chi F_1)$ in Lemma~\ref{lem:GO} gives, after increasing $N_2$ if necessary,
\[
\norm{G_1}\le C\kappa^{\ell-1}(1+\tau_\kappa)^{N_2}A_\kappa,\qquad
A_\kappa=\kappa^{-\eps(L-r_B)/c}+\kappa^{-N+\eps S_\chi/c}.
\]
Hence $\norm{w_1}_{L^2}\le\norm{G_1}/(\tau_\kappa\kappa^{\ell-1})\le C(\log\kappa)^{N_2}A_\kappa$.

Choose $Q\Subset Q'\Subset B$. Interior regularity (\ref{cond:local-regularity}) extends to $H_{V_1}$ since $V_1$ has lower order. Applying it to $(H_{V_1}-z_\kappa)w_1=-G_1$ and interpolating with $\abs{z_\kappa}\le C\kappa^\ell$ gives
\[
\kappa^{-\ell'}\norm{w_1}_{H^{\ell'}(Q')}
\le C\bigl(\norm{w_1}_{L^2(B)}+\kappa^{-\ell}\norm{G_1}\bigr)
\le C(\log\kappa)^{N_2}A_\kappa.
\]
The same bounds hold for $w_2=u_2-\chi Z_2$ at $\bar z_\kappa$ with the two ends exchanged.

On $Q$, Lemma~\ref{lem:GO} gives $\norm{Z_j}_{L^2(Q)}+\kappa^{-\ell'}\norm{\mathscr IZ_j}_{L^2(Q)}\le C(\log\kappa)^{N_2}\kappa^{\eps r_B/c}$.
Substituting $u_j=Z_j+w_j$ on $Q$ and applying Cauchy--Schwarz to the two cross terms and the quadratic term gives
\[
\Bigl|\int u_2^*\mathscr Iu_1-\int Z_2^*\mathscr IZ_1\Bigr|
\le C\kappa^{\ell'}(\log\kappa)^{N_3}\bigl(\kappa^{\eps r_B/c}A_\kappa+A_\kappa^2\bigr).
\]
Inserting the expression for $A_\kappa$ gives the claimed bound.
\end{proof}
Logarithmic damping plays a role similar to that of the propagation estimates in the time-dependent method of \cite{EW95}. Complex frequencies are also used in \cite{DKLS16}, where the attenuation persists in the limiting ray transform.

For each direction, fix $L>2r_B$ and the tube. Taking $\eps>0$ with $\eps(2S_\chi+r_B)<c$ gives \eqref{eq:packet-accuracy} for $M=0$ with $N=1$, so Lemma~\ref{lem:GO} requires only $N_*=\ell+1$.
For $M>0$, fix $\eps>0$ with $2\eps r_B<c$, enlarge $L$ if necessary, and then choose $N$ to satisfy \eqref{eq:packet-accuracy}. Increasing $L$ only restricts the exterior source regions, so any available exterior resolvent identity or uniform resolvent bound remains valid there. When the tube is extended, the initial data of the transport equation are kept on a fixed cross-section. All parameters, including the coefficient regularity required for this $N$, are fixed before letting $\kappa\to\infty$.

\subsection{Leading-order ray identities}\label{sec:raydata}
\phantomsection\label{proof:raydata}
\begin{proof}[Proof of Theorem~\ref{thm:raydata}]
Take $\omega_x(\theta)>0$ and the energies \eqref{eq:packet-energy} with $2\eps r_B<c$ and $M=0$ in \eqref{eq:packet-accuracy}. In parts~(\ref{thm:raydata:transport}) and~(\ref{thm:raydata:weighted}), the resolvent pairing vanishes by \eqref{eq:TI} and \eqref{eq:resolvent-pairing}. We need only the estimate
\begin{equation}\label{eq:slabsmall}
\sup_{\norm f=\norm g=1}\abs{\ip{(R_{V_1}-R_{V_2})(z_\kappa)f}{g}_{\Hil}}
=o(\kappa^{-N'})\qquad(\kappa\to\infty)
\end{equation}
for every $N'>0$, with $f\in L^2(O_L)$ and $g\in L^2(O_R)$. For $\omega_x(\theta)<0$, interchange $O_L$ and $O_R$.

Taking $N'>N_0$ in \eqref{eq:slabsmall} and using \eqref{eq:source-bound} gives $\ip{(R_{V_1}-R_{V_2})(z_\kappa)f_L}{g_R}_{\Hil}=o(1)$.
By \eqref{eq:resolvent-pairing} and Lemma~\ref{lem:damped} with $\mathscr I=W$, $\int Z_2^*WZ_1=-\ip{(R_{V_1}-R_{V_2})(z_\kappa)f_L}{g_R}_{\Hil}+o(\kappa^{\ell'})=o(\kappa^{\ell'})$.
By Lemma~\ref{lem:GO}, derivatives of the amplitudes retain their exponential weights. These weights cancel pointwise in $Z_2^*WZ_1$, giving, for some $d'\ge0$,
\[
\int Z_2^*WZ_1=\kappa^{\ell'}\int\overline{g_2(t)}g_1(t)\Bigl(\int h_2^*U_{V_2}^*Pp_{\ell'}(W)PU_{V_1}h_1\dd s\Bigr)\dd t+O\bigl(\kappa^{\ell'-1}(1+\tau_\kappa)^{d'}\bigr).
\]
Divide by $\kappa^{\ell'}$ and let $\kappa\to\infty$. Since the profiles and polarizations are arbitrary and the inner integral is continuous in $t$, it vanishes for $\abs t<r_B$. The remaining rays miss $Q$.

\par\smallskip\noindent In part~(\ref{thm:raydata:transport}), $Pp_{\ell-1}(W)P=\mathcal V_{V_1}-\mathcal V_{V_2}$ and
$c\,\partial_s(U_{V_2}^*U_{V_1})=-iU_{V_2}^*(\mathcal V_{V_1}-\mathcal V_{V_2})U_{V_1}$. The matrix integral therefore equals $ic\bigl((U_{V_2}^*U_{V_1})(s_+)-I\bigr)$, so its vanishing gives $U_{V_1}(\gamma)=U_{V_2}(\gamma)$.

\par\smallskip\noindent In part~(\ref{thm:raydata:weighted}), substitute $U_{V_1}=U_{V_2}=U$ in the ray integral.

\par\smallskip\noindent For (\ref{thm:raydata:insertions}), apply the same packet expansion to $\mathscr I$ at its order $m$, using the assumed $o(\kappa^m)$ pairing in place of the resolvent estimate.
\end{proof}
\begin{remark}[Approximate transmission identities]\label{rem:ray-approx}
In Theorem~\ref{thm:raydata}(\ref{thm:raydata:transport})--(\ref{thm:raydata:weighted}), it suffices to have \eqref{eq:slabsmall} for the same transmission block along a sequence $\kappa\to\infty$ with the $\eps$ used in \eqref{eq:packet-energy}. Proposition~\ref{prop:approxA-blocks} gives this estimate for left-to-right transmission under its hypotheses.
\end{remark}

When \eqref{eq:slabsmall} holds for both transmission blocks, the ray identities hold in every direction in $\omega(\Theta)$. For the ordinary X-ray transform of a compactly supported function, the open set of directions in (\ref{cond:ray-coverage}) suffices by the Fourier slice theorem \cite{Nat01}. In the non-abelian applications below, the data cover all nonvertical directions and extend to vertical lines by continuity.

\par\smallskip\noindent\emph{Ray identities within a connected component of $\Gr$.} Let $\mathcal J$ and $P_{\mathcal J}$ be as in Theorem~\ref{thm:Opartial}. Assume (\ref{cond:lower-order}) and (\ref{cond:constant-principal})--(\ref{cond:coefficient-regularity}). For the fixed tube, take $\eps>0$ with $\eps(2S_\chi+r_B)<c$ and assume \eqref{eq:slabsmall} at the corresponding energies for $f,g$ taking values in $\Ran P_{\mathcal J}$. If $\Ran P(\theta)\subset\Ran P_{\mathcal J}$, the conclusions of Theorem~\ref{thm:raydata}(\ref{thm:raydata:transport})--(\ref{thm:raydata:weighted}) hold for this branch.

Construct the packets of Lemma~\ref{lem:GO} for the full operators $H_{V_j}$. Outside $Q$, the operators in the amplitude recursion preserve $\Ran P_{\mathcal J}$ since $V_j=0$ there and $P_{\mathcal J}$ commutes with $H_0$.
Since $a_0\in\Ran P(\theta)$ and $p_\ell(\theta)-\lambda(\theta)I$ is invertible on $\Ran P_{\mathcal J}^\perp$, the amplitude equations give $P_{\mathcal J}^\perp a_n=0$ outside $Q$ by induction on $n$.
The commutator $[H_0,\chi]$ is supported outside $Q$ and commutes with $P_{\mathcal J}$. Thus the sources in \eqref{eq:sources} lie in $\Ran P_{\mathcal J}$, and the proof of Theorem~\ref{thm:raydata} applies.

\begin{remark}[The role of reflection coefficients]\label{rem:reflection}
When the full scattering matrix is measured, Theorem~\ref{thm:A} also gives the diagonal resolvent blocks. Since the damping forces the adjoint packet to be generated at
the far end, a reflection pairing involves counter-propagating carriers, whose product oscillates at a frequency of order $\kappa$. Reflection coefficients therefore yield
no leading-order ray data in this wave-packet construction. At the linearized level they sample the partial Fourier transform of the perturbation at the difference of the longitudinal momenta
\cite{BWW26}, and they may improve the stability of the reconstruction.
\end{remark}

\Needspace{6\baselineskip}
\subsection{Higher-order pairing data}\label{sec:higher-pairings}
Fix the direction, profiles and polarizations. For an insertion $\mathscr I$ of order $\ell'\le\ell$ with bounded coefficients supported in $Q$, choose the packet parameters in \eqref{eq:packet-accuracy} with $M=J$ and $N>J$, assuming the regularity in (\ref{cond:coefficient-regularity}) for this $N$. Expanding the two fields of Lemma~\ref{lem:GO} gives
\begin{equation}\label{eq:Ij}
\int Z_2^*\mathscr IZ_1\dd X=\kappa^{\ell'}\bigl(\mathfrak I_0+\kappa^{-1}\mathfrak I_1+\dots+\kappa^{-J}\mathfrak I_J\bigr)+o(\kappa^{\ell'-J}).
\end{equation}
The two damping factors cancel in this pairing. After factoring $e^{\mp\tau_\kappa s/c}$ out of the amplitudes, the transport equation of Lemma~\ref{lem:GO} is independent of $\tau_\kappa$. Each derivative of a damping factor contributes at most one power of $\tau_\kappa$, so induction in the transport and complement equations makes each $\mathfrak I_j$ a polynomial in $\tau_\kappa=\eps\log\kappa$.

For $\mathscr I=W$, the integral identity \eqref{eq:TI} makes the exact pairing vanish, and Lemma~\ref{lem:damped} bounds the packet pairing by $o(\kappa^{\ell'-J})$. For any other insertion, the same bound follows if its exact pairing is $o(\kappa^{\ell'-J})$. Once the coefficients of orders $0,\ldots,j-1$ vanish, multiplying \eqref{eq:Ij} by $\kappa^{j-\ell'}$ gives $\mathfrak I_j(\eps\log\kappa)=o(1)$, since the higher terms are powers of $\kappa^{-1}$ times polynomials in $\log\kappa$. Thus $\mathfrak I_j$ is the zero polynomial, successively for $j=0,\ldots,J$.

\begin{lemma}[Polynomial insertions]\label{lem:square}
Let $V_1,V_2$ satisfy (\ref{cond:lower-order}) with smooth coefficients, $W=V_1-V_2$, $z\in\C_+$, and let $u_1=R_{V_1}(z)f$, $u_2=R_{V_2}(\bar z)g$ with $f,g\in L^2$ vanishing near $Q$.
For every $k\ge1$, $\mathscr I_k=H_{V_1}^k-H_{V_2}^k$ is a differential operator of order at most $(k-1)\ell+\operatorname{order}(W)$ with coefficients supported in $Q$, and
\[
\int u_2^*\,\mathscr I_k\,u_1\dd X=k\,z^{k-1}\int u_2^*\,W\,u_1\dd X.
\]
In particular, if $1_{O_\rho}(R_{V_1}-R_{V_2})(z)1_{O_\varsigma}=0$, $f\in L^2(O_\varsigma)$ and $g\in L^2(O_\rho)$, all these pairings vanish.
\end{lemma}
\begin{proof}
$\mathscr I_k=\sum_{j=0}^{k-1}H_{V_2}^jWH_{V_1}^{k-1-j}$, and each term has coefficients supported in $Q$. Near $Q$, $u_1$ and $u_2$ are smooth by interior regularity and satisfy
$H_{V_1}u_1=zu_1$, $H_{V_2}u_2=\bar zu_2$. Since $H_{V_2}$ is formally symmetric and the integrands are supported in $Q$,
$\int u_2^*H_{V_2}^jWH_{V_1}^{k-1-j}u_1=\int(H_{V_2}^ju_2)^*WH_{V_1}^{k-1-j}u_1=z^jz^{k-1-j}\int u_2^*Wu_1$. The last statement follows from \eqref{eq:resolvent-pairing}.
\end{proof}
Fix $k\ge1$ with $\ell_k=\operatorname{order}(\mathscr I_k)\le\ell$ and choose the packet parameters to satisfy \eqref{eq:packet-accuracy} for $M\ge0$. Applying Lemma~\ref{lem:damped} to $\mathscr I_k$ in Lemma~\ref{lem:square} and dividing by $kz_\kappa^{k-1}$ gives
\begin{equation}\label{eq:insertion-transfer}
\int u_2^*Wu_1
=\frac{1}{kz_\kappa^{k-1}}\int Z_2^*\mathscr I_kZ_1
+o\bigl(\kappa^{\ell_k-(k-1)\ell-M}\bigr).
\end{equation}
For $M=0$, since $z_\kappa/\kappa^\ell\to\lambda(\theta)$, the coefficient of $\kappa^{\ell_k-(k-1)\ell}$ in the exact $W$-pairing is the coefficient of $\kappa^{\ell_k}$ in the packet pairing with $\mathscr I_k$ divided by $k\lambda(\theta)^{k-1}$. A drop in $\ell_k$ thus reveals a lower-order coefficient.

When $W$ is a Dirac mass term, it anticommutes with the principal symbol, so the first-order terms in $\mathscr I_2=H_{V_2}W+WH_{V_1}$ cancel. With $\ell=1$, $\ell_2=0$ and $\lambda(\theta)=1$, Step~\ref{step:Dirac-mass} of the proof of Theorem~\ref{thm:Dirac} obtains $\mathfrak I_1$ as half the leading coefficient of the $\mathscr I_2$-pairing. The mass and covariant transverse derivative terms in Example~\ref{ex:packets} give the same coefficient after integration by parts in $t$.

\section{Gauge group and applications}\label{sec:C}

\subsection{The gauge group}\label{sec:gauge}

\begin{definition}[Local gauges]\label{def:local-gauges}
The \defterm{local gauge group} $G_{\rm loc}$ consists of smooth $g:\R^2\to U(n)$ equal to $I$ outside $Q$ and commuting pointwise with every $p_\ell(\xi)$. It acts by $V^g=g^{-1}(H_0+V)g-H_0$.
\end{definition}
The commutator $[H_0,g]$ has order at most $\ell-1$, so $V^g$ satisfies (\ref{cond:lower-order}). For a scalar elliptic second-order principal part, only $g=I$ preserves the class of multiplication potentials. Indeed, vanishing of the first-order terms determines $\nabla g$ linearly in $g-I$, and uniqueness along paths from outside $Q$ gives the claim.

Each $U\in G_{\rm glob}\subset U(\mathfrak A)$ is constant and commutes with every fiber $\Hh(\xi)$, hence with $H_0$ and its principal symbol. For $g\in G_{\rm loc}$, the conjugate $UgU^{-1}$ therefore commutes with every $p_\ell(\xi)$ and equals $I$ outside $Q$. Thus $G_{\rm glob}$ normalizes $G_{\rm loc}$. Since the only constant local gauge is $I$, we have $G_{\rm loc}\cap G_{\rm glob}=\{I\}$. The products $gU$ consequently have unique factorizations and form the semidirect product $G_{\rm loc}\rtimes G_{\rm glob}$ with multiplication
\[
(g_1U_1)(g_2U_2)=g_1(U_1g_2U_1^{-1})\,U_1U_2.
\]
Conjugation of the full Hamiltonian, $H_{V\cdot gU}=(gU)^{-1}H_V(gU)$, defines a right action on perturbations given by
\[
V\cdot gU=(gU)^{-1}(H_0+V)(gU)-H_0=U^*V^gU.
\]
The overall phases $e^{i\alpha}I\in G_{\rm glob}$ act trivially.

\begin{proposition}[Gauge invariance of the scattering data]\label{prop:gauge}
For $g\in G_{\rm loc}$ and $U\in G_{\rm glob}$, the perturbations $V$, $V^g$ and $U^*VU$ have the same measured scattering data. Thus the data determine $V$ at best up to the intersection of its $G_{\rm loc}\rtimes G_{\rm glob}$ orbit with the chosen perturbation class.
\end{proposition}
\begin{proof}
Since $H_{V^g}=g^{-1}H_Vg$ and $g=I$ outside $Q$, the map $\psi\mapsto g^{-1}\psi$ preserves the incoming and outgoing amplitudes of every scattering solution. Under conjugation by $U$, the phases cancel on each measured pair as in Proposition~\ref{prop:Gglob}.
\end{proof}
For the Dirac operators of Definition~\ref{def:susy}, local gauges take values in $I_2\otimes U(r)$, and for magnetic Klein--Gordon operators in $U(q)$. Perturbations of the principal part may also admit diffeomorphisms fixing the exterior of $Q$ (Section~\ref{sm:principal}).

\subsection{Dirac operators with transverse supersymmetry}\label{sec:dirac}\label{sec:graded}
\begin{definition}[Graded Dirac operators]\label{def:graded}
A \defterm{graded Dirac operator} is $H_0=\Gamma D_x+K$, where $\Gamma\in U(n)$ is a constant involution and $K$ is self-adjoint on $\Kc$ with compact resolvent and $\Gamma K=-K\Gamma$. In a basis with $\Gamma={\rm diag}(I_{r_+},-I_{r_-})$, write $\Kc_\pm=L^2(\R;\C^{r_\pm})$. With $A:D(A)\subset\Kc_+\to\Kc_-$ denoting the lower off-diagonal block, we have
\[
K=\begin{pmatrix}0&A^*\\ A&0\end{pmatrix},\qquad K^2=A^*A\oplus AA^*.
\]
Thus $K$ is a supercharge \cite{Wit82} and $\Hh(\xi)=\xi\Gamma+K$ a supersymmetric Dirac operator with mass $\xi$ \cite[Ch.~5]{Tha92}.
\end{definition}

\begin{proposition}[Channel structure and observability]\label{prop:graded}
Let $H_0$ be as in Definition~\ref{def:graded}.
\begin{enumerate}[label=(\roman*),leftmargin=*,topsep=0.35em,itemsep=0.2em,parsep=0pt]
\item\conditionlabel{i}{prop:graded:structure} Hypothesis~\ref{hyp:H} and (\ref{cond:full-confinement}) hold with $p=1$ and $A_1=\Gamma$.
\item\conditionlabel{ii}{prop:graded:blocks} $H_0$ is an escaping block model with $\Wc=\C_+$ and satisfies (\ref{cond:MC}) throughout $\C_+$.
\item\conditionlabel{iii}{prop:graded:observability} Every block satisfies (\ref{cond:observable-end}\textsubscript{$+$}) and (\ref{cond:observable-end}\textsubscript{$-$}). If $I$ contains a neighborhood of either end, full scattering data give (\ref{cond:O}) and full left-to-right transmission gives (\ref{cond:O-pair}\textsuperscript{$RL$}).
\item\conditionlabel{iv}{prop:graded:index} At every noncritical $E$, the numbers $n_\pm(E)$ of right- and left-moving channels satisfy $n_+(E)-n_-(E)={\rm ind}\,A=\dim\ker A-\dim\ker A^*$.
\end{enumerate}
\end{proposition}
\begin{proof}
Since $\partial_\xi\Hh=\Gamma$ and $\Hh(\xi)^2=\xi^2+K^2$, compactness of the resolvent of $K$ gives (\ref{prop:graded:structure}). For each positive eigenvalue $\lambda$ of $K$, pair an orthonormal basis of $\ker(K-\lambda)$ with its image under $\Gamma$, a basis of $\ker(K+\lambda)$. Each pair gives a block $\begin{psmallmatrix}\lambda&\zeta\\\zeta&-\lambda\end{psmallmatrix}$ with bands $\pm\sqrt{\xi^2+\lambda^2}$. On $\ker A$ and $\ker A^*$ the blocks are $\zeta$ and $-\zeta$, respectively.

The blocks escape, and the distinct momentum branches $\pm\sqrt{z^2-\lambda^2}$ and $\pm z$ never meet over $\C_+$. Proposition~\ref{prop:blocksMC} gives (\ref{cond:MC}). All roots of each block are real for sufficiently large $\abs E$, so Theorem~\ref{thm:Ocrit}(\ref{thm:Ocrit:sufficient}) gives (\ref{prop:graded:observability}). Each propagating two-dimensional block contributes one channel in each direction, so the imbalance in (\ref{prop:graded:index}) comes entirely from $\ker A$ and $\ker A^*$.
\end{proof}
Thus the interface index is the Witten index of $K$. A bounded transverse perturbation breaking the grading can destroy the block structure. Modal completeness in that generality remains open.

\paragraph{Recovery for a Clifford principal part.}
\begin{definition}\label{def:susy}
A \defterm{Dirac operator with transverse supersymmetry} is a graded Dirac operator with $\Gamma=\sigma_3\otimes I_r$ and $K=-\sigma_2\otimes I_rD_y+\sigma_1\otimes M_0(y)$, where $M_0\in C^\infty(\R;\Herm(r))$. For $A=M_0-\partial_y$ we require both $A^*A=-\partial_y^2+M_0^2+M_0'$ and $AA^*=-\partial_y^2+M_0^2-M_0'$ to have compact resolvent.
\end{definition}
This form includes, up to a constant unitary, every graded $K=\Gamma_yD_y+M(y)$ with $\Gamma_y$ constant Hermitian, $M$ smooth Hermitian and $K^2-D_y^2$ of order zero (Proposition~\ref{sm:prop:normalform}). Section~\ref{sm:walls} gives examples.

Use the notation of Section~\ref{sec:model-results} and put $\Phi_j=v_{0,j}$. The symbol $p_1(\xi)=(\xi_x\sigma_3-\xi_y\sigma_2)\otimes I_r$ has positive branch $\abs\xi$ of multiplicity $r$, with $\omega(\theta)=\theta$. Thus (\ref{cond:constant-principal})--(\ref{cond:ray-coverage}) hold for $\theta_x\ne0$. For $\omega=(\cos\varphi,\sin\varphi)$, set $\iota_\omega h=(\cos\frac\varphi2,-i\sin\frac\varphi2)^T\otimes h$. Since $\iota_\omega^*((\sigma_3,\sigma_2,\sigma_1)\otimes I_r)\iota_\omega=(\omega_x,-\omega_y,0)I_r$, the transport coefficient is $\mathcal V_{V_j}=\Phi_j+\ba_j\cdot\omega$, independent of $M_j$.

\Needspace{4\baselineskip}
\phantomsection\label{proof:Dirac}
\begin{proof}[Proof of Theorem~\ref{thm:Dirac}]
\conditionlabel{1}{step:Dirac-slab}\emph{Step 1.} Propositions~\ref{prop:graded} and~\ref{prop:forwardblocks} give (\ref{cond:MC}) and (\ref{cond:analytic-channels})--(\ref{cond:outgoing-modes}). For each pair of blocks, the unbounded open set $I$ contains a noncritical interval where all their roots are real. The proof of Theorem~\ref{thm:Ocrit}(\ref{thm:Ocrit:sufficient}) therefore gives (\ref{cond:O-pair}\textsuperscript{$RL$}) and (\ref{cond:O-pair}\textsuperscript{$LR$}) for the respective transmission blocks. Theorem~\ref{thm:A} yields the exterior resolvent identities for $(R,L)$ and $(L,R)$.

\par\smallskip\noindent\conditionlabel{2}{step:Dirac-transport}\emph{Step 2.} By Theorem~\ref{thm:raydata}(\ref{thm:raydata:transport}), the non-abelian X-ray data of $(i\ba_j,i\Phi_j)$ agree on all oriented lines, including vertical lines by continuity. By \cite[Theorem~1.5]{PSU12}, a gauge $g$ equal to $I$ on $\partial B$ identifies the two pairs. Since both vanish on $B\setminus Q$, $dg=0$ there, so $g=I$ on $B\setminus Q$ and extends by $I$ outside $B$. Replacing $V_1$ by $V_1^{I_2\otimes g}$ preserves the data by Proposition~\ref{prop:gauge}. We now have common fields $\Phi,\ba$ and $W=\sigma_1\otimes w$ with $w=M_1-M_2$.

\par\smallskip\noindent\conditionlabel{3}{step:Dirac-mass}\emph{Step 3.} Since $\iota_\omega^*W\iota_\omega=0$, $\mathfrak I_0=0$. Anticommutation of $\sigma_1$ with $p_1$ cancels the first-order terms in $\mathscr I_2=H_{V_2}W+WH_{V_1}$. With $F=M_1^2-M_2^2$ and $\nabla^\ba_jw=\partial_jw+i[a_j,w]$, the Pauli relations give
\[
\mathscr I_2=I_2\otimes F+\sigma_1\otimes\{\Phi,w\}+\sigma_2\otimes\nabla^\ba_xw+\sigma_3\otimes\nabla^\ba_yw,
\]
so $\iota_\omega^*\mathscr I_2\iota_\omega=F+\nabla^\ba_{\omega^\perp}w$. For the fields \eqref{eq:sources} with profiles $g_j$, polarizations $h_j\in\C^r$ and $M=0$ in \eqref{eq:packet-accuracy}, apply \eqref{eq:insertion-transfer} with $k=2$ and $\ell_2=0$. The leading amplitudes have common transport $U$ and opposite damping factors. Since $z_\kappa/\kappa\to1$,
\[
\int u_2^*Wu_1\dd X=\kappa^{-1}\mathfrak I_1+o(\kappa^{-1}),\qquad
\mathfrak I_1=\frac12\int\overline{g_2(t)}g_1(t)\int h_2^*U^*\bigl(F+\nabla^\ba_{\omega^\perp}w\bigr)Uh_1\dd s\dd t.
\]
By \eqref{eq:TI}, $\mathfrak I_1=0$ for all profiles and polarizations. Thus the attenuated ray transform of $F+\beta$, with $\beta(\omega)=\nabla^\ba_{\omega^\perp}w$, vanishes for $(i\ba,i\Phi)$ acting by the adjoint representation. By \cite[Theorem~1.3]{PSU12}, $F=i[\Phi,p]$ and $d_\ba p=\beta=-\star d_\ba w$ with $p|_{\partial B}=0$. We may replace $p$ by its Hermitian part. Since $d_\ba p=0$ off $Q$, $p$ vanishes near $\partial B$. The equation for $d_\ba p$ gives $(\nabla^\ba_x+i\nabla^\ba_y)v=0$ for $v=w-ip$. Applying $\nabla^\ba_x-i\nabla^\ba_y$ gives $\Delta v=L_1v$ with $L_1$ of first order. Unique continuation (Section~\ref{sm:integral-geometry}) gives $v=0$, hence $w=p=0$ by Hermiticity.
\end{proof}
\begin{corollary}[Recovery from left-to-right transmission]\label{cor:Diracpartial}
The left-to-right transmission block suffices in Theorem~\ref{thm:Dirac} for $r=1$ and, assuming weak unique continuation for $H_0-z$ on $\R^2\setminus\overline B$, for $r\ge2$.
\end{corollary}
\begin{proof}
Step~\ref{step:Dirac-slab} gives the $(R,L)$ identity. For $r\ge2$, weak unique continuation \cite{BBMW02} and Proposition~\ref{prop:UCPext} supply the opposite block, so the preceding proof applies.

For $r=1$ we prove Theorem~\ref{thm:Dirac} directly using only rays with $\omega_x>0$. Write $\delta\Phi=\Phi_2-\Phi_1$ and $\delta\ba=\ba_2-\ba_1$. Equality of the scalar transports gives $\int_\gamma(\delta\Phi+\delta\ba\cdot\omega)\in2\pi\Z$. For each direction the integral varies continuously with the offset and is zero for large offsets, so it vanishes identically. For $\xi=\abs\xi\omega^\perp$ with $\xi_y>0$, Fourier slice gives $\abs\xi\,\widehat{\delta\Phi}(\xi)=\xi^\perp\cdot\widehat{\delta\ba}(\xi)$. By Lemma~\ref{sm:lem:halforient}, $\delta\Phi=0$ and $\operatorname{curl}\delta\ba=0$, so $\delta\ba=d\vartheta$ with $\vartheta=0$ outside $Q$. After the gauge $e^{i\vartheta}$, Step~\ref{step:Dirac-mass} gives $R_\omega F+\partial_t R_\omega w=0$, or $\hat F=-i\abs\xi\hat w$ on the same half-plane. Lemma~\ref{sm:lem:halforient} now gives $w=0$.
\end{proof}

\begin{remark}[Wall topology]\label{rem:dirac-topology}
For fixed $r$, neither recovery nor the gauge group depends on the wall index. This includes walls without zero modes and matrix walls with both orientations (Section~\ref{sm:walls}).
\end{remark}

\begin{remark}[The role of ray orientations]\label{rem:diracuses}
The $(R,L)$ identity gives rays with $\omega_x>0$ only. Taking adjoints yields no further rays. The non-abelian inversion in \cite[Theorem~1.5]{PSU12} uses both orientations. Reversal changes the sign of $\ba\cdot\omega$ alone, so the reversed transport need not be the inverse when $\Phi\ne0$. To our knowledge, injectivity modulo gauge from one orientation per line remains open for $r\ge2$. Smoothness enters through Lemma~\ref{lem:GO} and \cite{PSU12} (see Section~\ref{sm:lipschitz} for Lipschitz coefficients).
\end{remark}

\begin{remark}[Comparison with the linearized problem]\label{rem:linearized}
For the linear wall $M_0=y$ and finite transverse Hermite expansions, the linearized data recover the longitudinal Fourier components of $v_0$, $v_1$ and $\partial_xv_2+\partial_yv_3$ at admissible frequencies \cite[Theorem~B.1]{BWW26}. Theorem~\ref{thm:Dirac} recovers the same gauge invariants nonlinearly for $r=1$.
\end{remark}

\subsection{Particle--hole doubled Klein--Gordon guides}\label{sec:KGmKG}
For the model in Section~\ref{sec:model-results}, the eigenvalues $\mu_k$ of $D_y^2+U$ give escaping blocks $\pm(\zeta^2+\mu_k)$. Propositions~\ref{prop:blocksMC} and~\ref{prop:forwardblocks} give (\ref{cond:MC}) and (\ref{cond:analytic-channels})--(\ref{cond:outgoing-modes}). The particle and hole propagation ranges are disjoint, so (\ref{cond:O}) fails, but each sector satisfies (\ref{cond:O-pair}\textsuperscript{$RL$}) on its own energy tail. Thus (\ref{cond:O-sectors}) holds. The two branches of $p_2(\xi)=\abs\xi^2\sigma_3$ satisfy (\ref{cond:constant-principal})--(\ref{cond:ray-coverage}) for $\theta_x\ne0$, with speed $2$ and directions $\pm\theta$.

At $z_\kappa=\kappa^2+i\tau_\kappa\kappa$ all hole momenta satisfy $\abs{\Ima\zeta}\ge\kappa$, so every mixed pair is deep and (\ref{cond:O-deep}) holds. The roles reverse at the negative end. Proposition~\ref{prop:approxA-blocks} thus gives an approximate identity for the full operator. We use the exact identity in each sector.

\begin{proof}[Proof of Theorem~\ref{thm:sigma3}]
\emph{Sector identity.} Write $G_j(z)$ for the particle block of $R_{V_j}(z)$. By Theorem~\ref{thm:Opartial}(\ref{thm:Opartial:identity}), $1_{O_R}(G_1-G_2)(z)1_{O_L}=0$ for $z\in\C_+$. The Schur complement gives
\[
G_j(z)=(P_0+v_{+,j}+N_j(z)-z)^{-1},\qquad N_j(z)=w_j(P_0-v_{-,j}+z)^{-1}\bar w_j.
\]
Set $W_{\rm eff}=v_{+,1}-v_{+,2}+N_1-N_2=1_QW_{\rm eff}1_Q$. Since $G_1-G_2=-G_2W_{\rm eff}G_1$ and $G_2(z)^*=G_2(\bar z)$, for $f\in L^2(O_L)$ and $g\in L^2(O_R)$ we have
\begin{equation}\label{eq:effid}
\ip{W_{\rm eff}(z)G_1(z)f}{G_2(\bar z)g}_{L^2(\R^2)}=0.
\end{equation}
\par\smallskip\noindent\emph{Packets.} For $\theta_x>0$ take $s=\theta\cdot X$, $t=\theta^\perp\cdot X$ and $Z_j=e^{i\kappa s}e^{\mp\tau_\kappa s/2}g_j(t)$, with $g_j\in C_c^\infty(-r_B,r_B)$ and the minus sign for $j=1$. Choose $\eps r_B<1$ and $L>2r_B$ satisfying \eqref{eq:packet-accuracy} for $N=1$, $M=0$, $c=2$. Use \eqref{eq:sources} with $P_0,G_j$ in place of $H_0,R_{V_j}$.

At $z=z_\kappa,\bar z_\kappa$, the lower bound on $P_0-v_{-,j}$ gives $\norm{N_j(z)}=O(\kappa^{-2})$, while $\norm{G_j(z)}\le(\tau_\kappa\kappa)^{-1}$ by compression. Since $N_j=1_QN_j1_Q$ commutes with $\chi$, the cutoff identity in Lemma~\ref{lem:damped} gives
\[
u_1-\chi Z_1=-G_1(z_\kappa)\bigl(f_R+\chi(P_0+v_{+,1}-z_\kappa)Z_1+N_1(z_\kappa)Z_1\bigr),
\]
where $f_R=1_{O_R}[P_0,\chi]Z_1$, and similarly for $u_2$ with the ends exchanged. The exit source and local residual obey the same bounds as in Lemma~\ref{lem:damped} by the bounded-potential case of Lemma~\ref{lem:GO}. The extra term $G_jN_jZ_j$ has norm $O(\kappa^{-3}\tau_\kappa^{-1})\norm{Z_j}_{L^2(Q)}$. Since $\norm{Z_j}_{L^2(Q)}=O(\kappa^{\eps r_B/2})$, Cauchy--Schwarz in \eqref{eq:effid} gives
\begin{equation}\label{eq:sigma3-packet-pairing}
\left|\ip{W_{\rm eff}(z_\kappa)Z_1}{Z_2}_{L^2(\R^2)}\right|
\le o(1)\norm{W_{\rm eff}(z_\kappa)}_{L^2\to L^2}.
\end{equation}

\par\smallskip\noindent\emph{Diagonal potentials.} The $N_j$ terms in \eqref{eq:sigma3-packet-pairing} are $O(\kappa^{-2+\eps r_B})$. The damping factors cancel in the local term, so arbitrary profiles give $R_\theta(v_{+,1}-v_{+,2})=0$ for $\theta_x>0$. Fourier slice yields $v_{+,1}=v_{+,2}=v_+$. The hole block at $-\kappa^2+i\tau_\kappa\kappa$ with carrier $e^{-i\kappa s}$ similarly gives $v_{-,1}=v_{-,2}=v_-$.

\par\smallskip\noindent\emph{Coupling modulus.} Now $W_{\rm eff}=N_1-N_2=O(\kappa^{-2})$. Put $A=P_0-v_-+z_\kappa$, $\Lambda=D_s+i\tau_\kappa/2$ and $R_-=D^2+U-v_-$. Then $e^{-i\kappa s}Ae^{i\kappa s}=2\kappa^2+2\kappa\Lambda+R_-$. To include the phase information used below, we expand to two terms. For $c\in H^2$ supported in $Q$,
\[
A^{-1}(e^{i\kappa s}c)=\frac{e^{i\kappa s}}{2\kappa^2}(c-\kappa^{-1}\Lambda c)
+O_{L^2}\bigl(\kappa^{-4}(1+\tau_\kappa)^2\norm c_{H^2}\bigr).
\]
Indeed, the energy estimate gives $\norm{A^{-1}}=O(\kappa^{-2})$ and $\norm{\nabla A^{-1}}=O(\kappa^{-1})$, also for $A^*$. Substitution leaves, after removing the carrier, $\kappa^{-2}(R_-c/2-\Lambda^2c)-(2\kappa^3)^{-1}R_-\Lambda c$. For the last term use duality, which gives $\norm{A^{-1}e^{i\kappa s}R_-b}\le C\kappa^{-1}\norm b_{H^1}$ for $b$ supported in $Q$.

Taking $c=\bar w_je^{-\tau_\kappa s/2}g_1$ gives
\[
\ip{W_{\rm eff}(z_\kappa)Z_1}{Z_2}
=\frac{1}{2\kappa^2}\int\overline{g_2}g_1R_\theta(\abs{w_1}^2-\abs{w_2}^2)\dd t
+O\bigl(\kappa^{-3+\eps r_B}(1+\tau_\kappa)^d\bigr).
\]
Since $\eps r_B<1$, \eqref{eq:sigma3-packet-pairing} and Fourier slice give $\abs{w_1}=\abs{w_2}$. The global phase ambiguity follows from Corollary~\ref{cor:sigma3}.
\end{proof}

\begin{proposition}[The global obstruction is not a local gauge]\label{prop:notlocal}
Let $H_0=P_0\otimes\sigma_3$ and let $V$ satisfy (\ref{cond:lower-order}) with coupling $w\not\equiv0$. If $U={\rm diag}(1,e^{i\alpha})$ and $e^{i\alpha}\ne1$, then $U^*VU\ne V^g$ for all $g\in G_{\rm loc}$.
\end{proposition}
\begin{proof}
Equality would imply $[H_V,k]=0$ for $k=gU^*$. Since $g$ commutes with $\sigma_3$, $k$ is diagonal and the first-order coefficients of $[V,k]$ have zero diagonal. Those of $[H_0,k]$ therefore give $\nabla k=0$. Hence $k=U^*$ by its exterior value, forcing $g=I$ and $e^{i\alpha}w=w$, a contradiction.
\end{proof}

\begin{corollary}[Real and constant-phase couplings]\label{cor:sigma3sharp}
Under the hypotheses of Theorem~\ref{thm:sigma3}, suppose the data agree.
\begin{enumerate}[label=(\roman*),leftmargin=*,topsep=0.35em,itemsep=0.2em,parsep=0pt]
\item\conditionlabel{i}{cor:sigma3real} For real couplings, $w_2=\pm w_1$ on each connected component of $\{w_1\ne0\}$. If this set is connected, only a global sign remains.
\item\conditionlabel{ii}{cor:sigma3phase} If $w_j=e^{i\alpha_j}\rho_j$ with $\alpha_j$ constant and $\rho_j\ge0$, then $\rho_1=\rho_2$ and $V_2=U^*V_1U$ for $U={\rm diag}(1,e^{i(\alpha_2-\alpha_1)})\in G_{\rm glob}$.
\end{enumerate}
\end{corollary}
\begin{proof}
Theorem~\ref{thm:sigma3} gives equal diagonal potentials and moduli. On the common nonzero set, $w_2/w_1$ is a continuous sign in (\ref{cor:sigma3real}) and equals $e^{i(\alpha_2-\alpha_1)}$ in (\ref{cor:sigma3phase}). Corollary~\ref{cor:sigma3} gives invariance under either global change.
\end{proof}

\begin{proposition}[The phase current is a gradient]\label{prop:phasecurrent}
Under the hypotheses of Theorem~\ref{thm:sigma3}, assume the data agree and $w_j\in C^2$. Write $\rho=\abs{w_1}=\abs{w_2}$. Then $\Psi=\Ima(w_2\nabla\bar w_2-w_1\nabla\bar w_1)=\nabla\vartheta$ for some $\vartheta\in C_c^1(\R^2)$. Wherever the phases are defined, $\Psi=\rho^2\nabla(\arg w_1-\arg w_2)$.
\end{proposition}
\begin{proof}
In the notation of the proof of Theorem~\ref{thm:sigma3},
\[
N_j(z_\kappa)=\abs{w_j}^2A^{-1}-w_jA^{-1}[A,\bar w_j]A^{-1},\qquad
[A,\bar w_j]=-2\nabla\bar w_j\cdot\nabla-\Delta\bar w_j,
\]
so the common $\rho^2A^{-1}$ cancels and the energy bounds give $\norm{W_{\rm eff}}=O(\kappa^{-3})$. By \eqref{eq:sigma3-packet-pairing}, the pairing is $o(\kappa^{-3})$. In the two-term expansion of $A^{-1}$, only $w_1D_s\bar w_1-w_2D_s\bar w_2=-\theta\cdot\Psi$ contributes at order $\kappa^{-3}$, giving
\[
\int Z_2^*W_{\rm eff}(z_\kappa)Z_1
=\frac1{2\kappa^3}\int\overline{g_2(t)}g_1(t)\,R_\theta(\theta\cdot\Psi)(t)\dd t
+O\bigl(\kappa^{-4+\eps r_B}(\log\kappa)^d\bigr).
\]
Since $\eps r_B<1$, arbitrary profiles give $R_\theta(\theta\cdot\Psi)=0$ for $\theta_x>0$, hence in every direction by reversal and continuity. Fourier slice gives $\operatorname{curl}\Psi=0$, so $\Psi$ has a compactly supported potential.
\end{proof}

Thus the local phase difference is constant along each connected regular level curve of $\rho$. The next order gives a stronger conclusion when one phase is constant.

\begin{proposition}[Comparison with a constant-phase coupling]\label{prop:phase-fourth-uniqueness}
Assume the data in Theorem~\ref{thm:sigma3} agree, with $v_{\pm,j},w_j\in C_c^\infty$. Let $w_1=e^{i\alpha}\rho$ and $w_2=\rho e^{i\varphi}$, where $\alpha$ is constant, $\rho\ge0$ is smooth and $\varphi$ is smooth and real near $\supp\rho$. Then $\varphi$ is constant on each connected component of $\{\rho>0\}$. If this set is connected, $V_1,V_2$ differ by an element of $G_{\rm glob}$.
\end{proposition}
\phantomsection\label{sm:proof-phase-fourth}
\begin{proof}
\phantomsection\label{sm:phase-fourth-identity}
\emph{Fourth-order identity.} By Theorem~\ref{thm:sigma3} the diagonal potentials and moduli agree. First allow both couplings $w_j=\rho e^{i\varphi_j}$ to have smooth phase lifts near $\supp\rho$. Put $\sigma=\varphi_1+\varphi_2$ and $\Psi=\rho^2\nabla(\varphi_1-\varphi_2)=\nabla\vartheta$ by Proposition~\ref{prop:phasecurrent}. We claim that
\begin{equation}\label{eq:phase-fourth}
R_\theta\bigl((\theta\cdot\nabla\vartheta)(\theta\cdot\nabla\sigma)
-(\theta^\perp\cdot\nabla\vartheta)(\theta^\perp\cdot\nabla\sigma)\bigr)=0.
\end{equation}
For $c\in H^4$ supported in $Q$, one more substitution in the expansion of $A^{-1}$ gives
\[
A^{-1}(e^{i\kappa s}c)=\frac{e^{i\kappa s}}{2\kappa^2}
\left(c-\kappa^{-1}\Lambda c+\kappa^{-2}(\Lambda^2-R_-/2)c\right)
+O\bigl(\kappa^{-5}(1+\tau_\kappa)^d\norm c_{H^4}\bigr).
\]
Use subscripts $s,t$ for derivatives of $\sigma$ and components of $\Psi$ in ray coordinates. The coefficient of $\kappa^{-4}$ in $e^{-i\kappa s}W_{\rm eff}e^{i\kappa s}a$ is
\[
\frac14\bigl(\Psi_s\sigma_s-\Psi_t\sigma_t+i\partial_s\Psi_s-i\partial_t\Psi_t\bigr)a
-\frac12\Psi_sD_sa+\frac12\Psi_tD_ta-\frac i2\tau_\kappa\Psi_sa.
\]
The $\kappa^{-3}$ coefficient integrates to zero since $\Psi_s=\partial_s\vartheta$ with $\vartheta$ compactly supported. The same holds for the longitudinal imaginary terms above. With $J=g_1'\overline{g_2}-g_1\overline{g_2'}$, the transverse imaginary terms give $-\frac i4\int\Psi_tJ\dd s\dd t$ by parts. The first packet correctors $e^{\mp\tau_\kappa s/2}b_j$ satisfy $\partial_sb_j=-\frac i2(-\tau_\kappa^2/4+D_t^2+U+v_+)g_j$. Their contribution is
\[
\frac12\int\Psi_s(b_1\overline{g_2}+g_1\overline{b_2})\dd s\dd t
=-\frac i4\int\vartheta J'\dd s\dd t
=\frac i4\int\Psi_tJ\dd s\dd t.
\]
Thus only $\frac14\int\overline{g_2}g_1R_\theta(\Psi_s\sigma_s-\Psi_t\sigma_t)\dd t$ remains.

Choose $\eps r_B<1$ and $L,N$ as in \eqref{eq:packet-accuracy} with $M=2$, $c=2$. Since $\norm{W_{\rm eff}}=O(\kappa^{-3})$, Cauchy--Schwarz and the $L^2$ field bounds in the proof of Lemma~\ref{lem:damped} give a pairing error $o(\kappa^{-4})$ from the exit sources and local residuals. The extra field errors $-G_jN_jZ_j$ estimated above and the expansion remainder contribute $O(\kappa^{-5+\eps r_B}(\log\kappa)^d)$. Equation~\eqref{eq:effid} now gives \eqref{eq:phase-fourth} for arbitrary profiles.

\par\smallskip\noindent\emph{Constant-phase comparison.} Set $\mathbf b=\rho\nabla\varphi$, extended by zero. Since $\operatorname{curl}(\rho^2\nabla\varphi)=0$, we have $\operatorname{curl}\mathbf b=0$ on $\{\rho>0\}$ and also at zeros of $\rho$, where $\nabla\rho=0$. By \eqref{eq:phase-fourth} the longitudinal ray transform of $T=2\mathbf b\otimes\mathbf b-\abs{\mathbf b}^2I$ vanishes. Tensor tomography \cite{Sha94,PSU13} shows only that such a field is a potential field, so we use the structure of $T$ instead. Fourier slice gives $(\xi^\perp)^T\widehat T(\xi)\xi^\perp=0$. Since $T$ is trace free, $\xi^T\widehat T(\xi)\xi=0$, hence $\operatorname{div}\operatorname{div}T=0$. Writing $F=\operatorname{div}\mathbf b$, we have $\operatorname{div}T=2F\mathbf b$ since $\operatorname{curl}\mathbf b=0$. Thus $\mathbf b\cdot\nabla F+F^2=0$. At both extrema of the compactly supported $F$ this gives $F=0$, so $F\equiv0$. The compactly supported field $\mathbf b$ is now both curl free and divergence free, hence zero. Thus $\nabla\varphi=0$ wherever $\rho>0$.
\end{proof}

\phantomsection\label{sm:proof-separated-phase}
\begin{proof}[Proof of Proposition~\ref{prop:separated-phase}]
(\ref{prop:separated-phase:orbits}) Disjoint support gives $\abs{w_\alpha}=a+b$. For $t\ne0$, a global phase mapping $tw_\alpha$ to $tw_\beta$ must be $1$ on $\{a>0\}$, hence $e^{i\alpha}=e^{i\beta}$ on $\{b>0\}$. The converse is immediate.

\par\smallskip\noindent (\ref{prop:separated-phase:asymptotics})
Eliminating the hole sector gives the effective potential $t^2N_\alpha(z)=t^2w_\alpha(P_0+z)^{-1}\bar w_\alpha$. Only the cross terms $e^{-i\alpha}a(P_0+z)^{-1}b$ and $e^{i\alpha}b(P_0+z)^{-1}a$ in $N_\alpha$ depend on $\alpha$. For $\Rea z>0$ we claim the Combes--Thomas bound \cite{CT73}
\begin{equation}\label{eq:separated-closed-bound}
\norm{N_\alpha(z)-N_\beta(z)}
\le C_\gamma\abs{e^{i\alpha}-e^{i\beta}}
\frac{e^{-\gamma d\sqrt{1+\Rea z}}}{1+\Rea z}.
\end{equation}
Let $\psi(x)=\min\{d,\inf_{(x',y')\in\supp b}\abs{x-x'}\}$, so $\psi=0$ on $\supp b$, $\psi=d$ on $\supp a$ and $\abs{\psi'}\le1$ a.e. For $f\in L^2(\R^2)$ put $s=\gamma\sqrt{1+\Rea z}$, $u=(P_0+z)^{-1}bf$ and $v=e^{s\psi}u$. The bounded Lipschitz weight preserves the form domain. Testing against $e^{2s\psi}u$ and using $D_y^2+y^2\ge1$ gives
\[
\Rea\ip{bf}{v}=\norm{\nabla v}^2+\norm{yv}^2+(\Rea z)\norm v^2-s^2\norm{\psi'v}^2
\ge(1+\Rea z-s^2)\norm v^2.
\]
Since $au=e^{-sd}av$, Cauchy--Schwarz bounds the first cross term. Taking adjoints at $\bar z$ bounds the second, proving \eqref{eq:separated-closed-bound} with $C_\gamma=2\norm a_\infty\norm b_\infty/(1-\gamma^2)$. For nonreal $z$ the resolvent identity bounds the difference of the particle resolvent blocks by $t^2\abs{\Ima z}^{-2}\norm{N_\alpha-N_\beta}$, which decays faster than any power along $z_\kappa$.

For $E>0$ at distance at least $\delta$ from the thresholds, put $\chi=1_{\{\abs x<L\}}$. The one-dimensional Green kernels give $\norm{\chi(P_0-E-i0)^{-1}\chi}\le L/\sqrt\delta$ while $P_0\ge1$ gives $\norm{N_\alpha(E)}\le C/(1+E)$. Thus for large $E$ the localized Lippmann--Schwinger inverses are uniformly bounded, and the transition operators differ by at most $Ct^2\norm{N_\alpha(E)-N_\beta(E)}$. Every propagating momentum has magnitude at least $\sqrt\delta$, so the unit-flux channels have uniformly bounded slab norms. Taking matrix elements between these channels gives \eqref{eq:separated-scattering-bound} by \eqref{eq:separated-closed-bound}. For $E<0$, eliminating the particle sector conjugates $w_\alpha$ and replaces the free boundary value at $\abs E$ by its adjoint, giving the same bound.

\par\smallskip\noindent (\ref{prop:separated-phase:exact}) For $E=1+k^2\in(1,3)$ let $\phi_k=e^{ikx}\varphi_0(y)$, where $\varphi_0>0$ is the normalized ground state. Put $C(k)=\ip{a(P_0+E)^{-1}b\phi_k}{\phi_k}_{L^2(Q)}$. The positive resolvent kernel gives $C(0)>0$. By continuity, fix $k>0$ small enough that $\Rea C(k)>0$. The Neumann expansion of the ground-channel transmission coefficient gives
\[
\mathsf t_{t,\alpha}(E)=1-\frac{it^2}{2k}\ip{N_\alpha(E)\phi_k}{\phi_k}_{L^2(Q)}+O(t^4),\qquad
\mathsf t_{t,0}(E)-\mathsf t_{t,\pi}(E)=-\frac{2it^2}{k}\Rea C(k)+O(t^4).
\]
The difference is nonzero for all sufficiently small $t\ne0$. Since $\sqrt{z-1}$ is single-valued in $\C_+$, the ground-channel transmission coefficient continues holomorphically through $\C_+$ by (\ref{cond:coefficient-continuation})--(\ref{cond:germ-identity}). As in Step~\ref{step:A-continuation} of the proof of Theorem~\ref{thm:A}, equality on any positive-energy tail would imply equality at the chosen $E$, a contradiction.
\end{proof}

\section*{Acknowledgments}
{\raggedright This work was supported in part by NSF grant DMS-2606421 and ONR grant \mbox{N00014-26-1-2017}. ZW's research is funded in part by NTU-SUG and \mbox{MOE AcRF Tier 2 award MOE-T2EP20225-0007}.\par}

\section*{Use of generative AI}
Generative AI (Claude Opus 5.5) was used in the preparation of this work, to help draft, restructure and revise the text and the proofs, to carry out the numerical
rank computations of Section~\ref{sm:spin} of the Supplementary Material, to prepare the illustrations of Section~\ref{sm:summary}, to audit the manuscript for internal
consistency and gaps in its arguments and proofs, and to help with bibliographical data. We also used OpenAI Codex to help edit the text and proofs, merge revisions, and check the typesetting and cross-references.
All such output was checked by the authors, who are alone accountable for the
correctness of all statements and proofs.

\clearpage
\phantomsection
\addcontentsline{toc}{section}{Supplementary Material}
\begin{center}
{\Large\bfseries Supplementary Material}\\[6pt]
{\large Inverse scattering theory for fully confined interface Hamiltonians}\\[4pt]
G.~Bal, X.~Wang, Z.~Wang
\end{center}
\setcounter{section}{0}
\setcounter{equation}{0}
\renewcommand{\thesection}{S\arabic{section}}
\renewcommand{\thetable}{S\arabic{table}}\setcounter{table}{0}
\renewcommand{\thefigure}{S\arabic{figure}}\setcounter{figure}{0}
\renewcommand{\theequation}{S\arabic{section}.\arabic{equation}}
\renewcommand*{\theHsection}{S.\arabic{section}}
\renewcommand*{\theHtable}{S.\arabic{table}}
\renewcommand*{\theHfigure}{S.\arabic{figure}}

\noindent This Supplementary Material contains a summary of the results (Section~\ref{sm:summary}), the proofs of Lemma~\ref{lem:GO} and of
Proposition~\ref{prop:forwardblocks} (Section~\ref{sm:proofs}), integral geometry tools for the recovery proofs (Section~\ref{sm:integral-geometry}), channel examples and recovery results for spin-$s$, Klein--Gordon and higher-order scalar guides (Section~\ref{sm:examples}), and extensions (Section~\ref{sm:ext}). References are to the bibliography at the end of
the Supplementary Material, with the exception of numbered statements of the main text.

\section{Summary of the main results and their derivations}\label{sm:summary}

\subsection{The three stages of the inversion}\label{sm:roadmap}
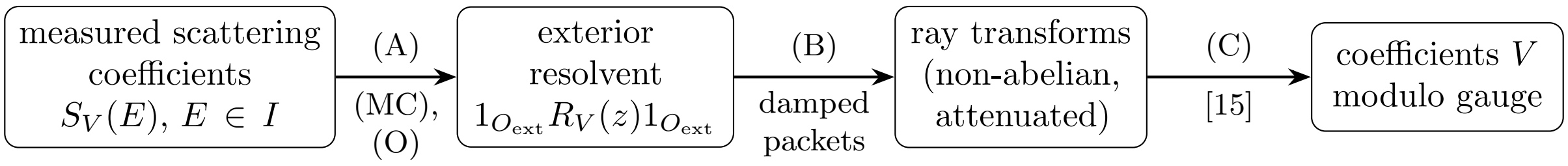
\begin{figure}[ht]
\centering
\begin{tikzpicture}[scale=0.92,box/.style={draw,rounded corners,align=center,minimum height=1.1cm,text width=2.3cm,font=\small},>=Stealth]
\node[box,text width=3.1cm] (a) at (0,0) {measured scattering\\ coefficients\\ $S_V(E)$, $E\in I$};
\node[box,text width=2.55cm] (b) at (4.7,0) {exterior resolvent\\ $1_{\Oext}R_V(z)1_{\Oext}$};
\node[box] (c) at (9.4,0) {ray transforms\\ (non-abelian, attenuated)};
\node[box] (d) at (14,0) {coefficients $V$\\ modulo gauge};
\draw[->,thick] (a)--(b) node[midway,above,font=\footnotesize]{(\ref{stage:A})} node[midway,below,font=\footnotesize,align=center]{(\ref{cond:MC}),\\(\ref{cond:O})};
\draw[->,thick] (b)--(c) node[midway,above,font=\footnotesize]{(\ref{stage:B})} node[midway,below,font=\footnotesize,align=center]{damped\\ packets};
\draw[->,thick] (c)--(d) node[midway,above,font=\footnotesize]{(\ref{stage:C})} node[midway,below,font=\footnotesize]{\cite{SPSU12}};
\end{tikzpicture}
\caption{Recovery when all scattering coefficients are measured under the hypotheses of Section~\ref{sec:setting}.}\label{sm:fig:roadmap}
\end{figure}

The interface confines the guided channels in $y$ and allows them to propagate along $x$.
The inversion proceeds in three stages (Figure~\ref{sm:fig:roadmap}).
In stage~(\ref{stage:A}), analytic continuation of the measured scattering coefficients determines the corresponding exterior resolvent blocks under pair observability (\ref{cond:O}) and modal completeness (\ref{cond:MC}).
Stage~(\ref{stage:B}) uses damped wave packets to extract ray transforms and higher-order pairing data.
Stage~(\ref{stage:C}) uses these data to recover the perturbation up to the gauge symmetries of the individual models.

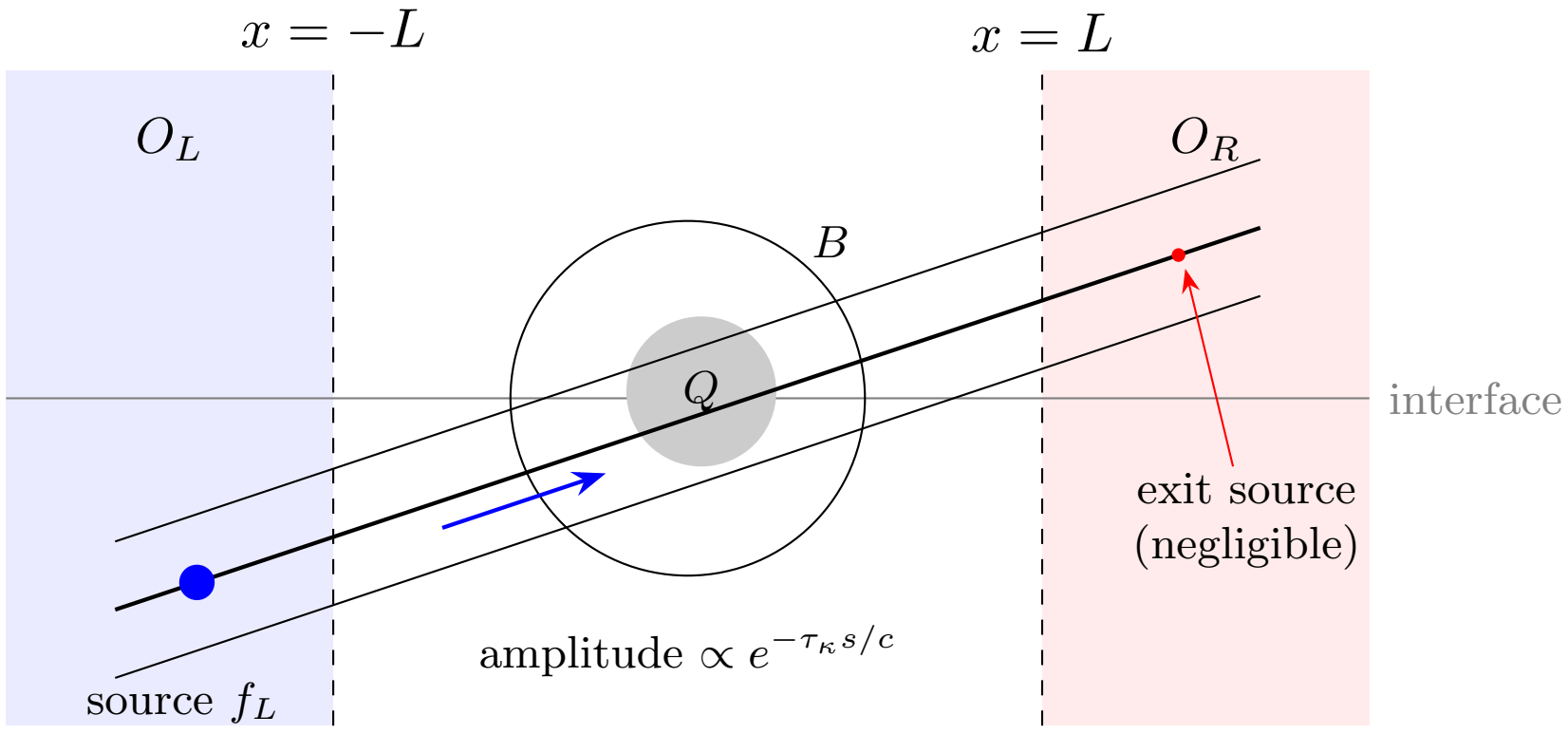
\begin{figure}[ht]
\centering
\begin{tikzpicture}[scale=0.95,>=Stealth]
\fill[blue!8] (-5,-2.4) rectangle (-2.6,2.4); \fill[red!8] (2.6,-2.4) rectangle (5,2.4);
\draw[dashed] (-2.6,-2.4)--(-2.6,2.4) node[above]{$x=-L$}; \draw[dashed] (2.6,-2.4)--(2.6,2.4) node[above]{$x=L$};
\draw[gray] (-5,0)--(5,0) node[right,font=\footnotesize]{interface};
\node[font=\small] at (-3.8,1.9) {$O_L$}; \node[font=\small] at (3.8,1.9) {$O_R$};
\draw (0,0) circle (1.3); \node[font=\footnotesize] at (1.05,1.15) {$B$};
\fill[gray!40] (0.1,0.05) circle (0.55); \node[font=\footnotesize] at (0.1,0.05) {$Q$};
\draw[thick] (-4.2,-1.55)--(4.2,1.25); \draw (-4.2,-1.05)--(4.2,1.75); \draw (-4.2,-2.05)--(4.2,0.75);
\fill[blue] (-3.6,-1.35) circle (0.13); \node[font=\footnotesize] at (-3.7,-2.23) {source $f_L$};
\fill[red] (3.6,1.05) circle (0.05); \node[font=\footnotesize,align=center] at (4.1,-0.9) {exit source\\ (negligible)}; \draw[->,red] (4.0,-0.5)--(3.65,0.95);
\draw[->,thick,blue] (-1.8,-0.95)--(-0.6,-0.55);
\node[font=\footnotesize] at (0,-1.85) {amplitude $\propto e^{-\tau_\kappa s/c}$};
\end{tikzpicture}
\caption{The slab $\{\abs x\le L\}$, the perturbation $Q\Subset B$, and a damped wave packet along an oblique ray tube, generated in $O_L$ and received in $O_R$.}\label{sm:fig:slab}
\end{figure}

Figure~\ref{sm:fig:slab} illustrates the use of left-to-right transmission in stage~(\ref{stage:B}).
Cutting off the wave packet creates sources on both sides of the slab.
Logarithmic damping makes the exit source negligible, so that transmission in the direction of travel suffices to extract the ray data.

\subsection{Real and complex channel momenta}\label{sm:hypotheses}
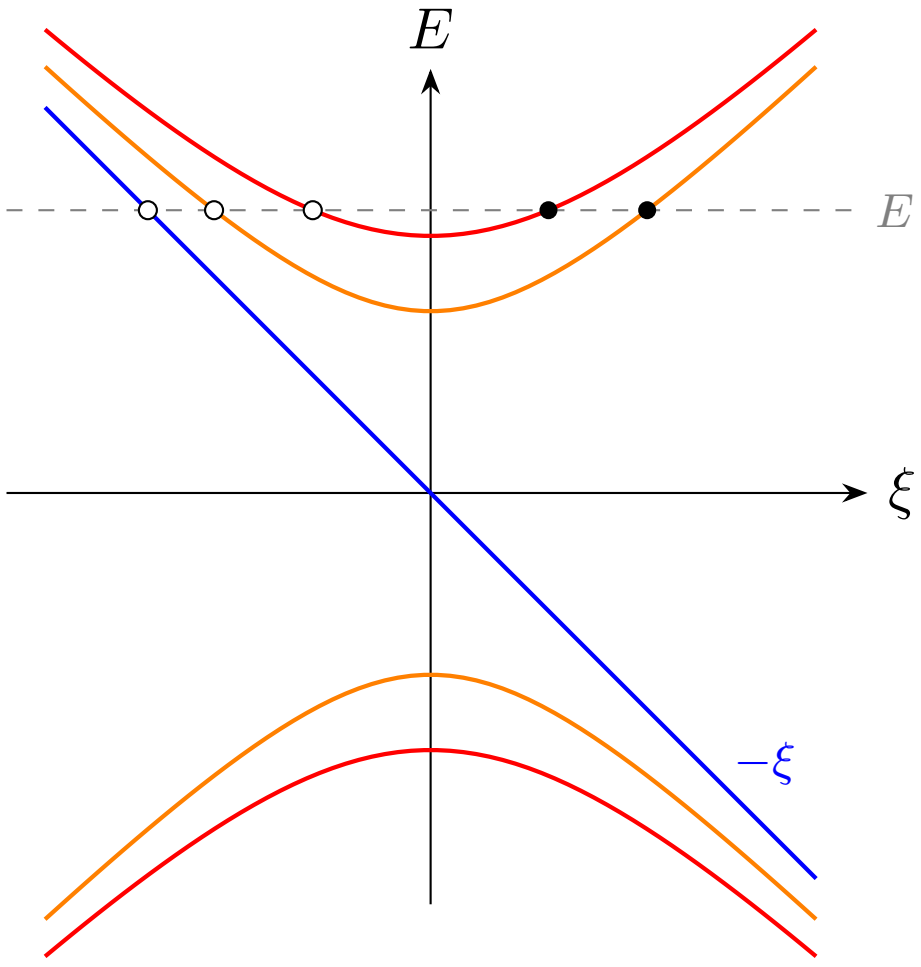
\begin{figure}[ht]
\centering
\begin{tikzpicture}[scale=0.85,>=Stealth]
\draw[->] (-3.3,0)--(3.4,0) node[right]{$\xi$}; \draw[->] (0,-3.2)--(0,3.3) node[above]{$E$};
\draw[thick,blue] (-3,3)--(3,-3);
\foreach \n/\c in {1/orange,2/red}{
 \draw[thick,\c,domain=-3:3,samples=60] plot (\x,{sqrt(\x*\x+2*\n)});
 \draw[thick,\c,domain=-3:3,samples=60] plot (\x,{-sqrt(\x*\x+2*\n)});}
\draw[dashed,gray] (-3.3,2.2)--(3.3,2.2) node[right,font=\footnotesize]{$E$};
\foreach \x in {1.685,0.917}{\fill (\x,2.2) circle (0.07); \draw[fill=white] (-\x,2.2) circle (0.07);}
\draw[fill=white] (-2.2,2.2) circle (0.07);
\node[font=\footnotesize,blue] at (2.6,-2.1) {$-\xi$};
\end{tikzpicture}
\caption{Bands of the linear Dirac wall: $\pm\sqrt{\xi^2+2n}$ for $n=1,2$ and the chiral band $-\xi$. At the energy $E$, filled and open dots mark the momenta of right- and left-moving channels, respectively, and
$n_+-n_-=2-3=-1$.}\label{sm:fig:dispersion}
\end{figure}

For the Dirac operator with a linear mass wall, the dispersion relations are $\pm\sqrt{\xi^2+2n}$, $n\ge1$, and $-\xi$ (Figure~\ref{sm:fig:dispersion}).
At a noncritical energy $E$, the intersections with the horizontal line at height $E$ give the channel momenta. The sign of the slope determines the direction of propagation.
The difference between the numbers of right- and left-moving channels is the interface index, here $-1$.

\begin{figure}[ht]
\centering
\begin{tikzpicture}[scale=0.8,>=Stealth]
\begin{scope}
\draw[->] (-2.8,0)--(2.8,0) node[right,font=\footnotesize]{$\Rea\zeta$}; \draw[->] (0,-2.4)--(0,2.4) node[above,font=\footnotesize]{$\Ima\zeta$};
\foreach \x in {0.9,1.7}{\fill (\x,0) circle (0.08);} \foreach \x in {-0.9,-1.7,-2.2}{\draw[fill=white] (\x,0) circle (0.08);}
\foreach \y in {1.2,1.9}{\draw (0,\y) node{$\times$}; \draw (0,-\y) node{$\times$};}
\node[font=\footnotesize] at (0,-2.9) {$z=E$ real};
\end{scope}
\begin{scope}[xshift=7cm]
\fill[blue!6] (-2.8,0.02) rectangle (2.8,2.3); \fill[red!6] (-2.8,-0.02) rectangle (2.8,-2.3);
\draw[->] (-2.8,0)--(2.8,0) node[right,font=\footnotesize]{$\Rea\zeta$}; \draw[->] (0,-2.4)--(0,2.4) node[above,font=\footnotesize]{$\Ima\zeta$};
\foreach \x in {0.9,1.7}{\fill (\x,0.35) circle (0.08);} \foreach \x in {-0.9,-1.7,-2.2}{\draw[fill=white] (\x,-0.35) circle (0.08);}
\foreach \y in {1.2,1.9}{\draw (0.1,\y) node{$\times$}; \draw (-0.1,-\y) node{$\times$};}
\node[font=\footnotesize] at (2.1,1.9) {$\Sigma_R(z)$}; \node[font=\footnotesize] at (2.1,-1.9) {$\Sigma_L(z)$};
\node[font=\footnotesize] at (0,-2.9) {$z=E+i\eta$, $\eta>0$};
\end{scope}
\end{tikzpicture}
\caption{Channel momenta (schematic). At a noncritical real energy $E$ (left), right-moving ($\bullet$) and left-moving ($\circ$) channels have real momenta, whereas evanescent momenta ($\times$) are nonreal. For $z=E+i\eta$ with small $\eta>0$ (right), the continued momenta of right- and left-moving channels lie in $\Sigma_R(z)$ and $\Sigma_L(z)$, respectively.}\label{sm:fig:complex}
\end{figure}
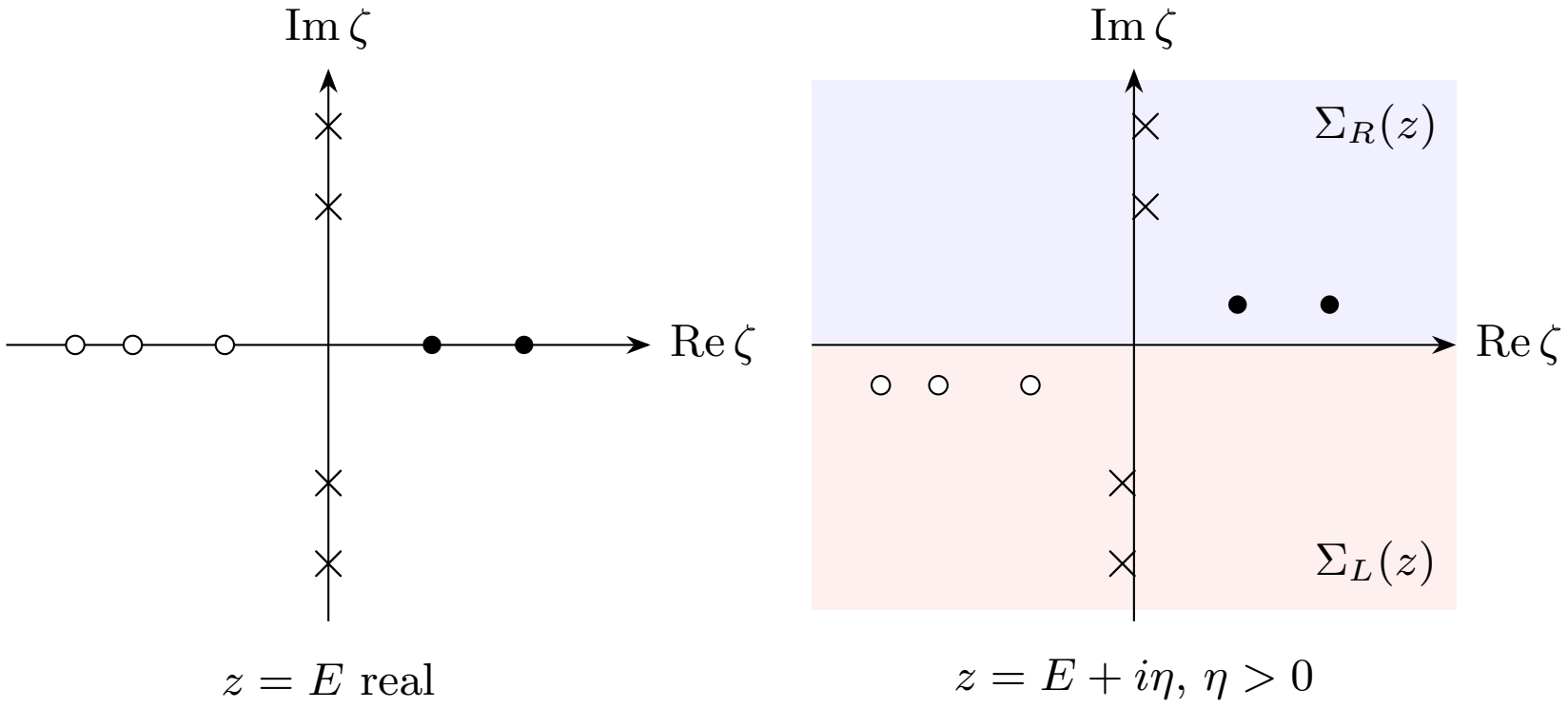

For a channel with momentum $\xi$ and group velocity $v=\lambda'(\xi)$, analytic continuation to $z=E+i\eta$ gives $\zeta(E+i\eta)=\xi+i\eta/v+O(\eta^2)$.
Thus, for small $\eta>0$, right- and left-moving channels continue into the upper and lower momentum half-planes, respectively (Figure~\ref{sm:fig:complex}).

A scattering coefficient describes the interaction between two channels at the same energy.
Two branches may each support propagating channels yet never propagate at a common energy.

\subsection{Partial observability}\label{sm:observability}
When pair observability fails, the scattering data may still determine parts of the exterior resolvent. If some sectors never meet in a measurement, the exterior
resolvent identity holds within each connected component of the co-propagation graph, and independent constant phase shifts of the components preserve the data
(Theorem~\ref{thm:Opartial}). Pair observability is needed only on components where the channel scattering operators of the two perturbations can differ.

\begin{figure}[ht]
\centering
\begin{tikzpicture}[scale=0.7,>=Stealth]
\draw[->] (-3.2,0)--(3.4,0) node[right]{$\xi$}; \draw[->] (0,-4.2)--(0,4.4) node[above]{$E$};
\foreach \m/\c in {1/blue,2/blue!60}{
 \draw[thick,\c,domain=-1.75:1.75,samples=50] plot (\x,{\x*\x+\m});
 \draw[thick,red!70,domain=-1.75:1.75,samples=50] plot (\x,{-\x*\x-\m});}
\fill[gray!15] (-3.2,-1) rectangle (3.2,1); \draw[dashed] (-3.2,1)--(3.2,1) node[right,font=\footnotesize]{$\mu_0$}; \draw[dashed] (-3.2,-1)--(3.2,-1) node[right,font=\footnotesize]{$-\mu_0$};
\node[font=\footnotesize,blue] at (2.4,3.6) {particles}; \node[font=\footnotesize,red!70] at (2.4,-3.6) {holes};
\end{tikzpicture}
\caption{Particle and hole bands in a doubled guide with $\mu_0>0$. Their propagation ranges are disjoint.}\label{sm:fig:particlehole}
\end{figure}
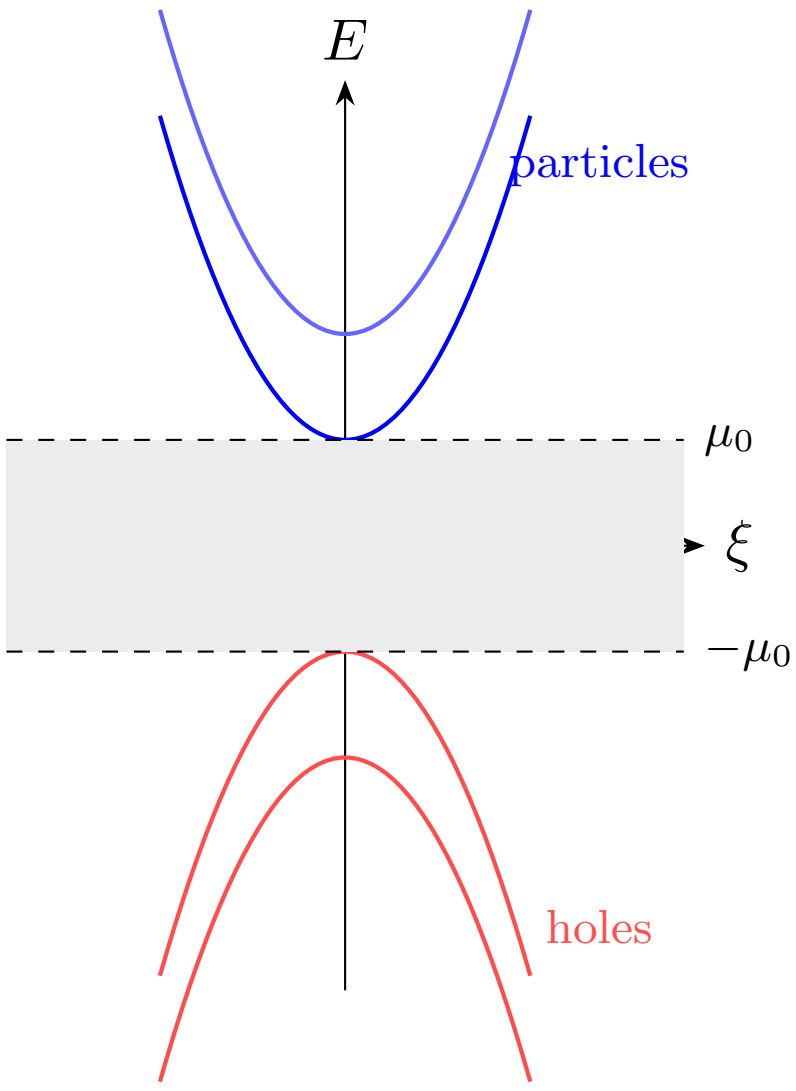

In the particle--hole guide $(D_x^2+L_y)\otimes\sigma_3$, particles propagate only above the threshold $\mu_0>0$ and holes only below $-\mu_0$ (Figure~\ref{sm:fig:particlehole}).
No scattering coefficient connects the two sectors at any real energy. Consequently, multiplying the coupling by a constant phase leaves the entire scattering matrix unchanged.
This ambiguity, corresponding to the condensate phase in Bogoliubov--de~Gennes operators, cannot be removed by a local gauge transformation (Theorem~\ref{thm:Opartial}(\ref{thm:Opartial:sharp})). For perturbations commuting with $\sigma_3$, the mixed
components carry no information, and each sector is a Klein--Gordon guide (Table~\ref{sm:tab:models}).

A different obstruction occurs for $H_0=D_x^{2q}+K$, $q\ge2$. Each transverse level has $q-1$ upper momentum branches that never become real.
Their contributions to the exterior resolvent decay exponentially across the slab at the packet energies.
For $K=D_y^{2q}+U(y)$, left-to-right transmission determines bounded matrix potentials uniquely (Theorem~\ref{sm:thm:higher}) and smooth scalar differential perturbations up to conjugation by a scalar phase (Theorem~\ref{sm:thm:higherdiff}).

The unobserved particle--hole pairs are also deeply evanescent at high energies, yet the global phase ambiguity persists even in the exact scattering data.

\subsection{Frequencies and energies}\label{sm:frequencies}
In the linearized setting, the coefficient from channel $\mathsf b$ to channel $\mathsf a$ samples a transverse moment of the partial Fourier transform of $V$ at the longitudinal frequency $\xi_\mathsf a(E)-\xi_\mathsf b(E)$ \cite{SBWW26}. For fixed distinct transverse levels $n,q\ge1$ and right-moving channels as $E\to+\infty$, the linear Dirac wall has $\xi_n(E)=\sqrt{E^2-2n}$ and $\xi_n(E)-\xi_q(E)\sim(q-n)/E$. For the harmonic Klein--Gordon guide, $\xi_n(E)=\sqrt{E-\mu_n}$ with $\mu_n=2n+1$, so $\xi_n(E)-\xi_q(E)\sim(\mu_q-\mu_n)/(2\sqrt E)$. These transmission pairs therefore sample arbitrarily small nonzero frequencies at unbounded energies. Same-level reflection samples frequencies of magnitude $2\abs{\xi_n(E)}$, which tend to zero at the corresponding threshold.

On a bounded energy interval, however, only finitely many transverse levels propagate, so the measurements probe only finitely many transverse moments.

\begin{proposition}[Scattering coefficients on a bounded energy set]\label{sm:prop:energylimited}
Let $H_0$ be the harmonic Klein--Gordon guide $D_x^2+D_y^2+y^2$ or the linear Dirac wall of Example~\ref{sm:ex:lineardirac}, and let $I$ be bounded.
The linearized scattering map at $V=0$, restricted to noncritical energies in $I$, has an infinite-dimensional kernel even among smooth scalar perturbations supported in $Q$ and with all four side pairs measured.
\end{proposition}
\begin{proof}
On a bounded energy set, the components of all propagating transverse eigenvectors in either model belong to the span of finitely many Hermite functions $\varphi_0,\dots,\varphi_N$.
Choose a rectangle $J_x\times J_y\subset Q$ and set $V(x,y)=v(x)b(y)I$, with $v\in C_c^\infty(J_x;\R)$ fixed and nonzero.
By (\ref{cond:germ-identity}) and $T_{tV}=tV+O(t^2)$, the linearized coefficient from $\mathsf b$ to $\mathsf a$ is proportional to
\[
\widehat v(\xi_\mathsf a-\xi_\mathsf b)\int b(y)\ip{e_\mathsf b(y)}{e_\mathsf a(y)}_{\C^n}\dd y.
\]
It therefore vanishes whenever $b\in C_c^\infty(J_y;\R)$ is orthogonal to all products $\varphi_n\varphi_q$, $n,q\le N$.
These finitely many conditions leave an infinite-dimensional space of choices for $b$.
\end{proof}

\subsection{Ray integrals}\label{sm:points}
At every order, the high-frequency expansion produces integrals along single rays. The product $Z_2^*Z_1$ of the two packets is non-oscillating only when their
carriers coincide, since the phases $e^{\pm i\kappa\theta\cdot X}$ must cancel. Packets along different rays, or on different branches $m\ne m'$, give products oscillating at a
frequency of order $\kappa$, whose contribution is $O(\kappa^{-\infty})$ for smooth coefficients and is dominated by the errors of Lemma~\ref{lem:damped}. Higher orders bring in
transverse derivatives of the profiles and of the transports, hence integrals along rays of derivatives and of products of the coefficients, but never pointwise values.

Pointwise information requires non-real phases. Complex geometric optics solutions with a holomorphic phase $(z-z_0)^2$, $z=x+iy$, localize the pairing at the stationary
point $z_0$ \cite{SBuk08}. In the waveguide, such solutions have to be produced in $B$ by exterior sources, which requires the density of exterior-generated solutions in
the local solution space, hence unique continuation, and a construction adapted to the principal symbol. For spin-$s$ operators with $s\ge\frac32$, $(\xi\cdot S)^2$ is not a
multiple of $\abs\xi^2$, the nilpotent symbol $S_1+iS_2$ has index $2s+1$, and no such construction is known. It would allow general spin-$s$ perturbations to be treated without the higher-order coefficients $\mathfrak I_1,\dots,\mathfrak I_{2s}$.

\pagebreak[2]
\begin{samepage}
\subsection{Summary of the models}\label{sm:models}
\begin{table}[H]
\centering\footnotesize\setlength{\tabcolsep}{1.5pt}
\begin{tabular}{>{\raggedright}p{3.6cm}>{\raggedright}p{1.0cm}>{\raggedright}p{1.9cm}>{\raggedright}p{4.3cm}>{\raggedright\arraybackslash}p{4.6cm}}
\toprule
model & (\ref{cond:MC}) & (\ref{cond:O}) level & full scattering matrix & left-to-right transmission only\\
\midrule
graded Dirac, general odd $K$ & blocks & (\ref{cond:O-complete}) & exterior resolvent (Cor.~\ref{cor:Afull}) & left-to-right block (Thm.~\ref{thm:A})\\
Dirac with transverse supersymmetry, any confining wall & blocks & (\ref{cond:O-complete}) & modulo $I_2\otimes U(r)$ (Thm.~\ref{thm:Dirac}) & same for $r=1$, for $r\ge2$ with unique continuation (Cor.~\ref{cor:Diracpartial})\\
Dirac with constant tilt $t\in(-1,1)$ & blocks & (\ref{cond:O-complete}) & modulo $I_2\otimes U(r)$ (Cor.~\ref{sm:cor:tilted}) & same for $r=1$, for $r\ge2$ with unique continuation\\
Klein--Gordon, potential & blocks & (\ref{cond:O-complete}) & unique, explicit (Thm.~\ref{sm:thm:KG}) & same\\
Klein--Gordon, magnetic & blocks & (\ref{cond:O-complete}) & modulo $U(q)$ (Thm.~\ref{sm:thm:KGA}) & same\\
$D_x^{2q}+D_y^{2q}+U$, $q\ge2$ & blocks & (\ref{cond:O-deep}) & matrix potentials unique (Thm.~\ref{sm:thm:higher}), smooth scalar differential perturbations modulo $U(1)$ (Thm.~\ref{sm:thm:higherdiff}) & same\\
$(D_x^2+D_y^2+U)^q$, $q\ge2$ & blocks & unobserved pairs deep along \eqref{eq:packet-energy} & rank-$(2q-1)$ tensor modulo symmetrized gradients (Rem.~\ref{sm:tensor}) & same\\
$P_0\otimes\sigma_3$, $[V,\sigma_3]=0$ & blocks & effectively (\ref{cond:O-complete}) & unique (each sector is Klein--Gordon) & same\\
$P_0\otimes\sigma_3$, coupled & blocks & (\ref{cond:O-sectors}) & $v_\pm,\abs w$ (Thm.~\ref{thm:sigma3}); conditional recovery modulo global phase (Prop.~\ref{prop:phase-fourth-uniqueness}); general complex phase open & same\\
$P_0\oplus(-P_0+c)$, $P_0\oplus(-P_0)\oplus$Dirac & blocks & (\ref{cond:O}) fails & partial (Secs.~\ref{sm:phase} and~\ref{sm:partial}) & partial\\
spin $s$, $s\in\frac12+\N$, linear wall & blocks & (\ref{cond:O-complete}) & Dirac-type $V$: $\Phi$, $M$, and $\ba$ mod gauge (Thm.~\ref{sm:cor:spinDirac}), general $V$ open & same\\
no blocks & open & open/\allowbreak partial & stage (\ref{stage:A}) open (Sec.~\ref{sm:MC}) & open\\
\bottomrule
\end{tabular}

\caption{The models, the observability conditions of Definition~\ref{def:levels}, and the recovery results when either the full scattering matrix or only its left-to-right transmission block is measured. (\ref{cond:MC})
holds by the block structure in all cases except the last.}\label{sm:tab:models}
\end{table}
\end{samepage}

\subsection{Further developments}\label{sm:questions}
Several questions remain open. For Dirac operators with $r\ge2$ copies and transmission in one direction only, it is not known whether the non-abelian ray
transform of a connection and Higgs field is injective modulo gauge from data on one orientation of the lines. A positive answer would remove the use of unique
continuation in Corollary~\ref{cor:Diracpartial}.

Whether full confinement (\ref{cond:full-confinement}) implies half-line modal completeness (\ref{cond:MC}) without a block decomposition also remains open. A natural
test case for the resolvent bounds in Proposition~\ref{sm:prop:localspec}(\ref{sm:prop:localspec:growth}) is a graded Dirac operator perturbed by a bounded transverse
potential that breaks the grading.

For the particle--hole doubled guide with general complex coupling, it remains to determine whether equality of the scattering data implies a single global phase
relation. Propositions~\ref{prop:phase-fourth-uniqueness} and~\ref{prop:separated-phase} give a fourth-order conditional uniqueness result and show that relative
phases on separated components can be absent from every algebraic high-energy coefficient while still affecting exact transmission coefficients. Both proofs are
given in Section~\ref{sec:KGmKG}.

Other open problems include recovery for general Hermitian spin-$s$ perturbations (Section~\ref{sm:spin}) and inversion of the
scattering relation for principal-level perturbations (Section~\ref{sm:principal}). Finally, the analytic continuation in stage~(\ref{stage:A}) reaches energies with
imaginary part of order $\kappa^{\ell-1}\log\kappa$. Quantifying the resulting instability and developing numerical reconstruction methods remain important
questions, particularly in view of the computations in \cite{SBWW26,SBHW23}.

\section{Proofs}\label{sm:proofs}
\subsection{Geometric optics with logarithmic damping: proof of Lemma~\ref{lem:GO}}\label{sm:GO}
We follow the geometric optics construction for systems with eigenvalues of constant multiplicity \cite{SRau12}, keeping track of the dependence on the damping parameter $\tau=\eps\log\kappa$.

\paragraph{Expansion.} Write $H_V=\sum_{j=0}^\ell P_j(X,D)$, with coefficients on the left and $P_j(X,\xi)$ homogeneous of degree $j$ in $\xi$.
By (\ref{cond:constant-principal}), $P_\ell=p_\ell$. Conjugation by $e^{i\kappa\theta\cdot X}$ replaces $D$ by $D+\kappa\theta$.
For $z=\kappa^\ell\lambda(\theta)+i\tau\kappa^{\ell-1}$, collecting powers of $\kappa$ gives
\begin{equation}\label{sm:eq:smconj}
e^{-i\kappa\theta\cdot X}(H_V-z)e^{i\kappa\theta\cdot X}=\kappa^\ell \Lambda+\sum_{m=1}^\ell\kappa^{\ell-m}L_m,\qquad \Lambda=p_\ell(\theta)-\lambda(\theta).
\end{equation}
Each $L_m$ has order $\le m$. Only $L_1=\nabla p_\ell(\theta)\cdot D+P_{\ell-1}(X,\theta)-i\tau$ depends on $\kappa$ through~$\tau$.

\paragraph{Amplitude recursion.} Write $P=P(\theta)$, let $T$ be a matrix whose orthonormal columns span $\Ran P$, and let $\mathcal R=(\Lambda|_{\Ran(I-P)})^{-1}(I-P)$, so that $\Lambda\mathcal R=\mathcal R\Lambda=I-P$ and
$\mathcal R P=P\mathcal R=0$ ($\mathcal R=0$ if $P=I$). Constant multiplicity gives $P\,\partial_jp_\ell(\theta)\,P=\partial_j\lambda(\theta)\,P$ (differentiate $p_\ell P=\lambda P$ and multiply by $P$ on both
sides). Hence
\begin{equation}\label{sm:eq:smtransport}
T^*L_1T=-ic\,\partial_s+\mathcal B(X)-i\tau,\qquad \mathcal B=T^*P_{\ell-1}(X,\theta)T,
\end{equation}
and $\mathcal B$ is the compressed subprincipal symbol $\mathcal V_V$ in the frame $T$. The amplitude equations for $Z=e^{i\kappa\theta\cdot X}\sum_{j\le N}\kappa^{-j}a_j$ are
\begin{equation}\label{sm:eq:smamp}
\Lambda a_0=0,\qquad \Lambda a_n+\sum_{m=1}^{\min(n,\ell)}L_ma_{n-m}=0,\qquad 1\le n\le N.
\end{equation}
Write $a_j=T\alpha_j+b_j$ with $P b_j=0$ and $b_0=0$. For $0\le j\le N-1$ solve the transport equation
\begin{equation}\label{sm:eq:smtr}
(-ic\,\partial_s+\mathcal B-i\tau)\alpha_j=-T^*\Bigl(L_1b_j+\sum_{m=2}^{\min(j+1,\ell)}L_ma_{j+1-m}\Bigr),
\end{equation}
with $\alpha_0(s_-,t)=e^{-\tau s_-/c}T^*h\,g(t)$ and $\alpha_j(s_-,t)=0$ for $j\ge1$,
at a fixed cross-section $s=s_-$ before $Q$. Extend the transport solutions in both directions to the required tube, keeping this initial cross-section fixed when $L$ or $N$ changes.
Set $f_{j+1}=\sum_{m=1}^{\min(j+1,\ell)}L_ma_{j+1-m}$ and $b_{j+1}=-\mathcal R f_{j+1}$.
By \eqref{sm:eq:smtr}, $P f_{j+1}=0$, so $\Lambda b_{j+1}=-f_{j+1}$, as required in \eqref{sm:eq:smamp}.
Set $a_N=b_N$. The recursion preserves support in $t\in\supp g$.

\paragraph{Regularity and dependence on $\tau$.} Assume the coefficients are $C^{N_*}$, with $N_*\ge2N+\ell-1$. Starting from $a_0\in C^{N_*}$, we obtain $b_j\in C^{N_*-2j+1}$ for $1\le j\le N$ since each term $L_ma_{j-m}$ belongs to $C^{N_*-2j+m}$.
For $1\le j<N$, $L_1b_j\in C^{N_*-2j}$ and $L_ma_{j+1-m}\in C^{N_*-2j+m-2}$ for $m\ge2$. Thus the right-hand side of \eqref{sm:eq:smtr} is $C^{N_*-2j}$, and variation of constants gives $\alpha_j,a_j\in C^{N_*-2j}$. Transport preserves this regularity without any gain in the transverse variable. Since $a_N=b_N\in C^{N_*-2N+1}$ and $N_*-2N+1\ge\ell$, all amplitudes are $C^\ell$.

Write $\alpha_j=e^{-\tau s/c}\beta_j$ and $b_j=e^{-\tau s/c}\gamma_j$. Since $(-ic\,\partial_s-i\tau)(e^{-\tau s/c}\beta)=e^{-\tau s/c}(-ic\,\partial_s)\beta$, the
transport equations for $\beta_j$ have the $\tau$-independent operator $-ic\,\partial_s+\mathcal B$. The operators $e^{\tau s/c}L_me^{-\tau s/c}$ are polynomials in $\tau$ of degree $\le m$. Induction therefore makes $\beta_j,\gamma_j$ polynomials in $\tau$, whose coefficients have the regularity just established. Differentiating the variation-of-constants formula up to order $\ell$ gives
$\abs{\partial^\beta a_j}\le C(1+\tau)^{d_{j,\beta}}e^{-\tau s/c}$ for $\abs\beta\le\ell$, uniformly in $\tau\ge0$, with constants depending on finitely many coefficient and profile norms. For smooth coefficients the same argument applies at every derivative order. In particular $a_0=T\alpha_0=e^{-\tau s/c}U_V(s)h\,g(t)$, with $U_V$ the transport of Section~\ref{sec:B}.

\paragraph{Residual.} Multiplying the finite expansions and using \eqref{sm:eq:smamp} gives
\[
\kappa^{-\ell}e^{-i\kappa\theta\cdot X}(H_V-z)Z=\sum_{n=N+1}^{N+\ell}\kappa^{-n}\sum_{\substack{1\le m\le\ell\\0\le n-m\le N}}L_ma_{n-m}.
\]
Each $L_ma_{n-m}$ uses at most $\ell$ derivatives of an amplitude and is bounded by $C(1+\tau)^{d}e^{-\tau s/c}$, which gives the residual bound of Lemma~\ref{lem:GO}.
If $P=I$, then $\mathcal R=0$ and all $b_j$ vanish. For $N=1$, $Z=e^{i\kappa\theta\cdot X}a_0$ and $L_1a_0=0$, so $(H_V-z)Z=e^{i\kappa\theta\cdot X}\sum_{n=2}^\ell\kappa^{\ell-n}L_na_0$.
A perturbation of order $<\ell-1$ enters only through $L_n$, $n\ge2$, acting on the smooth $a_0$, so bounded coefficients suffice. At $\bar z$ replace $\tau$ by $-\tau$. \qed

\subsection{Forward input for escaping block models: proof of Proposition~\ref{prop:forwardblocks}}\label{sm:forward}
Let $P_j$ be the orthogonal projection onto $\Kc_j$, and $\Hh(\zeta)=\bigoplus h_j(\zeta)$ with matrix polynomials $h_j$ of degree $p$ and invertible top coefficient.

\paragraph{(\ref{cond:analytic-channels}).} At $E_*\notin\Zc_{\rm crit}$, analytic perturbation theory for Hermitian matrix families \cite[II.6]{SKat80} gives real-analytic bands $\lambda_\mathsf a$ and eigenvectors $u_\mathsf a(\xi)$ orthonormal for real $\xi$. Since $v_\mathsf a=\lambda_\mathsf a'(\xi_\mathsf a)\ne0$, the equation $\lambda_\mathsf a(\xi_\mathsf a(z))=z$ has a local holomorphic solution with $\xi_\mathsf a(z)=\xi_\mathsf a+(z-E_*)/v_\mathsf a+O(\abs{z-E_*}^2)$, giving the sign property.
Put $e_\mathsf a(z)=u_\mathsf a(\xi_\mathsf a(z))$, $v_\mathsf a(z)=\lambda_\mathsf a'(\xi_\mathsf a(z))$, and $s_\mathsf a=\operatorname{sgn}v_\mathsf a$. Choose $n_\mathsf a(z)=(s_\mathsf a v_\mathsf a(z))^{-1/2}$ positive on the real interval. For a momentum germ $\eta$, let $\mathcal A_\eta$ consist of all channels with that germ, including those on different blocks. By continuation from the real axis, the holomorphic rows $e_\mathsf a(\bar z)^*$ are dual to the columns $e_\mathsf a(z)$ in this frame. The spectral expansion gives the full residue at a simple point,
\[
\Pi(z,\eta)=\sum_{\mathsf a\in\mathcal A_\eta}v_\mathsf a(z)^{-1}e_\mathsf a(z)e_\mathsf a(\bar z)^*.
\]

\paragraph{(\ref{cond:outgoing-modes}).} Let $z\in\C_+$ and $P_jg\in C_c^\infty((-\infty,a);\Kc_j)$. For $x>a$, closing the Fourier contour in $\C_+$ gives
\[
(P_jR_0(z)g)(x)=i\sum_{\zeta}{\rm Res}_{\xi=\zeta}\bigl[e^{i\xi x}(h_j(\xi)-z)^{-1}\widehat{P_jg}(\xi)\bigr],
\]
summed over the distinct upper roots of block $j$. This extends by density to $L^2$ data supported in $\{x<a\}$ since Cauchy--Schwarz bounds each $\partial_\xi^m\widehat{P_jg}(\zeta)$ by $C_{m,\zeta,a}\norm{P_jg}_{L^2}$ and $x^me^{i\zeta x}\in L^2(a,\infty)$. At simple points the sum reduces to $i\sum_\zeta e^{i\zeta x}P_j\Pi(z,\zeta)\hat g(\zeta)$. The block components are orthogonal, so the sum over blocks converges in $L^2(\{x>a\})$. For $x<b$ and $g$ supported in $\{x>b\}$, closing the contour in the lower momentum half-plane at the same $z$ gives the factor $-i$.

\paragraph{(\ref{cond:germ-identity}) and the definition of the continued coefficients.} For $z\in\C_+$ near $E_*$, take an incident channel $\mathsf b\in\mathcal A_\zeta$ with free field $\phi_\mathsf b=n_\mathsf b e^{i\zeta x}e_\mathsf b$. The resolvent identity gives $\psi_\mathsf b-\phi_\mathsf b=-R_V(z)V\phi_\mathsf b=-R_0(z)T_V(z)\phi_\mathsf b$, with $T_V(z)\phi_\mathsf b\in L^2(Q)$. For an outgoing momentum $\eta$, let $s_\eta=+1$ on the right and $s_\eta=-1$ on the left. By (\ref{cond:outgoing-modes}), expanding the field component of $\psi_\mathsf b-\phi_\mathsf b$ at channel momentum $\eta$ in all outgoing polarizations and canceling $e^{i\eta x}$ gives
\[
-i s_\eta\Pi(z,\eta)\Tf_V(z;\eta,\zeta)n_\mathsf b e_\mathsf b
=\sum_{\mathsf a\in\mathcal A_\eta}(S_{\mathsf a\mathsf b,V}-\delta_{\mathsf a\mathsf b})n_\mathsf a e_\mathsf a.
\]
Since $s_\eta=s_\mathsf a$ and $v_\mathsf a(z)^{-1}=s_\mathsf a n_\mathsf a(z)^2$, applying $e_\mathsf a(\bar z)^*$ gives
\[
S_{\mathsf a\mathsf b,V}-\delta_{\mathsf a\mathsf b}=-in_\mathsf a n_\mathsf b e_\mathsf a(\bar z)^*\Tf_V(z;\eta,\zeta)e_\mathsf b.
\]
Inserting both residues yields
\[
\Tm_V(z;\eta,\zeta)=\sum_{\substack{\mathsf a\in\mathcal A_\eta\\\mathsf b\in\mathcal A_\zeta}}
 i s_\mathsf a s_\mathsf b n_\mathsf a n_\mathsf b(S_{\mathsf a\mathsf b,V}-\delta_{\mathsf a\mathsf b})e_\mathsf a e_\mathsf b(\bar z)^*.
\]
Thus $c_{\mathsf a\mathsf b}=in_\mathsf a n_\mathsf b$ for both transmission blocks and $c_{\mathsf a\mathsf b}=-in_\mathsf a n_\mathsf b$ for both reflection blocks. The transition operator $T_V(z)$ is holomorphic on $\C_+$ and supported in $Q$, so $\Tf_V(z;\eta,\zeta)$ is entire in the momenta. The residues are holomorphic at simple points, giving holomorphy of $\Tm_V$ on each momentum-pair curve.

\paragraph{(\ref{cond:coefficient-continuation}): the continued free resolvent.} Fix $E_*\notin\Zc_{\rm crit}$, a small disk $D$ about $E_*$, and $M>\abs{E_*}+1$. By the escape hypothesis, the blocks
$j\notin J_M$, with $J_M$ finite, satisfy $\sigma(h_j(\xi))\cap[-M,M]=\emptyset$ for all real $\xi$, so $\norm{(h_j(\xi)-z)^{-1}}\le1$ for $z\in D$, uniformly in $\xi$ and
$j\notin J_M$. The tail $R_0^{\rm tail}(z)=\sum_{j\notin J_M}\F^{-1}(h_j-z)^{-1}\F P_j$ is a holomorphic family of bounded operators on $\Hil$ for $z\in D$.
For each $j\in J_M$, choose fixed positively oriented contours $\Gamma_j^\pm\subset\C_\pm$ enclosing all nonreal roots of $\det(h_j(\zeta)-E_*)$ in that half-plane. Shrink $D$ so that no root meets these contours and the remaining roots continue from the real roots at $E_*$. Write $\Ch_{j,s}$ for the real channels of block $j$ whose velocities have sign $s\in\{+1,-1\}$. By (\ref{cond:analytic-channels}), their momenta $\xi_\mathsf a(z)$ and residue terms $e_\mathsf a(z)e_\mathsf a(\bar z)^*/v_\mathsf a(z)$ are holomorphic on $D$. At real crossings, each polarization is assigned by its own velocity sign.
For $t=x-x'\ne0$, $s=\sgn t$, and $z\in D\cap\C_+$, contour integration gives
\[
\begin{aligned}
G_j(t;z)={}&is\sum_{\mathsf a\in\Ch_{j,s}}
\frac{e^{i\xi_\mathsf a(z)t}}{v_\mathsf a(z)}e_\mathsf a(z)e_\mathsf a(\bar z)^*\\
&+\frac{s}{2\pi}\oint_{\Gamma_j^s}e^{i\zeta t}(h_j(\zeta)-z)^{-1}\dd\zeta,
\end{aligned}
\]
with the contour term omitted if there are no corresponding nonreal roots at $E_*$. The contour integrand is holomorphic in $z$ on $D$, even when roots inside the contour collide. Both terms are locally uniformly bounded for $\abs t\le2L'$. Since $J_M$ is finite, these kernels and the tail define a holomorphic family of bounded operators on $L^2(\{\abs x<L'\})$, extending $1_{\{\abs x<L'\}}R_0(z)1_{\{\abs x<L'\}}$ from $D\cap\C_+$ to $D$.

\paragraph{Regularity.} Let $Q\Subset B_1\Subset B_2\Subset B$, $E_B$ the extension by zero from $B$, and $u(z)=R_0(z)E_Bf$ for $f\in L^2(B)$, continued to $D$. By uniqueness of
analytic continuation, $(H_0-z)u(z)=E_Bf$ in the sense of distributions on the slab, so (\ref{cond:local-regularity}) gives $\norm{u(z)}_{H^\ell(B_1)}\le C(\norm f+\norm{u(z)}_{L^2(B_2)})$, locally
uniformly in $z\in D$. Applying the same estimate to difference quotients, which satisfy $(H_0-z)\frac{u(z+h)-u(z)}h=u(z+h)$, shows that $z\mapsto R_0(z)E_B$ is holomorphic
from $D$ to $\mathcal L(L^2(B),H^\ell(B_1))$.

\paragraph{Fredholm inversion.} Define $K(z)f=[VR_0(z)E_Bf]_B$ on $L^2(B)$. Since $V$ has order $\le\ell-1$ with bounded coefficients supported in $Q$, it is bounded from
$H^{\ell-1}(B_1)$ to $L^2$, and the embedding $H^\ell(B_1)\hookrightarrow H^{\ell-1}(B_1)$ is compact, so $K$ is a holomorphic family of compact operators on $D$. For
$z\in\C_+$, $I+K(z)$ is injective: if $(I+K)f=0$, then $u=-R_0(z)E_Bf\in D(H_0)$ satisfies $Vu=E_Bf$ and $(H_V-z)u=0$, so $u=0$ and $f=0$ by self-adjointness. By the analytic
Fredholm theorem \cite[Theorem~VI.14]{SRS1}, \cite{SGS71}, $(I+K(z))^{-1}$ is meromorphic on $D$ with finite-rank residues, and its poles form a discrete set $\mathcal E$.

\paragraph{Continued scattering solutions.} For $z\in D\setminus\mathcal E$ put $t_\mathsf b(z)=(I+K(z))^{-1}[V\phi_\mathsf b(z)]_B$ and $\psi_\mathsf b(z)=\phi_\mathsf b(z)-R_0(z)E_Bt_\mathsf b(z)$. Then
$V\psi_\mathsf b=t_\mathsf b$ on $B$ and $(H_V-z)\psi_\mathsf b=0$. For $z\in\C_+$ this is $\psi_\mathsf b=\phi_\mathsf b-R_V(z)V\phi_\mathsf b$. The terms for the real channels above give $S_{\mathsf a\mathsf b,V}-\delta_{\mathsf a\mathsf b}$ by applying holomorphic families of bounded linear functionals to $t_\mathsf b(z)$. Thus $S_{\mathsf a\mathsf b,V}$ is holomorphic on $D\cap\C_+$ and meromorphic on $D$.

\paragraph{Identification with the stationary coefficients.} At real $E\in D\setminus(\mathcal E\cup\Zc_{\rm crit})$, $\psi_\mathsf b(E)$ is a solution of $(H_V-E)\psi=0$ consisting of the
incident wave $\phi_\mathsf b$ plus a field that is outgoing at both ends: right-moving or right-decaying modes on the right, and left-moving or left-decaying modes on the left, including the polynomial factors at multiple nonreal roots. To prove uniqueness, let $w$ be outgoing with no incident part and put $t=Vw\in L^2(B)$. Then $w+R_0^{\rm out}(E)E_Bt$, with $R_0^{\rm out}(E)$ the continued free operator, is a free solution on $\R^2$ outgoing at both ends. On each block it is a finite sum of $e^{i\zeta x}p_\zeta(x)$ with vector-valued polynomials $p_\zeta$. Modes with nonreal longitudinal momentum decay at one end and grow at the other. At real roots, nonzero band velocities give simple poles and hence no polynomial factors; even at a crossing, the positive- and negative-velocity polarizations span orthogonal subspaces. The two outgoing spaces therefore have trivial intersection, so the free solution vanishes. Hence $w=-R_0^{\rm out}(E)E_Bt$, $(I+K(E))t=0$ and $t=0$. So $\psi_\mathsf b(E)$ is the stationary
scattering solution in the convention of \cite{SCB25}, and $S_{\mathsf a\mathsf b,V}(E)$ its outgoing coefficient in channel $\mathsf a$. This proves (\ref{cond:coefficient-continuation}), with exceptional set $\mathcal E\cap\R$, which is locally finite. \qed

\subsection{Tools from integral geometry}\label{sm:integral-geometry}
We use the following results on the disk $B$, equipped with its Euclidean metric and viewed as a compact simple surface.

\par\smallskip\noindent\emph{Fourier slice theorem.} For a compactly supported function $f$, the Fourier slice formula \cite[Chapter~II]{SNat01} reads
\[
(R_\omega f)(t)=\int f(s\omega+t\omega^\perp)\dd s,
\qquad \int e^{i\rho t}(R_\omega f)(t)\dd t=\hat f(-\rho\omega^\perp).
\]
Since $\hat f$ is entire, if $R_\omega f=0$ for an open set of directions, then $f=0$. For one-forms, the corresponding kernel consists of exact forms: if the longitudinal transform $\int\alpha(\dot\gamma)$ of a compactly supported one-form vanishes on all lines, then $\alpha=d\vartheta$ with $\vartheta$
compactly supported.

\par\smallskip\noindent\emph{Non-abelian X-ray transform.} By \cite[Theorem~1.5]{SPSU12}, if two smooth pairs $(\mathcal A_j,\Phi_{*,j})$ of a $\mathfrak u(r)$-valued connection and Higgs field on $B$ have equal non-abelian X-ray data, there is a
smooth $g:B\to U(r)$, $g|_{\partial B}=I$, with $\mathcal A_2=g^{-1}dg+g^{-1}\mathcal A_1g$ and $\Phi_{*,2}=g^{-1}\Phi_{*,1}g$.

\par\smallskip\noindent\emph{Attenuated ray transform.} We apply \cite[Theorem~1.3]{SPSU12} to the connection and Higgs field induced on matrices by the adjoint representation. If the attenuated ray transform of $f+\alpha$, with $f$ a smooth matrix function and $\alpha$ a smooth matrix one-form, for the smooth unitary connection $\mathcal A$ and smooth skew-Hermitian Higgs
field $\Phi_*$, vanishes, then $f=[\Phi_*,p]$ and $\alpha=d_{\mathcal A}p$ for a smooth matrix-valued $p$ with $p|_{\partial B}=0$, where $d_{\mathcal A}p=dp+[\mathcal A,p]$.

\par\smallskip\noindent\emph{Covariant Cauchy--Riemann uniqueness.} If $v$ is smooth on $B$, vanishes near $\partial B$, and $(\nabla^\ba_x\pm i\nabla^\ba_y)v=0$ with
$\nabla^\ba_jv=\partial_jv+i[a_j,v]$ and $\ba$ smooth, then $v=0$. Indeed, applying $\nabla^\ba_x\mp i\nabla^\ba_y$ gives a system $\Delta v=L_1v$ with $L_1$ of at most first order and smooth coefficients. The unique continuation theorem for such systems \cite[Remark~3]{SAro57} then gives $v=0$.

To match the conventions of \cite{SPSU12}, we set $\mathcal A=i\ba$, $\Phi_*=i\Phi$, which are skew-Hermitian. Our transport equation $\partial_sU=-i(\Phi+\ba\cdot\omega)U$ therefore becomes
$\partial_sU+(\mathcal A(\dot\gamma)+\Phi_*)U=0$ along unit-speed lines. We apply the two theorems of \cite{SPSU12} with data on all oriented lines meeting $B$, obtaining the vertical directions by continuity.

Left-to-right transmission coefficients directly give ray data for rays oriented to the right ($\omega_x>0$). In the scalar recovery proofs, the Fourier slice theorem reduces the missing-orientation issue to the following analyticity lemma.
\begin{lemma}[Half of the orientations]\label{sm:lem:halforient}
Let $f,g$ be compactly supported distributions on $\R^2$, $c\in\C\setminus\{0\}$, and suppose $\hat f(\xi)=c\abs\xi\,\hat g(\xi)$ on a nonempty open set of $\xi\in\R^2$. Then
$f=g=0$.
\end{lemma}
\begin{proof}
$\hat f$ and $\hat g$ extend to entire functions on $\C^2$, and $\hat f^2=c^2(\xi\cdot\xi)\hat g^2$ on an open real set, hence on $\C^2$. Write $\xi\cdot\xi=\ell_+\ell_-$ with
$\ell_\pm=\xi_x\pm i\xi_y$. If a linear form $\ell$ divides $h^2$ in the ring of entire functions, then $h$ vanishes on $\{\ell=0\}$, so $\ell$ divides $h$, and if two distinct
linear forms divide $h$, so does their product. Hence $\hat f=(\xi\cdot\xi)f_1$, then $(\xi\cdot\xi)f_1^2=c^2\hat g^2$ gives $\hat g=(\xi\cdot\xi)g_1$, and $f_1^2=c^2(\xi\cdot\xi)g_1^2$.
Iterating, $\hat g$ is divisible by $(\xi\cdot\xi)^k$ for every $k$, so it vanishes to infinite order on $\{\ell_+=0\}$. Restricting to complex lines transversal to this
hyperplane shows $\hat g\equiv0$, and then $\hat f\equiv0$.
\end{proof}

\section{Examples and further recovery results}\label{sm:examples}
\subsection{Dirac operators and confining walls}\label{sm:normal}\label{sm:walls}\label{sm:channels}
\begin{proposition}[Normal form]\label{sm:prop:normalform}
Let $H_0=\Gamma D_x+K$ be a graded Dirac operator (Definition~\ref{def:graded}). Assume $K=\Gamma_yD_y+M(y)$, where $\Gamma_y$ is a constant Hermitian matrix, $M\in C^\infty(\R;\Herm(n))$, and $K^2-D_y^2$ is a multiplication operator. Then $n=2r$, and there is a constant unitary $U$ with $U^*\Gamma U=\sigma_3\otimes I_r$, $U^*\Gamma_yU=-\sigma_2\otimes
I_r$ and $U^*M(y)U=\sigma_1\otimes M_0(y)$ for a smooth Hermitian $M_0$. In this constant frame $H_0$ is a Dirac operator with transverse supersymmetry.
\end{proposition}
\begin{proof}
Expanding $K^2$ gives $K^2=\Gamma_y^2D_y^2+\{\Gamma_y,M\}D_y-i\Gamma_yM'+M^2$. Thus $\Gamma_y^2=I$ and $\{\Gamma_y,M\}=0$. The grading gives $\{\Gamma,\Gamma_y\}=\{\Gamma,M\}=0$.
Since $\Gamma_y$ exchanges the two eigenspaces of $\Gamma$ unitarily, both have dimension $r=n/2$. If $e_1,\dots,e_r$ form an orthonormal basis of the positive eigenspace, adjoining $i\Gamma_y e_1,\dots,i\Gamma_y e_r$ gives an orthonormal basis in which $\Gamma=\sigma_3\otimes I_r$ and $\Gamma_y=-\sigma_2\otimes I_r$.
Anticommutation with both matrices then gives $M=\sigma_1\otimes M_0$ with $M_0$ Hermitian. In this basis $K^2=A^*A\oplus AA^*$ with $A=M_0-\partial_y$, so both summands have compact resolvent since $K$ does.
\end{proof}

\paragraph{Confining walls.}
For a scalar wall $m$, a sufficient condition for the compactness required in Definition~\ref{def:susy} is
\begin{equation}\label{sm:eq:wallcond}
m\in W^{1,\infty}_{\rm loc}(\R;\R),\qquad m^2\pm m'\ge-C,\qquad \operatorname*{ess\,inf}_{\abs y>R}\bigl(m(y)^2\pm m'(y)\bigr)\xrightarrow[R\to\infty]{}+\infty,
\end{equation}
by the classical compactness criterion for Schrödinger operators with confining potentials \cite[Theorem~XIII.67]{SRS4}.
For $m=1+y^2$, neither formal zero mode $\exp(\pm\int_0^y m)$ is square integrable, so $\ind A=0$ and there is no chiral channel. Theorem~\ref{thm:Dirac} still applies.
The Lipschitz wall $m=y+\eps\chi(y)\abs y$ with $\chi\in C_c^\infty(\R;\R)$ also satisfies \eqref{sm:eq:wallcond} but need not be smooth (see Section~\ref{sm:lipschitz}).

The matrix analogue of \eqref{sm:eq:wallcond} holds for $M_0(y)=y^3I_2+b_1(y)\tau_1+b_3(y)\tau_3$, where $b_1,b_3\in C_c^\infty(\R;\R)$ and $\tau_j$ are Pauli matrices. The matrices $M_0(y)$ at different points need not commute.

\begin{example}[Linear Dirac wall]\label{sm:ex:lineardirac}
Let $H_0=\sigma_3D_x-\sigma_2D_y+y\sigma_1$, so $K=-\sigma_2D_y+y\sigma_1$ and $A=y-\partial_y$. With the Hermite functions $\varphi_n$, the vectors $(\varphi_{n-1},0)^T$ and
$(0,\varphi_n)^T$, $n\ge1$, span a $2\times2$ block on which $K=\sqrt{2n}\,\sigma_1$, by $(\partial_y+y)\varphi_n=\sqrt{2n}\varphi_{n-1}$ and $(-\partial_y+y)\varphi_{n-1}=\sqrt{2n}\varphi_n$.
The block $h_n(\zeta)=\zeta\sigma_3+\sqrt{2n}\sigma_1$ has eigenvalues $\pm\sqrt{\zeta^2+2n}$, its upper root over $\C_+$ is $\zeta_n(z)=\sqrt{z^2-2n}$ (with $\Ima\zeta_n>0$), and
the thresholds are $\pm\sqrt{2n}$. The vector $(0,\varphi_0)^T$ spans $\ker K$, with $\sigma_3=-1$, so $\ind A=-1$. Its block $h_0(\zeta)=-\zeta$ gives rise to a left-moving chiral channel at every real energy.
This block has no upper root and does not enter $T^+$. For $\abs E>\sqrt{2n}$, $\zeta_n(E+i0)=\sgn(E)\sqrt{E^2-2n}$ corresponds to a right-mover, since its group velocity is $\zeta_n(E+i0)/E>0$. The lower roots $-\zeta_n(z)$ and $-z$ continue the momenta of the left-movers.
For $n,n'\ge1$, both right-moving channels propagate when $\abs E>\sqrt{2\max(n,n')}$. Measuring the corresponding transmission coefficient on a noncritical interval in $I$ within this range observes the pair $(\zeta_n,\zeta_{n'})$. Full scattering measurements on the same interval cover all four side pairs for these two levels.
\end{example}

\emph{Walls of both orientations.} For $M_0=m(y)\operatorname{diag}(I_{N_+},-I_{N_-})$ with $r=N_++N_-$, we have $\ind A=N_+\ind(m-\partial_y)+N_-\ind(-m-\partial_y)$.
For $m=y$, this gives $\ind A=N_--N_+$. In particular, $M_0=yI_2$ and $M_0=y\,\operatorname{diag}(1,-1)$ have indices $-2$ and $0$, respectively, but the same $U(2)$ gauge freedom.

\par\smallskip\noindent\emph{A constant longitudinal tilt.}
Adding $tD_x I$ changes the group velocity on the positive branch from $\theta$ to $te_x+\theta$ while preserving the eigenprojections.
For $\abs t<1$, the blocks of Proposition~\ref{prop:graded} still escape since $\abs{t\xi\pm\sqrt{\xi^2+\lambda^2}}\ge(1-\abs t)\sqrt{\xi^2+\lambda^2}$ for each positive eigenvalue $\lambda$ of $K$.
The block structure gives (\ref{cond:MC}). Each block has only real momentum roots at sufficiently large $\abs E$, giving (\ref{cond:O-pair}\textsuperscript{$\rho\varsigma$}) when all coefficients for $(\rho,\varsigma)$ are measured on an unbounded open energy set.

\Needspace{5\baselineskip}
\begin{corollary}[Tilted Dirac operators]\label{sm:cor:tilted}
Let $H_0=\Gamma D_x+K$ be as in Definition~\ref{def:susy} and let $t\in(-1,1)$ be a known constant. Set $H_{t,V}=(\Gamma+tI)D_x+K+V$.
For smooth Hermitian potentials $V_1,V_2$ supported in $Q$, suppose all transmission coefficients in both directions agree for a.e.\ $E$ in an open set $I$ unbounded above or below. Then
$H_{t,V_2}=(I_2\otimes g)^{-1}H_{t,V_1}(I_2\otimes g)$ for a smooth $g:\R^2\to U(r)$ equal to $I$ outside $Q$.
For $r=1$, the left-to-right transmission block suffices and determines $v_1$, $v_0-tv_3$ and $\partial_x v_2+\partial_y v_3$.
For $r\ge2$, the same block suffices for recovery modulo gauge under the weak unique continuation assumption of Corollary~\ref{cor:Diracpartial} for the untilted background.
\end{corollary}
\begin{proof}
Put $b=1-t^2$ and $T=(I+t\Gamma)^{-1/2}$. Since $\Gamma^2=I$ and $\Gamma K=-K\Gamma$, we have $T(\Gamma+tI)T=\Gamma$ and $\sqrt b\,TKT=K$.
For real $E$, set
\[
x'=\frac{x}{\sqrt b},\qquad u(x,y)=e^{-itEx/b}T\widetilde u(x',y),\qquad
\widetilde V(x',y)=\sqrt b\,T V(\sqrt b\,x',y)T.
\]
Substitution gives
\[
\sqrt b\,e^{itEx/b}T(H_{t,V}-E)u(x,y)
=\bigl(\Gamma D_{x'}+K+\widetilde V-E/\sqrt b\bigr)\widetilde u(x',y).
\]
The transformed potential is smooth, Hermitian and independent of $E$. A free mode of momentum $\xi'$ at energy $E/\sqrt b$ maps to one of momentum $\xi'/\sqrt b-tE/b$ at energy $E$.
The transformation preserves the direction of decay of evanescent modes and the longitudinal flux $u^*(\Gamma+tI)u=\widetilde u^*\Gamma\widetilde u$ of propagating modes.
Thus the tilted and untilted problems have the same transmission coefficients in corresponding unit-flux frames at the two energies.

Apply Theorem~\ref{thm:Dirac} or Corollary~\ref{cor:Diracpartial} on $I/\sqrt b$ with a disk containing the rescaled support region $Q'=\{(x',y):(\sqrt b\,x',y)\in Q\}$.
The connection identity gives $d\widetilde g=0$ outside $Q'$, so the resulting gauge $\widetilde g$ equals $I$ throughout its connected exterior.
Since $I_2\otimes\widetilde g$ commutes with $T$, the gauge pulls back to $g(x,y)=\widetilde g(x/\sqrt b,y)$.
For $r=1$, conjugation by $e^{i\psi}$ adds $(t\partial_x\psi,0,-\partial_y\psi,\partial_x\psi)$ to $(v_0,v_1,v_2,v_3)$, giving the stated invariants.
\end{proof}

\subsection{Spin-\texorpdfstring{$s$}{s} operators with a linear wall}\label{sm:sec:spin}\label{sm:spinblocks}
For $s\in\frac12+\N$, let $S_1,S_2,S_3$ be the spin-$s$ matrices on $\C^{2s+1}$. Consider
\[
H_0=S_1D_x+S_2D_y+y\,S_3,
\]
with perturbations $V\in C_c^\infty(Q;\Herm(2s+1))$. For $s=\frac12$ this is, up to a factor $2$ and a constant unitary change of frame, the linear Dirac wall of Example~\ref{sm:ex:lineardirac}.
For $\xi\ne0$, the principal symbol $p_1(\xi)=\xi\cdot S$, $S=(S_1,S_2)$, has simple nonzero eigenvalues $m\abs\xi$, $m\in\{-s,\dots,s\}$. Thus (\ref{cond:differential}) holds, and interior elliptic regularity gives (\ref{cond:local-regularity}).

\begin{proposition}\label{sm:prop:spinblocks}
The operator $H_0$ on $L^2(\R^2;\C^{2s+1})$ is an escaping block model. Its blocks are finite Jacobi matrices whose top
coefficients are invertible with simple eigenvalues, so Lemma~\ref{lem:ends}(\ref{lem:ends:linear}) applies to every block.
\end{proposition}
\begin{proof}
Let $(\epsilon_\mu)_{\abs\mu\le s}$ be an orthonormal eigenbasis of $S_1$, $S_1\epsilon_\mu=\mu\epsilon_\mu$, and $T_\pm=S_3\mp iS_2$ the corresponding ladder operators, $T_\pm\epsilon_\mu\in\C\epsilon_{\mu\pm1}$. With
$a=y+\partial_y$ and $a^*=y-\partial_y$,
$K=S_2D_y+yS_3=\tfrac12\bigl(T_+a+T_-a^*\bigr)$.
Since $a^*\varphi_n=\sqrt{2(n+1)}\varphi_{n+1}$ and $a\varphi_n=\sqrt{2n}\varphi_{n-1}$ for the Hermite functions, $K$ maps $\epsilon_\mu\otimes\varphi_n$ into the span of $\epsilon_{\mu\pm1}\otimes\varphi_{n\mp1}$,
and preserves $N=n+\mu$. The spaces $\Kc_N={\rm span}\{\epsilon_\mu\otimes\varphi_{N-\mu}:\abs\mu\le s,\ N-\mu\ge0\}$, $N\in-s+\Z$, $N\ge-s$, are therefore invariant under $K$ and $S_1$, of
dimension at most $2s+1$, and $\Hh(\zeta)$ restricted to $\Kc_N$ is $h_N(\zeta)=\zeta\,{\rm diag}(\mu)+K_N$ with $K_N$ tridiagonal in $\mu$. The top coefficient ${\rm diag}(\mu)$ has the distinct
nonzero eigenvalues $\mu$, $s$ being a half-integer. For $N\ge s$, $\sqrt{2(N-\mu)}=\sqrt{2N}+O(N^{-1/2})$, so $h_N(\xi)=\xi S_1+\sqrt{2N}\,S_3+E_N$ in the basis $\epsilon_\mu$, with
$\norm{E_N}\le C$. The eigenvalues of $\xi S_1+\sqrt{2N}S_3$ are $m\sqrt{\xi^2+2N}$ with $\abs m\ge\frac12$. By Weyl's inequality, $\operatorname{dist}(0,\sigma(h_N(\xi)))\ge\frac12\sqrt{2N}-C$ for all real $\xi$, so the blocks escape.
\end{proof}

Propositions~\ref{prop:forwardblocks} and~\ref{prop:blocksMC} give the forward scattering conditions and (\ref{cond:MC}). If $I$ is open and unbounded above, Lemma~\ref{lem:ends}(\ref{lem:ends:linear}) gives, for each pair of blocks, a noncritical interval in $I$ on which all roots of both blocks are real. The proof of Theorem~\ref{thm:Ocrit}(\ref{thm:Ocrit:sufficient}) therefore gives (\ref{cond:O-pair}\textsuperscript{$RL$}) for full left-to-right transmission.
The branches $\lambda=m$ have $c=\abs m$ and $\omega(\theta)=\sgn(m)\theta$ on $\Theta=\{\theta\in\Sph^1:\theta_x\ne0\}$. These give (\ref{cond:constant-principal})--(\ref{cond:ray-coverage}), with $\sgn(m)\theta_x>0$ for left-to-right transmission.

Let $e_m(\theta)$ be a unit eigenvector of $\theta\cdot S$ for the eigenvalue $m$ and $P_m(\theta)=e_m(\theta)e_m(\theta)^*$. Since $e_m(\theta)^*S_3e_m(\theta)=0$, the wall makes no contribution to the scalar transport, whose potential is
\[
\mathcal V_{V,m}(X;\theta)=f_m(X,\theta):=\ip{V(X)e_m(\theta)}{e_m(\theta)}_{\C^{2s+1}}.
\]

\begin{theorem}[Leading-order data for spin-$s$ operators]\label{sm:thm:spin}
Suppose the left-to-right transmission blocks of $V_1,V_2$ coincide a.e.\ on an open set $I$ unbounded above. Then, for every $m\in\{\frac12,\dots,s\}$
and every oriented line $\gamma$ with direction $\theta$, parametrized by arclength $\sigma$,
\[
\int_\gamma\ip{(V_1-V_2)(\gamma(\sigma))\,e_m(\theta)}{e_m(\theta)}_{\C^{2s+1}}\dd\sigma=0.
\]
\end{theorem}
\begin{proof}
Set $W=V_1-V_2$. For $\theta_x>0$, Theorems~\ref{thm:A} and~\ref{thm:raydata}(\ref{thm:raydata:transport}) give $\int_\gamma\operatorname{tr}(P_m(\theta)W(X))\dd\sigma\in2\pi m\Z$. This integral varies continuously with the line offset and vanishes on lines missing $Q$, so it vanishes identically.
By the Fourier slice theorem, $\operatorname{tr}(P_m(\theta)\widehat W(\rho\theta^\perp))=0$ for all $\rho\in\R$ and $\theta_x>0$.
For fixed $\rho$, the left-hand side is real analytic on $\Sph^1$ since $\widehat W$ is entire and $P_m(\theta)$ is a polynomial in $\theta\cdot S$ by spectral interpolation. The identity thus holds for every $\theta$, and Fourier inversion in the offset gives the claim. The negative branches give the same leading data since $P_{-m}(\theta)=P_m(-\theta)$.
\end{proof}
For Dirac-type perturbations the next coefficient recovers the mass.

\begin{theorem}[Dirac-type perturbations of spin-$s$ operators]\label{sm:cor:spinDirac}
Let $s\ge\frac32$ be a half-integer and $V_j=\Phi_jI+a_{x,j}S_1+a_{y,j}S_2+M_jS_3$, $j=1,2$, with real smooth coefficients supported in $Q$. If all left-to-right
transmission coefficients of $V_1$ and $V_2$ coincide a.e.\ on an open set unbounded above, then
\[
\Phi_1=\Phi_2,\qquad M_1=M_2,\qquad \ba_1-\ba_2=d\vartheta\ \text{ with }\vartheta\in C_c^\infty(Q).
\]
For $s=\frac12$ this is the case $r=1$ of Theorem~\ref{thm:Dirac} and Corollary~\ref{cor:Diracpartial}.
\end{theorem}
\begin{proof}
\conditionlabel{1}{sm:step:spin-electric-magnetic}\emph{Step 1. Electric and magnetic parts.} In an eigenstate of $\theta\cdot S$, the expectations of $S_3$ and $\theta^\perp\cdot S$ vanish, so $f_m=\Phi+m\,\ba\cdot\theta$. Theorem~\ref{sm:thm:spin} gives $R_\theta(\delta\Phi+m\,\delta\ba\cdot\theta)=0$ for $m=\frac12,\frac32$ on every oriented line, where $\delta\Phi=\Phi_1-\Phi_2$ and $\delta\ba=\ba_1-\ba_2$.
Separating the two terms and applying the Fourier slice theorem gives $\delta\Phi=0$ and $\delta\ba=d\vartheta$. The commutant of $\{S_1,S_2\}$ is $\C I$, so local gauges are scalar phases. Applying $e^{i\vartheta}$ to $V_2$ replaces $\ba_2$ by $\ba_2+d\vartheta=\ba_1$ and preserves the data by Proposition~\ref{prop:gauge}. We now have $W=V_1-V_2=wS_3$ with $w=M_1-M_2$.

\conditionlabel{2}{sm:step:spin-mass}\emph{Step 2. Mass.} Fix $m\in\{\frac12,\frac32\}$ and $\theta$ with $\theta_x>0$. Write $X=\sigma\theta+t\theta^\perp$. For $T_\pm=\theta^\perp\cdot S\pm iS_3$, choose phases so that $T_\pm e_m=2c_\pm e_{m\pm1}$, where $c_\pm=\frac12\sqrt{s(s+1)-m(m\pm1)}$. Terms with indices outside $[-s,s]$ are omitted. Then
$(\theta^\perp\cdot S)e_m=c_+e_{m+1}+c_-e_{m-1}$ and $S_3e_m=-i c_+e_{m+1}+ic_-e_{m-1}$.
Use the packets $Z_j$ of Lemma~\ref{lem:GO} for $H_{V_j}$ with $N\ge2$ and the damping parameters in \eqref{eq:packet-accuracy} for $M=1$. Their leading amplitudes are $\alpha_je_m$, where
$\alpha_j=g_j(t)Ue^{\mp\tau_\kappa\sigma/m}$ and $U$ is the common scalar transport of $\Phi+m\,\ba\cdot\theta$. The complementary correctors are $b_j=-\mathcal R_m(S\cdot D+\mathcal Q_j)(\alpha_je_m)$ with
$\mathcal R_m=\sum_{m'\ne m}(m'-m)^{-1}P_{m'}$ and $\mathcal Q_j=\Phi+\ba\cdot S+(y+M_j)S_3$. Since $\ip{S_3e_m}{e_m}_{\C^{2s+1}}=0$, the leading coefficient of
$\int Z_2^*WZ_1$ vanishes, the transport parts of the first correctors do not contribute, and the coefficient of $\kappa^{-1}$ is
\[
\mathfrak I_1=\int\bigl(\overline{\alpha_2}\,e_m^*\,wS_3\,b_1+b_2^*\,wS_3\,e_m\alpha_1\bigr)\dd X.
\]
Only the neighboring projections contribute. With $D_t=-i\partial_t$, we have
\[
P_{m\pm1}b_j=\mp c_\pm\bigl[D_t+\theta^\perp\cdot\ba\mp i(y+M_j)\bigr]\alpha_j e_{m\pm1}.
\]
Using the identities
$c_+^2-c_-^2=-\frac m2$ and $c_+^2+c_-^2=K_m:=\frac12(s(s+1)-m^2)$, we obtain
\[
\begin{aligned}
\mathfrak I_1
&=\int w\Bigl(\frac m2\bigl(2y+M_1+M_2\bigr)\,\alpha_1\overline{\alpha_2}-K_m\,\partial_t(\alpha_1\overline{\alpha_2})\Bigr)\dd X\\
&=\int\overline{g_2(t)}g_1(t)\int\Bigl(\frac m2F+K_m\,\partial_tw\Bigr)\dd\sigma\dd t,
\end{aligned}
\]
with $F=(y+M_1)^2-(y+M_2)^2$. The terms involving $\theta^\perp\cdot\ba$ cancel in the first equality. For the second, $\abs U=1$ and the opposite damping factors give $\alpha_1\overline{\alpha_2}=g_1\overline{g_2}$, and we integrate by parts in $t$.

By the integral identity \eqref{eq:TI} and Section~\ref{sec:higher-pairings} with $J=1$, $\mathfrak I_1=0$ for all profiles. Hence
$R_\theta\Bigl(\frac m2F+K_m\partial_tw\Bigr)=0$
on every line with $\theta_x>0$.

Since $K_{1/2}>K_{3/2}>0$, the equations for $m=\frac12,\frac32$ are linearly independent. Hence $R_\theta F=0$ and $\partial_tR_\theta w=0$. Since $w$ is compactly supported, $R_\theta w$ vanishes for sufficiently large offsets and therefore vanishes identically. The Fourier slice theorem then gives $w=0$.
\end{proof}
For $s=\frac12$, separating $F$ from $\partial_t w$ requires both orientations or the analyticity argument of Lemma~\ref{sm:lem:halforient}. For $s\ge\frac32$, two positive branches suffice, even though the principal symbol is no longer of Clifford type.

Recovery for general Hermitian perturbations remains open. Section~\ref{sm:spin} examines the structure of the leading data and reports numerical rank computations for the linearized problem.

\subsection{Klein--Gordon operators}\label{sm:sec:KG}
Let $H_0=(D_x^2+D_y^2)I_q+W_0(y)$ on $\C^q$, where $W_0$ is smooth, Hermitian and bounded below, and $D_y^2+W_0$ has compact resolvent.

In a transverse eigenbasis the blocks are $h_k(\zeta)=\zeta^2+\mu_k$, with $\mu_k\to\infty$. Propositions~\ref{prop:blocksMC} and~\ref{prop:forwardblocks} give (\ref{cond:MC}) and the forward hypotheses. The right-moving channels of each pair of levels propagate above both thresholds, so the argument of Theorem~\ref{thm:Ocrit} gives pair observability for the full left-to-right transmission block on any open set unbounded above. The constant principal symbol $p_2(\xi)=\abs\xi^2I_q$ has $\lambda=1$ on $\Sph^1$, with multiplicity $q$, $\omega(\theta)=\theta$, $c=2$, and $\mathcal V_0=0$.

\begin{example}[Harmonic Klein--Gordon guide]\label{sm:ex:harmonicKG}
Let $H_0=D_x^2+D_y^2+y^2$. The blocks are $\zeta^2+\mu_k$ with $\mu_k=2k+1$, the upper roots are $\zeta_k(z)=\sqrt{z-\mu_k}$, and the channels corresponding to $\zeta_k$ and $\zeta_{k'}$ both propagate for $E>\mu_{\max(k,k')}$. The pair is observed if all corresponding transmission entries are measured on a noncritical interval in $I$ within this range. Negative energies carry no propagating channels.
\end{example}

\begin{theorem}[Potentials]\label{sm:thm:KG}
Let $V\in L^\infty(\R^2;\Herm(q))$ be supported in $Q$, and suppose that the full scattering matrix or its left-to-right transmission block is measured on an open set $I$ unbounded above.
\begin{enumerate}[label=(\roman*),leftmargin=*,topsep=0.35em,itemsep=0.2em,parsep=0pt]
\item\conditionlabel{i}{sm:thm:KG:uniqueness} If the scattering data of $V_1,V_2$ coincide a.e.\ on $I$, then $V_1=V_2$.
\item\conditionlabel{ii}{sm:thm:KG:reconstruction} For $\theta\in\Sph^1$ with $\theta_x>0$, $c_1,c_2\in\C^q$ and $g_1,g_2\in C_c^\infty(-r_B,r_B)$, let
\[
Z_1=e^{i\kappa\theta\cdot X}e^{-\tau_\kappa s/2}g_1(t)c_1\quad\text{and}\quad
Z_2=e^{i\kappa\theta\cdot X}e^{\tau_\kappa s/2}g_2(t)c_2,
\]
$f_L,g_R$ as in \eqref{eq:sources} with $H_0$ in place of $H_{V_j}$, and $z_\kappa=\kappa^2+i\tau_\kappa\kappa$. Choose the damping parameters so that \eqref{eq:packet-accuracy} holds with $N=1$ and $M=0$. Then
\[
c_2^*\Bigl(\int\overline{g_2(t)}g_1(t)\,(R_\theta V)(t)\dd t\Bigr)c_1=\lim_{\kappa\to\infty}\ \sum_{\eta,\zeta\in\Sigma_R(z_\kappa)}\ip{-\Tm_V(z_\kappa;\eta,\zeta)\hat f_L(\zeta)}{\hat g_R(\bar\eta)}_{\Kc},
\]
the sum being understood as in \eqref{eq:modalformula}, with the channel scattering operator $\Tm_V$ of Section~\ref{sec:channels} obtained by continuing the measured scattering coefficients (Step~\ref{step:A-continuation} of the proof of Theorem~\ref{thm:A}). Choosing $\overline{g_2}g_1=e^{i\rho t}$ on the transverse projection of $Q$ determines the Fourier transform of $V$, and hence $V$ by Fourier inversion.
\end{enumerate}
\end{theorem}
\begin{proof}
(\ref{sm:thm:KG:uniqueness}) Theorem~\ref{thm:A} gives the exterior resolvent identity. Using the bounded-potential case of Lemma~\ref{lem:GO} with $N=1$, the proof of Theorem~\ref{thm:raydata}(\ref{thm:raydata:weighted}), with $U=U_0=I$, shows that the X-ray transform of every entry of $V_1-V_2$ vanishes for almost every line with $\theta_x>0$. The Fourier slice theorem therefore gives $V_1=V_2$.

\par\smallskip\noindent(\ref{sm:thm:KG:reconstruction}) Apply \eqref{eq:resolvent-pairing} and Lemma~\ref{lem:damped} with $V_1=V$ and $V_2=0$. Since $V$ has order $0<\ell-1$, the bounded-potential case of Lemma~\ref{lem:GO} applies, and the packets $Z_j$ are independent of $V$. With the chosen damping parameters,
\[
\ip{(R_0-R_V)(z_\kappa)f_L}{g_R}_{\Hil}
=\int u_2^*Vu_1\dd X
=\int Z_2^*VZ_1\dd X+o(1).
\]
The oscillatory and damping factors cancel in $Z_2^*VZ_1$, so the last integral is the stated weighted ray integral. Proposition~\ref{prop:modalformula} expresses the resolvent pairing as the sum over channel momenta in the formula. Taking $\kappa\to\infty$ proves the identity. The final reconstruction follows from the Fourier slice theorem and Fourier inversion.
\end{proof}

\begin{theorem}[Magnetic potentials]\label{sm:thm:KGA}
Let $H_{A,V}=(D+A)^2+W_0(y)+V$, with $A=A_xdx+A_ydy$ and $V$ smooth, $\Herm(q)$-valued and supported in $Q$. If the scattering matrices of $(A_1,V_1)$ and $(A_2,V_2)$, or just their
left-to-right transmission blocks, coincide a.e.\ on an open set unbounded above, there is a smooth $g:\R^2\to U(q)$, $g=I$ outside $Q$, with
\[
A_2=g^{-1}A_1g-ig^{-1}dg,\qquad V_2=g^{-1}(W_0+V_1)g-W_0.
\]
For $q=1$: ${\rm curl}\,A$ and $V$ are determined.
\end{theorem}
\begin{proof}
The perturbation $H_{A,V}-H_0=2A\cdot D+(D\cdot A)+A^2+V$ is in (\ref{cond:lower-order}), so Proposition~\ref{prop:forwardblocks} and Theorem~\ref{thm:A} give the exterior resolvent identity.
$p_1(H_{A,V})(X;\theta)=2A(X)\cdot\theta$, so Theorem~\ref{thm:raydata}(\ref{thm:raydata:transport}) gives equal transport data for $\partial_sU=-iA_\omega U$ on rightward lines. Without a Higgs field, reversing a line inverts its transport, so the data agree on leftward lines as well; vertical directions follow by continuity. Thus \cite[Theorem~1.5]{SPSU12} with zero Higgs field gives $g$, equal to $I$ off $Q$ as in Theorem~\ref{thm:Dirac}. After alignment, $W=V_1-V_2$ has
order $0$ and the compressed subprincipal symbols agree, so Theorem~\ref{thm:raydata}(\ref{thm:raydata:weighted}) gives $\int U_A^*(V_1-V_2)U_A\dd s=0$ on rightward lines. Reversal conjugates the integral by the transport, so the identity extends to leftward lines and, by continuity, to vertical lines. Thus \cite[Theorem~1.3]{SPSU12}
(with $\Phi_*=0$ and $\alpha=0$) gives $V_1=V_2$.
\end{proof}

\subsection{Higher-order guides}\label{sm:sec:higher}
In higher-order guides, some momentum branches can remain evanescent at all energies. Their rapid decay at high energies allows us to extract ray data from transmission. For differential perturbations, the information in these data depends on the relation between momentum and ray directions.

\begin{example}[Failure of pair observability]\label{sm:ex:higherO}
Let $H_0=D_x^{2q}+K$, $q\ge2$, where $K$ is self-adjoint and bounded below, with compact resolvent and eigenvalues $\rho_k$. For $z\in\C_+$ the roots of $\zeta^{2q}=z-\rho_k$ are
$\zeta_{k,j}(z)=(z-\rho_k)^{1/(2q)}e^{i\pi j/q}$, $0\le j\le2q-1$, with the principal root. Each branch is single-valued on $\C_+$ and has argument in $(\pi j/q,\pi j/q+\pi/(2q))$.
The upper branches have $0\le j<q$. At a noncritical energy $E>\rho_k$, $\zeta_{k,0}$ tends to the right-moving momentum $(E-\rho_k)^{1/(2q)}$ as $z\to E+i0$.
For $1\le j<q$ the limiting argument lies in $(0,\pi)$ at every noncritical energy, so these branches are never real.

Two branches can meet only if they coincide identically. Thus all points are simple and the components of $\mathfrak F_{RL}$ are the graphs of pairs $(\zeta_{l,j'},\zeta_{k,j})$.
A component with $j\ge1$ or $j'\ge1$ contains no measured germ, so (\ref{cond:O-pair}\textsuperscript{$RL$}) fails. The lower branches $-\zeta_{k,j}$ behave similarly, and (\ref{cond:O}) fails even for full scattering data.
Pairs of $j=0$ branches are observed if all corresponding transmission entries are measured on a noncritical interval in $I$ above both transverse thresholds. The never-real upper branches satisfy
\begin{equation}\label{sm:eq:deep}
\mathfrak d(z):=\inf_k\min_{1\le j\le q-1}\Ima\zeta_{k,j}(z)
\ge \sin\tfrac{\pi}{2q}\,(\Ima z)^{1/(2q)}.
\end{equation}
\end{example}

\begin{theorem}[Multiplication potentials]\label{sm:thm:higher}
Let $H_0=(D_x^{2q}+D_y^{2q}+U(y))\otimes I_n$, $q\ge1$, with $U$ smooth, real, bounded below and $U\to+\infty$, and $V_1,V_2\in L^\infty(\R^2;\Herm(n))$ supported in $Q$. If
the scattering matrices of $V_1,V_2$, or just their left-to-right transmission blocks, coincide a.e.\ on an open set unbounded above, then $V_1=V_2$, although (\ref{cond:O}) fails for every
energy set and every set of measured pairs when $q\ge2$.
\end{theorem}
\begin{proof}
For $q=1$, apply Theorem~\ref{sm:thm:KG}(\ref{sm:thm:KG:uniqueness}). Assume $q\ge2$. Choosing an orthonormal eigenbasis of the transverse scalar operator gives blocks $(\zeta^{2q}+\rho_k)I_n$ of dimension $n$, so (\ref{cond:MC}) and (\ref{cond:analytic-channels})--(\ref{cond:outgoing-modes}) hold. For any two transverse levels, the measurement set contains a noncritical interval above both thresholds, where the two right-moving branches propagate together. Thus every unobserved left-to-right pair contains a never-real branch (Example~\ref{sm:ex:higherO}), and \eqref{sm:eq:deep} gives the uniform bound in (\ref{cond:O-deep}).

Along $z_\kappa=\kappa^{2q}p(\theta)+i\tau_\kappa\kappa^{2q-1}$, \eqref{sm:eq:deep} gives $\mathfrak d(z_\kappa)/\log\kappa\to\infty$. Proposition~\ref{prop:approxA-blocks} therefore yields \eqref{eq:slabsmall}.

For $p(\xi)=\xi_x^{2q}+\xi_y^{2q}$, we have $\nabla p(\theta)=2q(\theta_x^{2q-1},\theta_y^{2q-1})$. Thus $\theta_x>0$ realizes all directions with $\omega_x>0$. Moreover, $\mathcal V_0=0$.
The argument of Remark~\ref{rem:ray-approx}, using the bounded-potential case of Lemma~\ref{lem:GO}, gives the weighted ray identity of Theorem~\ref{thm:raydata}(\ref{thm:raydata:weighted}). The Fourier slice theorem then yields $V_1=V_2$.
\end{proof}

\par\smallskip\noindent\emph{Approximate identities for differential perturbations.}
For either background below, let $V_1,V_2$ satisfy (\ref{cond:lower-order}) and suppose their left-to-right transmission blocks agree a.e.\ on an open set unbounded above.
To adapt the proof of Proposition~\ref{prop:approxA-blocks}, take $z=z_\kappa$ as in \eqref{eq:packet-energy} and first restrict the exterior sources to finitely many transverse blocks.
Write $u=R_0(z)f=u^{\rm ret}+u^{\rm tail}$ on $S_Q=(-r_Q,r_Q)\times\R$ with $Q\Subset S_Q$ and $r_Q<L$.
Both terms solve $(H_0-z)w=0$ there. Applying (\ref{cond:local-regularity}) on bounded neighborhoods of $Q$ inside $S_Q$ gives
$\norm{V_jw}_{L^2(Q)}\le C(1+\abs z)\norm w_{L^2(S_Q)}$.
Equivalence of the graph norms of $H_0$ and $H_{V_j}$ gives $\norm{V_jR_{V_j}(z)}\le C(1+\abs z)$ for $\Ima z\ge1$.
Thus $T_{V_j}(z)=(I-V_jR_{V_j}(z))V_j$ satisfies $\norm{T_{V_j}(z)w}_{L^2(Q)}\le C(1+\abs z)^2\norm w_{L^2(S_Q)}$.

Once the retained pairs cancel by continuation of the measured coefficients, each remaining pairing contains a tail of $u$ or of $v=R_0(\bar z)g$. By \eqref{eq:block-tail-bound} and density of the finite block sums,
\[
\norm{1_{O_R}(R_{V_1}-R_{V_2})(z_\kappa)1_{O_L}}_{\Hil\to\Hil}
\le C(1+\abs{z_\kappa})^2 e^{-(L-r_Q)\mathfrak d_\kappa/2}.
\]
Since $\abs{z_\kappa}=O(\kappa^{2q})$, this implies \eqref{eq:slabsmall} whenever $\mathfrak d_\kappa/\log\kappa\to\infty$.

\begin{theorem}[Differential perturbations of anisotropic guides]\label{sm:thm:higherdiff}
Let $H_0=D_x^{2q}+D_y^{2q}+U(y)$, $q\ge2$, with $U$ as in Theorem~\ref{sm:thm:higher}.
Let $V_1,V_2$ be smooth scalar differential perturbations of order at most $2q-1$ satisfying (\ref{cond:lower-order}).
If their left-to-right transmission blocks coincide a.e.\ on an open energy set unbounded above, then
\[
H_{V_1}=e^{-i\vartheta}H_{V_2}e^{i\vartheta}
\quad\text{for some real }\vartheta\in C_c^\infty(Q).
\]
\end{theorem}
\begin{proof}
Set $m=2q-1$ and $W=V_1-V_2$. As in Theorem~\ref{sm:thm:higher}, the $j=0$ pairs are observed and \eqref{sm:eq:deep} bounds the depth of all other pairs. The preceding estimate therefore gives \eqref{eq:slabsmall}.
The principal symbol and smoothness of the coefficients give (\ref{cond:constant-principal})--(\ref{cond:coefficient-regularity}) on $\theta_x>0$.
For $\theta=(1,t)/\sqrt{1+t^2}$, $t\in\R$, the ray direction is parallel to $(1,t^m)$.
If $p_m(W)\ne0$, Remark~\ref{rem:ray-approx} and Theorem~\ref{thm:raydata}(\ref{thm:raydata:transport}) give equal scalar transports, so
$\int_\gamma p_m(W)(X;\theta)\dd\sigma\in2\pi c(\theta)\Z$ on each such ray.
The integral is continuous in the line offset and vanishes on lines missing $Q$, so it is zero everywhere. This also holds trivially if $p_m(W)=0$.

Write $p_m(W)(X;\theta)=\sum_{j=0}^m a_j(X)\theta_x^{m-j}\theta_y^j$.
The Fourier slice theorem, with frequency perpendicular to $(1,t^m)$, gives
\[
\sum_{j=0}^m t^j\widehat a_j(-rt^m,r)=0,\qquad r,t\in\R.
\]
For each real $r$, the left-hand side is entire in $t$ by compact support.
Replacing $t$ by $e^{2\pi i l/m}t$, $l=0,\ldots,m-1$, leaves the Fourier argument unchanged. Taking the discrete Fourier transform in $l$ separates the powers modulo $m$.
Since $m$ is odd, $(-rt^m,r)$ with $rt\ne0$ ranges over all frequencies off the coordinate axes. Thus $a_j=0$ for $0<j<m$, and the two remaining terms give
$\xi_y\widehat a_0(\xi)-\xi_x\widehat a_m(\xi)=0$ by continuity.
The coefficients are real by formal symmetry, so $(a_0,a_m)=2q\nabla\vartheta$ for a real smooth $\vartheta$ chosen to vanish outside the disk $Q$.

Conjugating $H_{V_2}$ by $e^{i\vartheta}$ replaces $D$ by $D+\nabla\vartheta$ and adds $2q(\partial_x\vartheta\,\theta_x^m+\partial_y\vartheta\,\theta_y^m)$ to its degree-$m$ symbol.
This preserves the transmission data by Proposition~\ref{prop:gauge} and hence \eqref{eq:slabsmall}. After this change the degree-$m$ symbols agree.
If the new difference is nonzero of order $d<m$, Theorem~\ref{thm:raydata}(\ref{thm:raydata:weighted}) and Remark~\ref{rem:ray-approx} give zero ray integrals of its degree-$d$ symbol, since the common scalar transport is unitary.
The same Fourier identity now has powers $0,\ldots,d$, all distinct modulo $m$. Every coefficient of the degree-$d$ symbol therefore vanishes, a contradiction.
\end{proof}

\begin{remark}[Isotropic guides and tensor tomography]\label{sm:tensor}
Replace the background in Theorem~\ref{sm:thm:higherdiff} by $H_0=(D_x^2+D_y^2+U(y))^q$, keeping the same perturbations and data.
If $\mu_k$ are the eigenvalues of $D_y^2+U(y)$, the blocks $(\zeta^2+\mu_k)^q$ escape. The upper roots satisfy
\[
\zeta_{k,j}^2=w_j(z)-\mu_k,\qquad
w_j(z)=z^{1/q}e^{2\pi ij/q},\qquad 0\le j<q,
\]
with the principal $q$-th root and $\Ima\zeta_{k,j}>0$.
For any two levels the $j=0$ branches propagate to the right at all sufficiently large positive energies.
For these pairs, continuation of the measured germs gives $\Tm_{V_1}=\Tm_{V_2}$ throughout the first quadrant, where the $w_j$ have distinct imaginary parts.
For $j\ge1$, the $w_j(z_\kappa)$ stay in sectors separated from the positive real axis along \eqref{eq:packet-energy} with $\lambda(\theta)=1$.
Since $\inf_k\mu_k>-\infty$, we have $\Ima\zeta_{k,j}(z_\kappa)\gtrsim\kappa$ uniformly in $k$. Thus the contour argument retains only $j=0$ branches and gives \eqref{eq:slabsmall}.

Now $p_{2q}(\xi)=\abs\xi^{2q}$, $\omega(\theta)=\theta$, $c=2q$ and $p_{2q-1}(H_0)=0$.
Let $F$ be the symmetric tensor of rank $m=2q-1$ defined by $F_X(\theta,\ldots,\theta)=p_m(V_1-V_2)(X;\theta)$.
As above, equality of transports and continuity in the offset give
$\int_\gamma F_{\gamma(\sigma)}(\dot\gamma,\ldots,\dot\gamma)\dd\sigma=0$ on all rightward lines. Reversal and continuity extend this identity to every oriented line.
Tensor tomography on the disk $B$ gives $F=d^sh$, the symmetrized gradient of a symmetric $(m-1)$-tensor $h$ vanishing on $\partial B$ \cite{SPSU13,SSha94}.
At each point of $B\setminus Q$, lines in an open set of directions miss $Q$. Along each such line the contraction of $h$ with its direction is constant and vanishes at the boundary. Polynomiality in the direction therefore gives $h=0$ outside $Q$.
Scalar phases $e^{i\vartheta}$ generate only the tensors with $h=2q\,\vartheta\,g^{\odot(q-1)}$, where $g$ is the Euclidean metric and $\odot$ denotes the symmetric tensor product.
Recovery of the remaining potential part and of the lower-order terms from higher pairing coefficients remains open.
\end{remark}

\section{Extensions and further models}\label{sm:ext}
\subsection{Dirac guides with Lipschitz coefficients}\label{sm:lipschitz}
For $r=1$, we expect Corollary~\ref{cor:Diracpartial} to extend to locally Lipschitz walls and Lipschitz perturbations.
Let $H_0=\sigma_3D_x-\sigma_2D_y+\sigma_1m(y)$ with $m$ satisfying \eqref{sm:eq:wallcond}, and let $V_j=\sum_{\mu=0}^3\sigma_\mu v_{\mu,j}$ with real $v_{\mu,j}\in W^{1,\infty}(\R^2)$ supported in $Q$.
Suppose all left-to-right transmission coefficients agree for a.e.\ $E$ in an open set $I$ unbounded above or below.
The main issue is to control the wave packet error uniformly as the smoothing scale tends to zero.

\par\smallskip\noindent\emph{Stage (\ref{stage:A}).}
The transverse operator has compact resolvent, so Proposition~\ref{prop:graded} gives (\ref{cond:full-confinement}) and (\ref{cond:MC}).
For each pair of blocks, $I$ contains a noncritical interval on which all their momentum roots are real. This gives (\ref{cond:O-pair}\textsuperscript{$RL$}) as in Step~\ref{step:Dirac-slab} of the proof of Theorem~\ref{thm:Dirac}.
Since (\ref{cond:differential})--(\ref{cond:local-regularity}) and (\ref{cond:lower-order}) hold at this regularity, Proposition~\ref{prop:forwardblocks} gives (\ref{cond:analytic-channels})--(\ref{cond:outgoing-modes}).
Theorem~\ref{thm:A} then yields the $(R,L)$ exterior resolvent identity.

\par\smallskip\noindent\emph{Stage (\ref{stage:B}).}
Smooth $m$ and the $v_{\mu,j}$ by convolution at scale $\delta=\kappa^{-1/2}$ to obtain $H_{V_j,\delta}$.
For $z_1=z_\kappa$ and $z_2=\bar z_\kappa$, construct $Z_j$ for $H_{V_j,\delta}$ at $z_j$ as in Example~\ref{ex:packets}, retaining the leading amplitude and the first corrector ($N=1$).
For fixed profiles, the uniform estimate to be proved on the tube is
\[
\abs{(H_{V_j}-H_{V_j,\delta})Z_j+(H_{V_j,\delta}-z_j)Z_j}
\le C(1+\tau_\kappa)^d
\bigl(\delta+\kappa^{-1}\delta^{-1}\bigr)e^{\mp\tau_\kappa s},
\]
with the minus sign for $j=1$ and the plus sign for $j=2$.
The first term reflects the smoothing error $\norm{q-q_\delta}_\infty=O(\delta)$ for each coefficient $q$.
In the residual for the smoothed operator, differentiating $\kappa^{-1}a_1$ gives the factor $\kappa^{-1}\delta^{-1}$ since $\norm{\nabla^2q_\delta}_\infty=O(\delta^{-1})$.
Assuming this estimate, the proof of Lemma~\ref{lem:damped} gives an $o(1)$ pairing error for bounded insertions supported in $Q$ when $L>2r_B$ and $\eps(2S_\chi+r_B)<1/2$.
By uniform convergence of the mollified transports, passing to the limit in \eqref{eq:TI} gives equal scalar transports on all rightward rays.

\par\smallskip\noindent\emph{Stage (\ref{stage:C}).}
As in the proof of Corollary~\ref{cor:Diracpartial}, the phase difference takes values in $2\pi\Z$, varies continuously with the ray offset and vanishes for large offsets. It therefore vanishes identically.
The Fourier slice theorem and Lemma~\ref{sm:lem:halforient} then give $v_{0,1}=v_{0,2}$ and $\ba_2-\ba_1=d\vartheta$ with $\vartheta\in W^{2,\infty}(\R^2)$ vanishing outside $Q$.
After conjugating $H_{V_1}$ by $e^{i\vartheta}$, we have $W=\sigma_1w$ with $w=v_{1,1}-v_{1,2}$.
The identity in Lemma~\ref{lem:square} for $k=2$ follows by weak integration by parts since $Wu_1\in H^1_c$.
Anticommutation cancels the first-order terms in $\mathscr I_2$, leaving a bounded multiplication operator.
The same pairing estimate now gives $R_\omega(M_1^2-M_2^2)+\partial_t R_\omega w=0$ for almost every offset, where $M_j=m+v_{1,j}$.
A second application of Lemma~\ref{sm:lem:halforient} yields $w=0$.

For $r\ge2$, this approach would also require extending the non-abelian inversion results of \cite{SPSU12} to Lipschitz coefficients.

\subsection{Modal completeness without a block decomposition}\label{sm:MC}
For block models at simple energies, a residue calculation on each block recovers the field on the receiving half-line from its outgoing coefficients (Proposition~\ref{prop:blocksMC}).
Without a block decomposition, a possible obstruction is a nonzero field there with vanishing outgoing coefficients.
For first-order fibers we characterize this obstruction in terms of the trace at the cut. A growth bound on the fiber resolvent, together with weak unique continuation, rules it out.

Assume Hypothesis~\ref{hyp:H} and full confinement (\ref{cond:full-confinement}). Let $\Hh(\zeta)=\zeta\Gamma+K$, where $\Gamma$ is bounded, Hermitian and boundedly invertible. It may depend on $y$.
For $z\in\C_+$, set $M(z)=\Gamma^{-1}(z-K)$, so that $\Hh(\zeta)-z=\Gamma(\zeta-M(z))$.
Fix $a\in\R$ and let $\mathscr S_+(z)$ consist of the traces $v(a)$ of fields $v=R_0(z)g$ generated by $g\in H^1(\R;\Kc)$ supported in $\{x<a\}$.
The local spectrum of $M(z)$ at $\phi\in\Kc$ consists of the poles of $E_\phi(\zeta)=(\zeta-M(z))^{-1}\phi$.

\begin{proposition}[Local spectrum and finite exponential type]\label{sm:prop:localspec} Fix $z\in\C_+$.
\begin{enumerate}[label=(\roman*),leftmargin=*,topsep=0.35em,itemsep=0.2em,parsep=0pt]
\item\conditionlabel{i}{sm:prop:localspec:trace} Suppose all momenta in $\Sigma_R(z)$ are simple. Then (\ref{cond:MC-receivers}\textsuperscript{$R$}) holds at $z$ if and only if the only trace $\phi\in\mathscr S_+(z)$ with empty local spectrum is $\phi=0$.
\item\conditionlabel{ii}{sm:prop:localspec:growth} Let $z\in\Wc$ and set $\epsilon=1$ for $\rho=R$ and $\epsilon=-1$ for $\rho=L$. Suppose that for some $C>0$, $T,N\ge0$ and a sequence $Y_n\uparrow\infty$,
\[
\norm{(\Hh(\xi+i\epsilon Y_n)-z)^{-1}}\le C(1+\abs\xi)^N e^{TY_n}\qquad(\xi\in\R).
\]
Then weak unique continuation on half-planes for $H_0-z$ implies (\ref{cond:MC-receivers}\textsuperscript{$\rho$}) at $z$, and the same property for $H_0-\bar z$ implies
(\ref{cond:MC-sources}\textsuperscript{$\bar\rho$}) at $z$. If the bounds for both signs and unique continuation at both energies hold on a common subset of $\Wc$ with an accumulation point in $\C_+$, then (\ref{cond:MC}) holds.
\end{enumerate}
\end{proposition}
\begin{proof}
(\ref{sm:prop:localspec:trace}) Translation invariance lets us fix the cut $a$. Convolving an $L^2$ source in $x$ with a smooth approximate identity supported in $(-\infty,0]$ preserves its half-line support and multiplies each outgoing coefficient by a scalar.
Since the fields converge in $L^2$, it suffices to consider $g\in H^1(\R;\Kc)$. Then $v=R_0(z)g\in H^1(\R;\Kc)$ because $R_0(z)$ commutes with translations in $x$.

Put $\phi=v(a)$, $v_R=1_{\{x>a\}}v$ and $v_L=v-v_R$. The jump at $a$ gives $(H_0-z)v_R=-i\Gamma\phi\,\delta_{x=a}$ and $(H_0-z)v_L=g+i\Gamma\phi\,\delta_{x=a}$. Taking the Fourier transform on the respective half-planes gives
\[
-ie^{-i\zeta a}E_\phi(\zeta)=
\begin{cases}
\hat v_R(\zeta), & \zeta\in\C_-,\\
(\Hh(\zeta)-z)^{-1}\hat g(\zeta)-\hat v_L(\zeta), & \zeta\in\C_+.
\end{cases}
\]
The first identity shows that $E_\phi$ is holomorphic in $\C_-$ and that $v_R=0$ exactly when $\phi=0$.
In $\C_+$ the residues on the right are the outgoing coefficients $\Pi(z,\zeta)\hat g(\zeta)$. Since the poles are simple and there are no real poles, all these coefficients vanish exactly when $E_\phi$ extends to an entire function. This proves (\ref{sm:prop:localspec:trace}).

\par\smallskip\noindent(\ref{sm:prop:localspec:growth}) Take $\rho=R$ and suppose all outgoing coefficients vanish. As shown in (\ref{sm:prop:localspec:trace}), $E_\phi$ is entire.
By (\ref{cond:spectral-escape}), $\norm{(\Hh(\xi)-z)^{-1}}\to0$ as $\abs\xi\to\infty$. A Neumann series for the perturbation $i(\Ima\zeta)\Gamma$ therefore gives $E_\phi(\zeta)\to0$ as $\abs{\Rea\zeta}\to\infty$, uniformly on each horizontal strip of finite height.
Set $m=\lceil N\rceil$. Since $E_\phi(\zeta)=(\Hh(\zeta)-z)^{-1}\Gamma\phi$, the function $e^{iT\zeta}(\zeta+i)^{-m}E_\phi(\zeta)$ is bounded on the real axis and on every line $\Ima\zeta=Y_n$ by a constant independent of $n$.
The maximum principle on $0\le\Ima\zeta\le Y_n$ gives the same bound throughout $\C_+$ as $n\to\infty$.
For $\Ima\zeta<0$, the formula for $\hat v_R$ and Cauchy--Schwarz give $\norm{E_\phi(\zeta)}\le\norm{v_R}_{L^2}/\sqrt{-2\Ima\zeta}$.
Combining these bounds with the strip bound near the real axis gives
\[
\norm{E_\phi(\zeta)}\le C_\phi(1+\abs\zeta)^m e^{T\max\{\Ima\zeta,0\}}\qquad(\zeta\in\C).
\]
Since $\hat v_R(\zeta)=-ie^{-i\zeta a}E_\phi(\zeta)$, the Paley--Wiener--Schwartz theorem \cite[Theorem~7.3.1]{SHor83} applied componentwise gives $\supp v_R\subset[a,a+T]$.
Thus $v$ vanishes for $x>a+T$. Since $(H_0-z)v=0$ for $x>a$, weak unique continuation gives $v=0$ throughout this half-plane.

Reflection in $x$ gives the left receiver condition. For (\ref{cond:MC-sources}\textsuperscript{$\bar\rho$}), orthogonality of $h$ to the incident modes gives $\Pi(z,\zeta)^*\hat h(\bar\zeta)=0$ for $\zeta\in\Sigma_\rho(z)$.
By $(\Hh(\bar\zeta)-\bar z)^{-1}=((\Hh(\zeta)-z)^{-1})^*$, these are the vanishing outgoing coefficients at $\bar z$ on side $\bar\rho$. The same identity transfers the resolvent bound to the opposite half-plane, so the receiver argument at $\bar z$ applies.
\end{proof}
The compact operator $A=M(z)^{-1}=(z-K)^{-1}\Gamma$ satisfies $\Ima\ip{\Gamma A\phi}{\phi}_{\Kc}=-(\Ima z)\norm{A\phi}^2$.
Since $E_\phi(\zeta)=-\sum_{j\ge0}\zeta^j A^{j+1}\phi$ near zero, the local spectrum of $M(z)$ at $\phi$ is empty exactly when $\lim_{j\to\infty}\norm{A^j\phi}^{1/j}=0$.
The criterion in (\ref{sm:prop:localspec:growth}) allows exponential growth of the resolvent with $Y_n$ and imposes no restriction on the spacing of the horizontal lines.

\Needspace{5\baselineskip}
\begin{example}[Failure of modal completeness without full confinement]\label{sm:ex:MCfail}
Let $H_0=D_x^2+D_y^2+U(y)$ with $U(y)=U_\infty-\alpha\,{\rm sech}^2y$, $0<\alpha<U_\infty$. The transverse operator $D_y^2+U$ has finitely many eigenvalues below $U_\infty$ and absolutely continuous spectrum $[U_\infty,\infty)$, so (\ref{cond:compact-resolvent}) fails.
Take $g(x,y)=g_1(x)\psi(y)$ with $0\ne g_1\in C_c^\infty((-\infty,a))$ and $\psi\ne0$ in the continuous spectral subspace. All discrete guided mode coefficients vanish because $\psi$ is orthogonal to every transverse eigenfunction.
For $z\in\C_+$ and $x>a$, the continuous spectral component of $v=R_0(z)g$ at $\lambda\ge U_\infty$ is
\[
v_\lambda(x)=\frac{i}{2k_\lambda}e^{ik_\lambda x}\hat g_1(k_\lambda)\psi_\lambda,
\qquad k_\lambda=\sqrt{z-\lambda},\quad \Ima k_\lambda>0,
\]
where $\psi_\lambda$ denotes the corresponding component of $\psi$. The nonzero entire function $\hat g_1$ vanishes at $k_\lambda$ for at most countably many $\lambda$. Thus $v$ is nonzero on the right half-line despite the vanishing of all discrete coefficients.
\end{example}
Whether full confinement (\ref{cond:full-confinement}) alone implies (\ref{cond:MC}) under Hypothesis~\ref{hyp:H} remains open.

\subsection{The phase of the particle--hole coupling}\label{sm:phase}
The transmission data in Theorem~\ref{thm:sigma3} determine the modulus of the coupling $w$. Even the full scattering matrix is invariant under $w\mapsto e^{i\alpha}w$ for constant $\alpha$, but higher-order identities constrain the spatial variation of the phase.

\par\smallskip\noindent\emph{Higher-order phase constraints.}
Suppose the coefficients are smooth and write $w_j=\rho e^{i\varphi_j}$ with a common modulus $\rho$ and smooth real phases near $\supp\rho$.
The existence of such phase lifts is an additional assumption. For example, let $w=(x+iy)^2\chi$ with $\chi\in C_c^\infty(\R^2)$ nonnegative and equal to one near the origin.
Then $\abs w$ is smooth, but $w$ has winding number two on small circles about the origin and hence admits no continuous phase lift there.

If the data agree, Proposition~\ref{prop:phasecurrent} gives the third-order constraint $\rho^2\nabla(\varphi_1-\varphi_2)=\nabla\vartheta$.
The fourth-order identity \eqref{eq:phase-fourth} also involves the sum $\sigma=\varphi_1+\varphi_2$. It states that the trace-free part of $\operatorname{sym}(\nabla\vartheta\otimes\nabla\sigma)$ has zero longitudinal ray transform.
In general this does not force a trace-free tensor to vanish. For instance, $\operatorname{sym}\nabla v$ is trace free and has zero longitudinal ray transform for every smooth compactly supported divergence-free vector field $v$.

If $\varphi_1$ is constant, then $\nabla\vartheta=-\rho^2\nabla\varphi_2$ and $\nabla\sigma=\nabla\varphi_2$. Proposition~\ref{prop:phase-fourth-uniqueness} uses this structure to show that $\varphi_2$ is constant on each connected component of $\{\rho>0\}$.
The third-order constraint alone allows a nonconstant smooth $\varphi_2$ supported inside a region where $\rho=c>0$. Indeed, $\vartheta=-c^2\varphi_2$ satisfies that constraint, whereas \eqref{eq:phase-fourth} rules out this phase variation.

When both phases vary, even the two constraints together allow a nonconstant phase difference.
Take a nonzero smooth $\rho\ge0$ supported in $Q$ with $\{\rho>0\}$ connected, and set $\varphi_1=\rho$ and $\varphi_2=-\rho$. Then
\[
\rho^2\nabla(\varphi_1-\varphi_2)=\tfrac23\nabla(\rho^3),\qquad \varphi_1+\varphi_2=0.
\]
The first equality gives the required gradient, and the second makes the integrand in \eqref{eq:phase-fourth} vanish identically. Thus both constraints hold although $\varphi_1-\varphi_2=2\rho$ varies on $\{\rho>0\}$.
This example does not establish equality of the scattering data. Recovery of a general complex coupling up to a global phase from the exact data remains open.

\par\smallskip\noindent\emph{Global and local gauge transformations.}
For $w\not\equiv0$, a nontrivial global phase rotation cannot be realized by a local gauge (Proposition~\ref{prop:notlocal}).
To illustrate the distinction, suppose $\supp w\Subset\operatorname{int}Q$ and choose a smooth real $\chi$ equal to $\alpha$ near $\supp w$ and zero outside $Q$.
The local gauge $g={\rm diag}(1,e^{i\chi})$ rotates $w$ by the same factor as $U={\rm diag}(1,e^{i\alpha})$, but it also introduces a magnetic potential $\nabla\chi$ in the hole sector.

\Needspace{6\baselineskip}
\par\smallskip\noindent\emph{Additional measurements.}
Fix a particle source in $O_L$ and a positive energy at which the outgoing field exists.
At a cross section $x_R>L$, replacing $w$ by $e^{i\alpha}w$ multiplies the evanescent hole field $u_-(x_R,\cdot)$ by $e^{-i\alpha}$.
A near-field measurement of a nonzero complex amplitude relative to the source therefore detects any nontrivial global phase rotation. The modulus of the amplitude is unchanged.

\begin{remark}[A shifted hole background and partial observability]\label{sm:rem:sigma3open}
Replacing $-P_0$ by $-P_0+c$ allows a particle at level $k$ and a hole at level $l$ to propagate together when $\mu_k<E<c-\mu_l$.
Measuring even one such mixed pair at a noncritical energy in $I$ joins the two sectors in $\Gr$, so their phases in $G_{\rm glob}$ must coincide.
For fixed $c$, only finitely many pairs satisfy $\mu_k+\mu_l<c$, so infinitely many mixed pairs remain unobserved. Thus the co-propagation graph can be connected even when pair observability (\ref{cond:O}) fails.
\end{remark}

\subsection{Principal-level perturbations}\label{sm:principal}
The differential perturbations in (\ref{cond:lower-order}) have order at most $\ell-1$, so the principal symbol and the associated ray geometry are known.
Perturbations of order $\ell$ may change the principal symbol inside $Q$. The geometry of the rays must then be recovered along with the lower-order coefficients.

\par\smallskip\noindent\emph{Stage (\ref{stage:A}).}
For perturbations of principal order, $VR_0(z)\chi$ need no longer be compact, so the argument establishing (\ref{cond:coefficient-continuation})--(\ref{cond:germ-identity}) in Proposition~\ref{prop:forwardblocks} requires modification.
One must also verify that $H_0+V$ is self-adjoint on $D(H_0)$ and that $V$ is bounded in the graph norm of $H_0$. Under these and the remaining hypotheses of Theorem~\ref{thm:A}, the proof of the exterior resolvent identity carries over unchanged.

\par\smallskip\noindent\emph{Stage (\ref{stage:B}).}
The bicharacteristics of a separated branch $\lambda(X;\xi)$ of the principal symbol now depend on the unknown perturbation. Wave packets with the same incoming position and direction may therefore follow different trajectories for the two operators.
We expect that an extension of the damped wave packet construction in Lemma~\ref{lem:damped} would determine the \emph{scattering relation} and the transport along each bicharacteristic.
The scattering relation maps the entry point and direction on $\partial B$ to the corresponding exit point and direction.

\par\smallskip\noindent\emph{Stage (\ref{stage:C}).} The relevant theorems are lens and boundary rigidity.
Consider a scalar second-order operator with principal part $-\operatorname{div}(G\nabla)$ and associated Riemannian metric $g=G^{-1}$.
If $g$ is simple on $B$, the full scattering relation determines the boundary distance function since the metric is known near $\partial B$.
In two dimensions, the boundary rigidity theorem of Pestov and Uhlmann \cite{SPU05} then determines $g$ up to a boundary-fixing diffeomorphism.
Recovery of the lower-order coefficients would involve transport along the recovered geodesics and possibly higher-order pairing identities.

\subsection{Models beyond the present framework}\label{sm:partial}
The following examples illustrate difficulties arising from loss of ellipticity, different differential orders across sectors, and the absence of a block decomposition.

\par\smallskip\noindent\emph{Integer-spin operators.}
For integer $s\ge1$, the principal symbol of the linear-wall model in Section~\ref{sm:sec:spin} has a zero eigenvalue, so (\ref{cond:differential}) fails.
At $\xi=0$, the decomposition used in the proof of Proposition~\ref{sm:prop:spinblocks} gives a tridiagonal matrix of odd dimension $2s+1$ with zero diagonal on each invariant subspace with $N\ge s$.
Each such matrix has a zero eigenvalue. Thus $\ker K$ is infinite-dimensional and (\ref{cond:compact-resolvent}) also fails.

\par\smallskip\noindent\emph{Mixed-order systems.}
For a direct sum of Dirac and Klein--Gordon operators, the second-order principal symbol vanishes on the Dirac sector. The system therefore falls outside the single-order setting of Hypothesis~\ref{hyp:H} and (\ref{cond:differential})--(\ref{cond:local-regularity}).
For perturbations coupling the sectors, an extension of the forward scattering theory could use Douglis--Nirenberg ellipticity and the corresponding regularity estimates.
For each pair of Dirac or Klein--Gordon blocks, all momentum roots are real at sufficiently large positive energies. This suggests that full scattering measurements on a positive energy tail suffice for pair observability (\ref{cond:O}).

For $P_0\oplus(-P_0)\oplus H_{\rm D}$ with a Dirac guide $H_{\rm D}$ as in Definition~\ref{def:susy}, full measurements on both energy tails connect the particle and hole sectors through the Dirac sector in $\Gr$. Every particle--hole pair nevertheless remains unobserved.

\par\smallskip\noindent\emph{Models without a block decomposition.}
Consider the regularized Dirac operator obtained by replacing the linear wall $y$ in Example~\ref{sm:ex:lineardirac} by $y+\beta\Delta$ with $\beta\in\R\setminus\{0\}$. In the transverse Fourier variable $\eta$, multiplication by $e^{-i\beta(\zeta^2\eta+\eta^3/3)}$ formally conjugates the regularized fiber to the original one.
This multiplier is unitary for real $\zeta$ but unbounded when $\Ima(\zeta^2)\ne0$. The formal conjugation alone therefore establishes neither equality of the complex spectral curves nor modal completeness (\ref{cond:MC}).
The regularized fibers are quadratic in $\zeta$, so the first-order criterion of Proposition~\ref{sm:prop:localspec} does not apply directly.

\subsection{Comparison with free-space scattering}\label{sm:free}
For the free Schrödinger operator $H_0=-\Delta$ on $\R^2$, measurements in all incident and outgoing directions cover every pair of propagating plane waves at a fixed positive energy.
By Rellich's lemma, the far-field pattern determines the outgoing exterior field. This is the analogue of half-line modal completeness (\ref{cond:MC}) in confined guides.
For extensions to other constant-coefficient operators, see \cite{SHor73,SLit66}.

The two obstructions to pair observability (\ref{cond:O}) in confined guides have analogues in free space.
For the biharmonic operator, the factorization $\Delta^2-k^4=(-\Delta-k^2)(-\Delta+k^2)$ separates propagating waves from exponentially decaying fields that do not contribute to the far-field pattern.
For $H_0=(-\Delta)\otimes\sigma_3$, the two sectors propagate on disjoint energy sets, giving the same global phase ambiguity as in Corollary~\ref{cor:sigma3}.

High-energy bounds on the localized free Schrödinger resolvent allow one to work at real energies. In confined guides, arbitrarily high thresholds obstruct uniform estimates on the real axis.
In the harmonic Klein--Gordon guide, for instance, the outgoing Green function in channel $j$ contains the factor $(E-\mu_j)^{-1/2}$ for $E>\mu_j$.
The complex energies in Stage~(\ref{stage:B}) avoid these thresholds. Logarithmic damping also suppresses the exit source, so transmission in the direction of travel suffices to recover the ray data.

At a single energy $E=k^2$ with $k>0$, the first Born approximation in free-space Schrödinger scattering samples $\hat V(k(\theta'-\theta))$ for all incident and outgoing directions $\theta,\theta'\in\Sph^1$.
These frequencies fill the disk $\{\abs\xi\le2k\}$. For compactly supported scalar $V$, the analyticity of $\hat V$ then gives uniqueness.
In the harmonic Klein--Gordon guide and the linear Dirac wall, only finitely many transverse modes propagate on a bounded energy set. Even with all scattering coefficients measured on that set, the linearized scattering map at $V=0$ has an infinite-dimensional kernel (Proposition~\ref{sm:prop:energylimited}).

\subsection{Spin-\texorpdfstring{$s$}{s} operators with general Hermitian perturbations}\label{sm:spin}
Theorem~\ref{sm:thm:spin} determines the line integrals of $f_m(X,\theta)=e_m(\theta)^*V(X)e_m(\theta)$ for the spin-$s$ operators of Section~\ref{sm:sec:spin}.
For Dirac-type perturbations, the first correction recovers the mass (Theorem~\ref{sm:cor:spinDirac}).
For general Hermitian perturbations, we first identify the matrix components that enter $f_m$ and then examine the information provided by higher-order terms in a linearized model with a constant wall.

\begin{proposition}[Angular structure of the ray integrand]\label{sm:prop:spinstructure}
Let $d=2s+1$ and $S_\pm=S_1\pm iS_2$. Choose an orthonormal basis $(e_m^{(3)})_{m=-s}^s$ with $S_3e_m^{(3)}=me_m^{(3)}$ and positive raising coefficients for $S_+$.
For each integer $0\le k\le2s$, define
\[
B_{k,k}=\frac{(S_+)^k}{\norm{(S_+)^k}_{\rm HS}},\qquad
B_{k,q-1}=\frac{[S_-,B_{k,q}]}{\sqrt{(k+q)(k-q+1)}}\quad(-k<q\le k).
\]
These matrices form a Hilbert--Schmidt orthonormal basis of $\C^{d\times d}$. Let $\mathcal B_k=\operatorname{span}\{B_{k,q}:-k\le q\le k\}$ be the space of spherical tensors of rank $k$. Write
\[
V(X)=\sum_{k=0}^{2s}\sum_{q=-k}^k v_{kq}(X)B_{k,q},\qquad
v_{kq}(X)=\operatorname{tr}(B_{k,q}^*V(X)).
\]
Set $U=\exp(-i\pi S_2/2)$ and define
\[
C_k(m)=(e_m^{(3)})^*B_{k,0}e_m^{(3)},\qquad
a_{kq}=\operatorname{tr}(B_{k,0}^*U^*B_{k,q}U).
\]
For $\theta=(\cos\varphi,\sin\varphi)$, the ray integrand is a trigonometric polynomial of degree at most $2s$,
\[
f_m(X,\theta)=\sum_{k=0}^{2s}C_k(m)\sum_{q=-k}^k a_{kq}e^{iq\varphi}v_{kq}(X).
\]
We have $C_k(-m)=(-1)^kC_k(m)$, and $a_{kq}$ vanishes exactly when $k+q$ is odd. The terms absent from $f_m$ include the mass term $S_3$, which is proportional to $B_{1,0}$.
\end{proposition}
\begin{proof}
The spin commutation relations and the recursion give $\norm{B_{k,q}}_{\rm HS}=1$ and
\[
[S_3,B_{k,q}]=qB_{k,q},\qquad \sum_{j=1}^3[S_j,[S_j,B_{k,q}]]=k(k+1)B_{k,q}.
\]
Both operators on matrices are self-adjoint for the Hilbert--Schmidt inner product. Distinct pairs $(k,q)$ thus give orthogonal matrices, and $\sum_{k=0}^{2s}(2k+1)=d^2$.
Spin rotations preserve the sum of double commutators and hence each $\mathcal B_k$.

Let $U_\varphi=e^{-i\varphi S_3}U$. Then $U_\varphi S_3U_\varphi^*=\theta\cdot S$, so $e_m(\theta)=U_\varphi e_m^{(3)}$ up to a phase. Moreover,
$e^{i\varphi S_3}B_{k,q}e^{-i\varphi S_3}=e^{iq\varphi}B_{k,q}$.
Since $B_{k,q}$ has zero diagonal for $q\ne0$, only the coefficient $a_{kq}$ of $B_{k,0}$ in $U^*B_{k,q}U$ contributes to the diagonal. Taking the $m$-th diagonal entry of $U_\varphi^*V U_\varphi$ gives the formula for $f_m$.

Since $UB_{k,0}U^*=\sum_q\overline{a_{kq}}B_{k,q}$ commutes with $S_1$, the recursion gives
\[
\sqrt{(k+q)(k-q+1)}\,a_{k,q-1}
+\sqrt{(k-q)(k+q+1)}\,a_{k,q+1}=0,\qquad -k\le q\le k,
\]
with coefficients outside $[-k,k]$ set to zero. For $k\ge1$, the equation at $q=k$ gives $a_{k,k-1}=0$. Successive equations force all coefficients with $k+q$ odd to vanish. The remaining coefficients are linked by nonzero factors and cannot all vanish, since $UB_{k,0}U^*\ne0$. Thus all coefficients with $k+q$ even are nonzero. For $k=0$, $a_{00}=1$.

This parity property gives $e^{-i\pi S_3}(UB_{k,0}U^*)e^{i\pi S_3}=(-1)^kUB_{k,0}U^*$. Conjugating by $U^*$ yields
$e^{i\pi S_1}B_{k,0}e^{-i\pi S_1}=(-1)^kB_{k,0}$.
The same half-turn exchanges $e_m^{(3)}$ and $e_{-m}^{(3)}$ up to phase, proving the identity for $C_k$. Finally, $B_{1,0}$ is proportional to $[S_-,S_+]=-2S_3$.
\end{proof}

Fix a frequency $\xi\ne0$ and set $h=\abs\xi$, $\hat\xi=\xi/h$ and $\nu=\hat\xi^\perp$. The Fourier slice theorem gives $\widehat f_m(\xi,\nu)$ for all $m$, since reversing the line direction supplies the negative branches.
The matrix $(C_k(m))_{m,k}$ is unitary because the $B_{k,0}$ form an orthonormal basis of the diagonal matrices.
Thus, although $k+1$ terms of rank $k$ enter the integrand, the line integrals determine just one combination at $\xi$, namely $\sum_q a_{kq}e^{iq\varphi_\nu}\widehat v_{kq}(\xi)$, where $\varphi_\nu$ is the angle of $\nu$.

\par\smallskip\noindent\emph{The frozen model.} Replace $yS_3$ by $\mu S_3$, $\mu\in\R$, and write $A(\zeta)=\zeta\cdot S+\mu S_3$ for $\zeta\in\C^2$.
For plane waves $e^{i\zeta_j\cdot X}u_j$ satisfying
\[
A(\zeta_1)u_1=zu_1,\qquad A(\zeta_2)u_2=\bar z u_2,\qquad \bar\zeta_2-\zeta_1=\xi,
\]
the linearized pairing for a perturbation $W$ is $u_2^*M u_1$ with $M=\widehat W(\xi)$.
On the same branch $m$, take $\zeta_1=c\nu-\xi/2$, $\zeta_2=c\nu+\xi/2$ and $z=m\sqrt{c^2+h^2/4+\mu^2}$ for real $c>0$.
Choose unit eigenvectors analytic in $1/c$ near zero. Let $L_j(M)$ collect the coefficients of $c^{-j}$ in these pairings for $m=-s,\ldots,s$.
These coefficients refer to the frozen linearized problem. The wave-packet coefficients $\mathfrak I_j$ of Section~\ref{sec:higher-pairings} also involve the spatial variation of the wall and the perturbations.

\begin{proposition}[Same-branch pairings in the frozen model]\label{sm:prop:spinrank}
Fix $\xi\ne0$ and $\mu\in\R$. For each integer $J\ge0$, let $L^{(J)}=(L_0,\ldots,L_J)$. Its complex ranks are
\[
\operatorname{rank}\bigl(L^{(J)}|_{\mathcal B_k}\bigr)=1+\min(k,J),\qquad
\operatorname{rank}L^{(J)}=\sum_{j=0}^{\min(J,d-1)}(d-j).
\]
For $J\ge d-1$, the kernel is $\{M:M^TB_\xi+B_\xi M=0\}$, where $B_\xi=e^{-i(\pi-2\varphi_\xi)S_3}$ in the above $S_3$ eigenbasis and $\varphi_\xi$ is the angle of $\xi$.
\end{proposition}
\begin{proof}
Write $H=\hat\xi\cdot S$ and $N=\nu\cdot S$. Since $S_1^T=S_1$ and $S_2^T=-S_2$, the involution $\mathcal T(M)=B_\xi^{-1}M^TB_\xi$ sends $(H,N,S_3)$ to $(-H,N,S_3)$.
Thus $A(\zeta_2)^TB_\xi=B_\xi A(\zeta_1)$, and we may take $u_2^*=u_1^TB_\xi$. Analytic changes of phase preserve the cumulative ranks and kernels, since they multiply each pairing by a series with nonzero constant term.

Set $b=\sqrt{h^2/4+\mu^2}$ and $R=(\mu S_3-hH/2)/b$. The axes of $N$ and $R$ are orthogonal, so a spin rotation $P$ gives $P^*NP=S_3$ and $P^*RP=S_1$.
Thus $P^*A(\zeta_1)P=cS_3+bS_1$, and the columns of $Pe^{tK}$ give the vectors $u_1$ for $t=\arctan(b/c)$ and $K=-iS_2$. Since $t=b/c+O(c^{-3})$, we may expand in $t$.

Put $M_+=(M+\mathcal T(M))/2$. The pairings are the diagonal entries of $e^{-tK}Ce^{tK}$, where $C=P^TB_\xi M_+P$ is the symmetric part of $P^TB_\xi MP$.
At order zero we obtain the diagonal of $C$. Since $K$ is real skew-symmetric and tridiagonal, only $C_{uv}$ with $\abs{u-v}\le j$ occur at order $1\le j\le d-1$. After subtracting the known terms with $\abs{u-v}<j$, the $r$-th diagonal entry involves only $C_{u,u+j}$ with $r-j\le u\le r$.
For $r=1,\dots,d-j$, the coefficient of $C_{r,r+j}$ is $2K_{r+1,r}\cdots K_{r+j,r+j-1}/j!\ne0$.
Solving in increasing order of $r$ therefore gives all $d-j$ entries on this diagonal. This proves the total rank and kernel formulas.

Finally, $P^TB_\xi P$ is diagonal and invertible since $\mathcal T(N)=N$. Thus the same diagonals of $P^*M_+P$ are determined.
The involution $\mathcal T$ preserves the sum of double commutators and hence each $\mathcal B_k$.
On $\mathcal B_k$, the map $M\mapsto[N,M]$ has one-dimensional eigenspaces of weights $q=-k,\ldots,k$ by rotation of the $S_3$ basis. In the $N$ eigenbasis, weight $q$ occupies the diagonal $u-v=q$.
The involution fixes the diagonal matrices in this basis and exchanges weights $q$ and $-q$. Thus $M_+$ contributes one independent component for each $\abs q=0,\ldots,\min(k,J)$, as claimed.
\end{proof}

The rank reaches $d(d+1)/2$ at order $2s$. For $s=\frac32$ the successive ranks are $4,7,9,10$.
On $\mathcal B_0\oplus\mathcal B_1$, $L_0,L_1$ determine the coefficients of $I$, $\nu\cdot S$ and $S_3$ and leave only the gauge direction $\xi\cdot S$ undetermined.

\par\smallskip\noindent\emph{The cross-branch regime.} For branches of different speeds $\abs m\ne\abs{m'}$, write $\zeta_1=a\hat\xi+c\nu$ and $\bar\zeta_2=(a+h)\hat\xi+c\nu$. The dispersion relations give
\[
2ha+h^2=z^2\bigl((m')^{-2}-m^{-2}\bigr),\qquad
c^2=z^2/m^2-\mu^2-a^2.
\]
Hence $a=\pm ic+O(1)$ and $\abs z\asymp\abs c^{1/2}$ as $\abs z\to\infty$. After rotating coordinates so that $\hat\xi=(1,0)$, we have $A(\zeta_1)=\pm ic S_\mp+O(1)$.

Normalize $(u_1)_{\mp s}=(u_2^*)_{\pm s}=1$. For $s=\frac32$, the tridiagonal eigenvector equations give $(u_2^*)_u(u_1)_v=O(\abs c^{-(3\mp(u-v))/2})$ for the coefficient of $M_{uv}$ in the pairing.

For $h=1$, we expanded the pairings through $z^{-4}$ (relative order $\abs c^{-2}$) for both choices of $c$ and both orderings of the speeds $\frac12,\frac32$.
Rescaling the weight basis so that $S_\pm e_u=(s\mp u)e_{u\pm1}$ allows row reduction over the rationals.
The ranks are $12$ for $\mu=0$, $13$ for $\mu=1$ and $15$ for the two sets combined.
For $s=\frac52$, expanding through $z^{-6}$ for all ordered pairs of distinct speeds gives combined rank $35$.
For both spins the combined kernel is spanned by $\xi\cdot S$, since $u_2^*(A(\bar\zeta_2)-A(\zeta_1))u_1=0$.

In the nonlinear problem a coupling between extreme weights can change the energy scale. Take $s=\frac32$, $A(\zeta_1)=icS_-+O(1)$ and a fixed Hermitian $V$ with $q=V_{s,-s}\ne0$ in the orthonormal basis.
For $\abs\lambda=O(\abs c^{3/4})$, the three lowering entries of $icS_-$ together with $q$ give
\[
\det(\lambda I-A(\zeta_1)-V)=\lambda^4-6(ic)^3q+o(\abs c^3).
\]
The eigenvalues grow like $\abs c^{3/4}\abs q^{1/4}$, faster than the free energy scale $\abs c^{1/2}$. This obstructs a perturbative construction of complex geometric optics solutions based on free plane waves.

\par\smallskip\noindent\emph{Recovery of quadrupole perturbations.} For $s\ge\frac32$ and perturbations of spherical rank at most two, $L_0,L_1,L_2$ determine six of the nine components at each nonzero frequency (Proposition~\ref{sm:prop:spinrank}). The three remaining components are the gauge direction and two quadrupole components. Whether the variation of the wall allows recovery of the latter two remains open.

\subsection{Relation with the boundary control method}\label{sm:bc}
For the Klein--Gordon guides of Section~\ref{sm:sec:KG}, left-to-right transmission data determine the time-dependent response in $O_R$ to sources in $O_L$.
Let $H=H_V$ or $H_{A,V}$ and solve $(\partial_t^2+H)u=f$ with $u=0$ for $t<0$ and $f\in C_c^\infty((0,\infty)\times O_L;\C^q)$.
Since $H$ is bounded below, the Laplace transform in time gives, for $\Rea\lambda$ sufficiently large,
\[
\mathcal L_t(1_{O_R}u)(\lambda)
=1_{O_R}(H+\lambda^2)^{-1}1_{O_L}\mathcal L_t f(\lambda).
\]
For $\Ima\lambda<0$ we have $-\lambda^2\in\C_+$, so Theorem~\ref{thm:A} determines the resolvent block on the right. Uniqueness of the Laplace transform then gives the restricted source-to-solution map $f\mapsto1_{O_R}u$.

The boundary control method also applies to disjoint source and receiver sets on the boundary \cite{SKKLO19,SLO14}.
For disjoint open sets on a closed manifold, Lassas et al.~\cite[Theorem~1.2]{SLLSSZ26} recover scalar magnetic and electric coefficients modulo gauge under geometric control and a local symmetry condition for the receiver distance functions.
Here geometric control fails because vertical rays outside $O_R$ never enter it.
Adapting the method to this geometry and to matrix-valued coefficients could give alternative proofs of Theorems~\ref{sm:thm:KG}(\ref{sm:thm:KG:uniqueness}) and~\ref{sm:thm:KGA}.

\renewcommand{\refname}{References for the Supplementary Material}

\end{document}